\documentclass{article}
\usepackage[margin=1in]{geometry}
\usepackage[numbers,square,sort&compress]{natbib}
\usepackage{xcolor}
\usepackage{amsmath}
\usepackage{graphicx}
\usepackage{array}
\usepackage{comment}
\usepackage{etoolbox}

\usepackage[
    colorlinks=true,
    citecolor=blue,
    linkcolor=black,
    urlcolor=blue
]{hyperref}
\usepackage{quantikz}
\makeatletter
\pretocmd{\NAT@citenum}{\color{blue}}{}{}
\AtBeginDocument{
    \immediate\write\@auxout{\string\citation{apscontrol}}
}
\makeatother

\title{Photonic Quantum Computing:
Architectures, Error Correction and Applications}

\author{Songbo Xie$^{1}$\thanks{These authors contributed equally to this work.},
Hrushikesh Pramod Patil$^{1}$\footnotemark[1],
and Sabre Kais$^{1,2,3}$\thanks{Email: \href{mailto:skais@ncsu.edu}{skais@ncsu.edu}}\\[1ex]
\parbox{\textwidth}{\centering\small
$^{1}$Department of Electrical and Computer Engineering, North Carolina State University, Raleigh, North Carolina 27606, USA\\
$^{2}$Department of Physics, North Carolina State University, Raleigh, North Carolina 27695, USA\\
$^{3}$Department of Chemistry, North Carolina State University, Raleigh, North Carolina 27695, USA}}

\date{}

\begin{document}

\maketitle

\begin{abstract}
    Photons interact weakly with their environment, making them attractive carriers of quantum information. This chapter begins by explaining how quantum information is encoded in optical modes and manipulated using optical elements. The weak interactions of photons, however, are a double-edged sword: while weak coupling to the environment helps preserve quantum information, weak interactions between photons make deterministic entangling gates difficult to implement. We examine how different architectures for photonic quantum computing address this challenge. Even without a universal quantum computer, photonic systems can be used to investigate quantum computational advantage through boson sampling and Gaussian boson sampling. Beyond such demonstrations, we examine which problems can benefit from quantum computation and which are particularly suited to photonic hardware, with examples from molecular vibrational spectroscopy, quantum dynamics, and variational quantum chemistry. We then examine the sources of error in photonic processors and discuss how quantum error mitigation and correction can address them. Finally, we assess the remaining obstacles to large-scale, fault-tolerant photonic quantum computing and discuss prospects for overcoming them. We also briefly discuss the potential role of artificial intelligence and machine learning in addressing some of the remaining challenges in photonic quantum computing.
\end{abstract}

\tableofcontents
\clearpage

\section{Introduction}
\label{sec:introduction}

Consider the challenge of simulating a complex quantum mechanical system, such as a high-temperature superconductor or the enzyme that enables bacteria to convert atmospheric nitrogen into ammonia. In both cases, the physics is governed by many strongly interacting electrons. 
The exact representation and simulation of generic many-body quantum states require computational resources that grow exponentially with system size. Although advanced classical methods can efficiently describe certain classes of quantum systems, strongly correlated systems, particularly in higher dimensions and far from equilibrium, remain exceptionally challenging.

Even simplified models of strongly correlated electronic systems pose formidable computational challenges. The two-dimensional Fermi–Hubbard model and its extensions, incorporating longer-range hopping and electron–electron interactions, provide fundamental theoretical frameworks for investigating the microscopic mechanisms of high-temperature superconductivity in cuprate materials~\cite{hubbard1963}. Despite decades of effort across a wide range of computational methods~\cite{leblanc2015,qin2022review}, establishing the conditions under which the Hubbard model exhibits superconductivity remains challenging, with the answer depending sensitively on the details of the Hamiltonian~\cite{zheng2017,qin2020,xu2024}. Biological systems pose a similar barrier, the nitrogen-fixing enzyme nitrogenase contains an iron–molybdenum cofactor (FeMo-co) whose strongly correlated electronic structure presents a formidable challenge to conventional electronic-structure methods\cite{hoffman2014}. Achieving a systematically converged description of its chemically relevant electronic states has therefore become an important benchmark for quantum algorithms in chemistry ~\cite{reiher2017,lee2021}.

In 1982, Richard Feynman proposed a way out of this bottleneck: because nature is fundamentally quantum, we should simulate it with a quantum machine~\cite{feynman1982}. That insight helped launch the field of quantum computing. Feynman's central insight was that controllable quantum systems could provide a more natural computational framework for simulating quantum phenomena, potentially overcoming the exponential resource requirements encountered in certain classical simulation approaches. Quantum information and computation have since grown into a tool for chemistry~\cite{Kais2014}, with algorithms for the energy spectra of molecular systems~\cite{Wang2008} and for the electronic states of molecules such as water~\cite{Bian2019}.

\subsection{Qubits and Quantum Computers}
\label{subsec:qubits}

The fundamental unit of quantum information is the qubit. Unlike a classical bit, which must be either `0' or `1' at any given instant, a qubit can exist in a superposition of both states, written as $|\psi\rangle = \alpha |0\rangle + \beta|1\rangle$. Here $\alpha$ and $\beta$ are complex amplitudes satisfying $|\alpha|^2 + |\beta|^2 = 1$. Engineering a physical system that preserves this superposition while allowing controlled entanglement between qubits is a formidable challenge. To formalize these requirements, DiVincenzo established five core criteria that any physical platform must meet to function as a quantum computer~\cite{DiVincenzo2000}, known as DiVincenzo's criteria:
\begin{enumerate}
\item A scalable physical system with well-characterized qubits.
\item The ability to initialize the qubits to a known reference state, such as $|00\ldots0\rangle$.
\item Decoherence times much longer than the duration of a single gate operation.
\item A universal set of quantum gates.
\item The ability to measure each qubit individually.
\end{enumerate}
For quantum communication, DiVincenzo added two further requirements, (1) the ability to interconvert stationary and flying/communication qubits, and (2) the ability to transmit flying/communication qubits faithfully between distant locations~\cite{DiVincenzo2000}. Today, several physical platforms satisfy most of these criteria, each offering a distinct set of trade-offs.

In trapped-ion systems, charged atoms are suspended in vacuum by electric fields, with each qubit encoded in two energy levels of an ion~\cite{Bruzewicz2019}. Ions of the same isotope possess intrinsically identical internal energy structures, eliminating many fabrication-induced variations. Nevertheless, spatially varying electromagnetic fields, motional effects, and control imperfections can introduce differences in effective qubit performance.  Trapped ions also boast long coherence times, some of the highest gate fidelities of any platform, and all-to-all connectivity mediated by the shared vibrational motion of ions in a chain. Their primary drawback is speed. The gate operations are slow relative to the platforms such as superconducting qubits. The longer the ion chains become, the more difficult they become to control. Scaling to larger systems, therefore, requires shuttling ions between trap zones or linking separate traps~\cite{Bruzewicz2019}.

Neutral-atom platforms cool the atoms using laser and hold them in arrays of tightly focused laser beams known as optical tweezers. Interactions between pairs of atoms are induced by exciting them to Rydberg states, which are highly excited states characterized by very large electron orbits~\cite{Saffman2010}. Like trapped ions, neutral atoms are inherently identical. Moreover, large arrays can be assembled readily, and individual atoms can be physically rearranged during a computation to dynamically reconfigure qubit connectivity~\cite{Bluvstein2024}. The main limitations are atom loss and relatively slow readout, which bottleneck repeated rounds of error correction.

By contrast, superconducting qubits are engineered electrical circuits built from a capacitor and a Josephson junction, which functions as a nonlinear inductor. Without this nonlinearity, the circuit would behave as a simple harmonic inductor--capacitor (LC) oscillator whose evenly spaced energy levels would not be able to isolate a two-level qubit subspace. The most widely used architecture is the transmon qubit~\cite{Koch2007}. Fabricated with standard lithographic techniques, superconducting qubits execute gates in just tens of nanoseconds~\cite{Krantz2019,Kjaergaard2020}. However, they must be operated at millikelvin temperatures inside dilution refrigerators. They suffer from device-to-device fabrication variations, and are typically restricted to nearest-neighbor connectivity for the qubits on the chip. 

\begin{figure}[t]
\centering
\begin{quantikz}
\lstick{$|0\rangle$} & \gate{H} & \ctrl{1} & \qw      & \gate{R_z(\theta)} & \meter{} \\
\lstick{$|0\rangle$} & \qw      & \targ{}  & \ctrl{1} & \gate{R_x(\phi)}   & \meter{} \\
\lstick{$|0\rangle$} & \gate{H} & \qw      & \control{} & \gate{T}         & \meter{}
\end{quantikz}
\caption{An example quantum circuit on three qubits. Time flows from left to right, with each horizontal wire representing one qubit. Boxes denote single-qubit gates, while vertical connections represent two-qubit gates: a CNOT between the first two qubits and a controlled-Z between the last two. Each qubit is measured at the end of the circuit.}
\label{fig:circuit}
\end{figure}
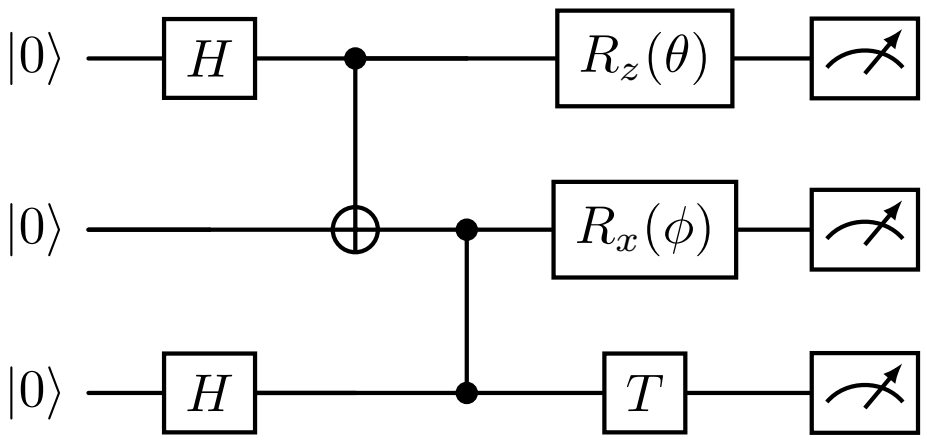

Building reliable qubits is only the first step, performing a computation also requires precise control and readout. Computations are constructed from single-qubit gates, which rotate an individual qubit state on the Bloch sphere, and multi-qubit gates, which generate entanglement. Arbitrary single-qubit operations combined with an entangling two-qubit gate, such as the controlled-NOT (CNOT) gate, constitute a universal gate set from which arbitrary multiqubit unitary operations can be constructed~\cite{Barenco1995}. Algorithms are typically represented as quantum circuits, which are sequences of gates acting on qubits followed by measurement, as illustrated in Fig.~\ref{fig:circuit}.

Although the circuit (or gate) model is the most widely used framework for quantum computation, it is not the only one. In \hyperref[subsec:cluster_fusion]{measurement-based quantum computing}, a large suitable entangled resource state is prepared upfront, and the computation proceeds through adaptive single-qubit measurements~\cite{Raussendorf2001,Briegel2009}. In adiabatic quantum computing, a system is initialized in the ground state of a simple Hamiltonian that is slowly evolved into a final Hamiltonian whose ground state encodes the solution~\cite{Farhi2001}. Both approaches are computationally equivalent to the gate model up to at most a polynomial overhead~\cite{Raussendorf2001,Aharonov2007}. A related but more specialized paradigm is quantum annealing, which is primarily tailored to optimization problems rather than universal quantum computing~\cite{Kadowaki1998}.

\subsection{Photons as qubits}
\label{subsec:photons_as_qubits}

Photons occupy a distinct place in this landscape. As natural ``flying qubits'', photons are particularly well suited to the second of DiVincenzo's two additional requirements for quantum communication: the faithful transmission of quantum information between distant locations. 
Photons generally exhibit weak coupling to their environment, allowing encoded quantum information to retain high coherence during transmission. Nevertheless, photon loss, phase fluctuations, polarization drift, and mode mismatch remain important sources of error in practical photonic systems~\cite{Kok2007}. Furthermore, the optical processing itself can operate at room temperature. While certain photon sources and most high-efficiency detectors still require cryogenic cooling, they often operate at higher temperatures than superconducting qubits~\cite{Lodahl2015,Natarajan2012}. Photons can also be routed over long distances through standard optical fiber, providing a natural pathway for networking multiple photonic chips into a larger distributed processor.

The weak interactions of photons, however, are a double-edged sword. While weak environmental coupling helps protect photonic qubits from decoherence, photons also \hyperref[subsec:entangling_challenge]{barely interact with one another}. The latter makes deterministic entangling gates between two photonic qubits difficult to implement. Consequently, the architecture of a photonic quantum computer is largely defined by how it generates and utilizes entanglement. Each approach discussed in this chapter can be viewed as a different strategy for overcoming this central obstacle.

Photons are also uniquely well suited to measurement-based quantum computing. Measuring a photon typically destroys it, which is not a drawback in a paradigm where each qubit is measured only once. Moreover, the entangled resource state can be generated offline ahead of time, even via probabilistic operations, before the computation begins~\cite{Browne2005}. Section~\ref{sec:architectures} describes how such resource states are built, either from \hyperref[subsec:emitter_assisted]{quantum emitters} or by \hyperref[subsec:cluster_fusion]{fusing} small entangled states.

Because both the gate model and measurement-based quantum computing are universal, they can execute the same class of algorithms. Beyond simulating quantum systems, notable applications include \hyperref[subsec:why_speedup]{Shor's algorithm} for integer factoring, which threatens Rivest--Shamir--Adleman (RSA)  encryption~\cite{Shor1997}, the \hyperref[subsec:why_speedup]{Harrow--Hassidim--Lloyd (HHL) algorithm} for solving linear systems of equations~\cite{Harrow2009} and heuristic approaches to financial problems such as portfolio optimization~\cite{Herman2023}. However, each of these potential speedups comes with important caveats. Shor's algorithm needs a large-scale, fault-tolerant quantum computer, and HHL requires suitable matrix properties as well as efficient data loading and readout, as we discuss in Section~\ref{subsec:why_speedup}. For portfolio optimization, a definitive quantum advantage has yet to be demonstrated~\cite{Herman2023}.

\subsection{Contents of the chapter}
\label{subsec:contents}

The remainder of this chapter traces the path from a single photon to a full-scale quantum computer. Section~\ref{sec:principles} establishes the fundamentals, namely how quantum information is encoded in optical modes, how basic optical elements manipulate it and why entangling photonic qubits is hard. Section~\ref{sec:architectures} examines four approaches to building photonic quantum computers: gate-based linear optics, cluster-state and fusion-based schemes, quantum-emitter-assisted approaches, and continuous-variable architectures. Section~\ref{sec:sampling} introduces boson sampling and its role in demonstrating quantum computational advantage. Section~\ref{sec:applications} then turns to problems of practical interest, such as simulating molecules and quantum dynamics. Because useful computation demands reliable hardware, Section~\ref{sec:error_correction} analyzes how noise degrades photonic processors and how error mitigation and error correction can counteract it. Finally, Section~\ref{sec:conclusions} summarizes the key takeaways and outlines the remaining obstacles to scaling up.
\section{Principles of Photonic Quantum Computing}
\label{sec:principles}

To understand how a quantum computer can be built using photons, we first need to answer two basic questions, (1) How do we encode quantum information in light? and (2) How do we manipulate that information? While arbitrary single-qubit gates can be implemented using simple optical elements such as beam splitters and phase shifters (for suitable photonic encodings), entangling gates are much more difficult to realize because photons barely interact with one another. We will see how this difficulty can be overcome by combining quantum interference with measurement and feed-forward techniques.

\subsection{Photonic modes and qubit encoding}
\label{subsec:modes_encoding}

\begin{figure}[t]
    \centering
    \includegraphics[width=0.9\linewidth]{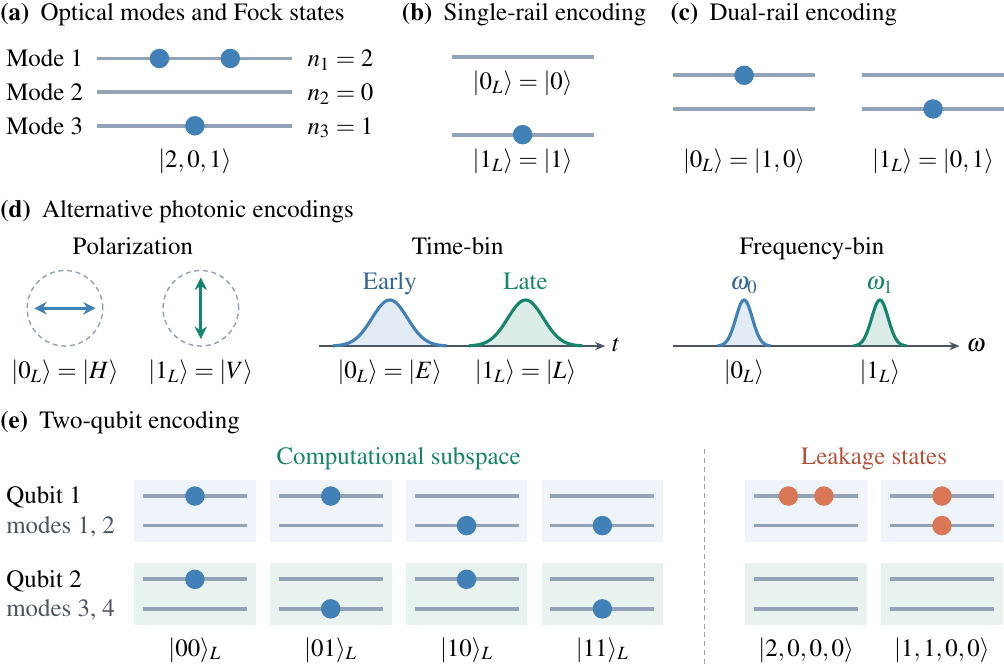}
    \caption{\textbf{Photonic modes and qubit encoding.} (a) Three optical modes in the Fock state $|2,0,1\rangle$. Filled circles denote photons and $n_j$ is the occupation number of mode $j$. (b) Single-rail encoding, in which the absence or presence of a photon in one mode defines the logical basis states. (c) Dual-rail encoding, in which a single photon occupies one of two spatial modes. (d) The two modes can instead be distinguished by polarization, arrival time, or frequency. Blue and green denote alternative modes of a single photon, not two photons. (e) Two dual-rail qubits in four spatial modes. Computational basis states have exactly one photon in each pair of modes, whereas leakage states such as $|2,0,0,0\rangle$ and $|1,1,0,0\rangle$ violate this condition.}
    \label{fig:photonic_encoding}
\end{figure}

Consider a simple optical system consisting of three separate waveguides, each supporting a single optical mode. Suppose we prepare two photons in the first waveguide, no photons in the second, and one photon in the third, as shown in Fig.~\ref{fig:photonic_encoding}(a). In quantum optics, we represent this state as $|2,0,1\rangle$, where each number specifies how many photons occupy the corresponding optical mode. Such a state with a definite number of photons in each mode is known as a Fock state. In this example, the three optical modes are distinguished by their spatial paths. However, different optical modes do not necessarily correspond to different paths. For example, horizontally and vertically polarized light propagating along the same spatial path can be regarded as two distinct optical modes. Additionally, optical modes can also be distinguished by their temporal or spectral profiles.

For each optical mode, the possible photon occupation numbers are $0,1,2,\ldots$, corresponding to the Fock states $\{|0\rangle,|1\rangle,|2\rangle,\ldots\}$. Mathematically, these states form the basis of the Hilbert space of a quantum harmonic oscillator~\cite{Gerry2005}. The state containing exactly $n$ photons in a given mode can be written as
\begin{equation}
    |n\rangle=\frac{(\hat{a}^{\dagger})^n}{\sqrt{n!}}|0\rangle,
\end{equation}
where $\hat{a}^{\dagger}$ is the photon creation operator associated with the mode and $|0\rangle$ is the vacuum state. More generally, for an optical system consisting of $m$ orthogonal modes, a Fock basis state is given by
\begin{equation}
    |n_1,n_2,\ldots,n_m\rangle=\prod_{j=1}^{m}\frac{(\hat{a}_j^{\dagger})^{n_j}}{\sqrt{n_j!}}|0\rangle.
\end{equation}

Let us now consider a simpler optical system consisting of just two waveguides and a single photon. If the photon occupies the first waveguide, the state is $|1,0\rangle$, whereas if it occupies the second waveguide, the state is $|0,1\rangle$. Since these are two orthogonal quantum states, we can use them as the basis states of a qubit,
\begin{equation}
    |0_L\rangle=|1,0\rangle,\qquad |1_L\rangle=|0,1\rangle,
\end{equation}
where the subscript $L$ denotes a logical state. Just as a qubit can be in a superposition of its two basis states, the photon can be in a coherent superposition of occupying the two waveguides,
\begin{equation}
    |\psi_L\rangle=\alpha|1,0\rangle+\beta|0,1\rangle,
\end{equation}
with $|\alpha|^2+|\beta|^2=1$. In this way, we have encoded a qubit using a single photon and two spatial modes, as shown in Fig.~\ref{fig:photonic_encoding}(c). This encoding is known as \emph{dual-rail encoding}~\cite{Kok2007} and is particularly convenient in integrated photonics, where the two spatial modes can be implemented as two waveguides on a photonic chip~\cite{Flamini2019}. An important advantage of dual-rail encoding is that photon loss maps the encoded state outside the computational subspace, potentially allowing the loss to be identified as an erasure error. However, detecting such errors without destroying the remaining quantum information requires appropriate heralding or quantum error-correction protocols.
 A lost photon leaves both modes empty, which lies outside the qubit space and can be identified through photon-number measurements. In single-rail encoding shown in Fig.~\ref{fig:photonic_encoding}(b), a lost photon instead turns $|1_L\rangle$ into $|0_L\rangle$ and acts as an undetected logical error~\cite{Ralph2010}.

Do we really need two separate spatial paths to encode a photonic qubit? Recall that two optical modes can also be distinguished by their polarizations. A single photon propagating along one spatial path can therefore carry a qubit if we choose its horizontal and vertical polarization states as the logical basis states, $|0_L\rangle=|H\rangle$ and $|1_L\rangle=|V\rangle$. This is known as \emph{polarization encoding}.

Another possibility is to encode quantum information in the arrival time of a photon. Suppose a photon can arrive at a detector within one of two well-separated time windows. We can assign the early and late temporal modes to the logical basis states, $|0_L\rangle=|E\rangle$ and $|1_L\rangle=|L\rangle$, respectively. This is known as \emph{time-bin encoding}. Similarly, a qubit can be encoded using two orthogonal optical modes centered at different frequencies, an approach known as \emph{frequency-bin encoding}~\cite{Lukens2017}. Although the encoding schemes shown in Fig.~\ref{fig:photonic_encoding}(d) use different physical degrees of freedom, they share the same underlying principle: a single photon occupying a coherent superposition of two orthogonal optical modes.

There are also ways to encode quantum information that do not rely on this two-mode construction. In \emph{single-rail encoding} [Fig.~\ref{fig:photonic_encoding}(b)], the presence or absence of a photon in a single optical mode defines the two logical basis states, $|0_L\rangle=|0\rangle$ and $|1_L\rangle=|1\rangle$. Beyond these discrete-variable encodings, one can also exploit the continuous degrees of freedom of an optical mode, such as its field quadratures, for quantum information processing~\cite{Weedbrook2012}.

Having seen how a single photon can carry a qubit, let us consider how to construct a register of multiple qubits. Using dual-rail encoding, we assign two spatial modes to each qubit, with exactly one photon occupying each pair of modes. An $N$-qubit register therefore requires $N$ photons and $2N$ spatial modes for its encoding. For example, two dual-rail qubits are encoded using two photons in four spatial modes, with the computational basis states given by
\begin{equation}
    |00\rangle_L=|1,0,1,0\rangle,\quad |01\rangle_L=|1,0,0,1\rangle,\quad |10\rangle_L=|0,1,1,0\rangle,\quad |11\rangle_L=|0,1,0,1\rangle.
\end{equation}
An important distinction, illustrated in Fig.~\ref{fig:photonic_encoding}(e), is that the computational subspace of the two encoded qubits is only a subset of the full optical Hilbert space. For example, the states $|2,0,0,0\rangle$ and $|1,1,0,0\rangle$ are physically allowed but violate the encoding requirement of exactly one photon per pair of modes. A deterministic logical gate must therefore map any input state in the computational subspace to an output state within the same subspace. Having established how qubits are encoded in optical modes, let us now examine how simple optical elements can be used to implement quantum gates.

\subsection{Linear optical transformations}
\label{subsec:linear_optics}

\begin{figure}
    \centering
    \includegraphics[width=0.9\linewidth]{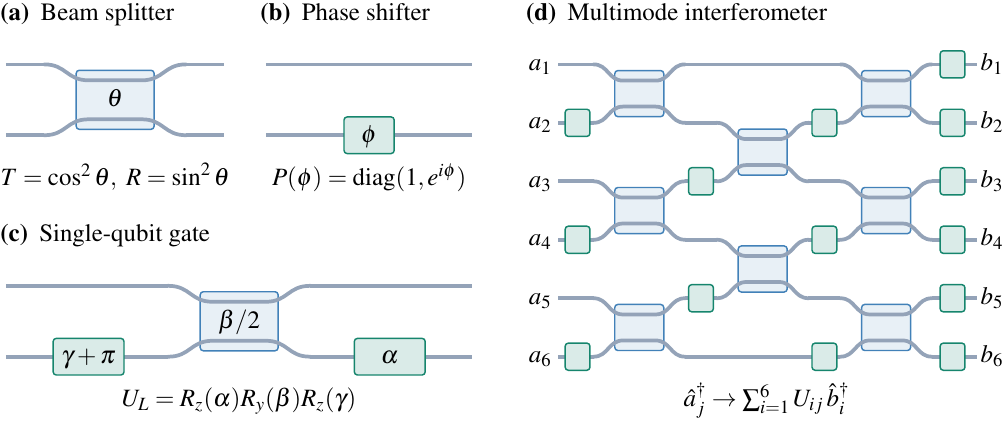}
    \caption{\textbf{Linear optical transformations.} (a) A beam splitter couples two waveguides, with transmissivity $T$ and reflectivity $R$ set by $\theta$. (b) A phase shifter applies a relative phase $\phi$ to the second mode. (c) An arbitrary single-qubit gate, up to a global phase, built from one beam splitter and two phase shifters. (d) Example of a six-mode interferometer with three layers, where blue and green boxes denote beam splitters and phase shifters with independently chosen parameters. An arbitrary $m\times m$ unitary can be implemented with $m$ layers in the rectangular configuration~\cite{Clements2016}.}
    \label{fig:linear_transformation}
\end{figure}

Consider a dual-rail qubit in an arbitrary state $|\psi_L\rangle=\alpha|1,0\rangle+\beta|0,1\rangle$. How can we manipulate the amplitudes of the two logical basis states? To do so, we need an optical element that couples the two spatial modes, allowing a photon entering either input port to leave through either output port. Such an element is known as a \emph{beam splitter}~\cite{Gerry2005}. In free-space optics, a beam splitter partially transmits and partially reflects incident light. On a photonic chip, a similar operation can be realized by bringing two waveguides close to each other so that light can couple between them, as illustrated in Fig.~\ref{fig:linear_transformation}(a).

Let $T$ and $R$ denote the transmissivity and reflectivity of a beam splitter, respectively, with $T+R=1$ in the absence of photon loss. Suppose we send a single photon into the first input port. If we place a detector at each output port, the photon will be detected at the first output port with probability $T$ and at the second with probability $R$. Before detection, however, the photon is in a coherent superposition of the two output modes. With a suitable choice of phase convention, the transformation can be written as
\begin{equation}
    |1,0\rangle\longrightarrow\sqrt{T}|1,0\rangle+\sqrt{R}|0,1\rangle.
\end{equation}
To describe the action of the beam splitter on both input modes, we introduce a parameter $\theta$ such that $T=\cos^2\theta$ and $R=\sin^2\theta$. The corresponding unitary matrix can be written as~\cite{Kok2007}
\begin{equation}
    B(\theta)=\begin{pmatrix}\cos\theta&\sin\theta\\\sin\theta&-\cos\theta\end{pmatrix}.
    \label{eq:principles_beam_splitter}
\end{equation}
Applying this matrix to an arbitrary dual-rail qubit state, we obtain
\begin{equation}
    \alpha|0_L\rangle+\beta|1_L\rangle\longrightarrow(\alpha\cos\theta+\beta\sin\theta)|0_L\rangle+(\alpha\sin\theta-\beta\cos\theta)|1_L\rangle.
\end{equation}
By varying the transmissivity and reflectivity of the beam splitter, we can thus control the mixing of the two logical basis states. As a familiar example, consider a balanced (50:50) beam splitter, for which $\theta=\pi/4$,
\begin{equation}
    B(\pi/4)=\frac{1}{\sqrt{2}}\begin{pmatrix}1&1\\1&-1\end{pmatrix}.
\end{equation}
Under the phase convention adopted here, the balanced beam splitter implements the Hadamard gate. Other commonly used beam-splitter conventions yield equivalent transformations up to appropriate input and output phase shifts. This illustrates how simple optical elements can implement single-qubit quantum gates.

Now consider two photonic qubit states, $|+_L\rangle=(|1,0\rangle+|0,1\rangle)/\sqrt{2}$ and $|-_L\rangle=(|1,0\rangle-|0,1\rangle)/\sqrt{2}$. Although these two states are orthogonal, they give exactly the same photon counting probabilities in the two spatial modes. The difference between them lies entirely in the relative phase. To control this phase, we introduce another simple optical element, known as a \emph{phase shifter}. By changing the optical path length or the refractive index along one of the two paths, we can introduce a controllable phase $\phi$ between the two modes. Placing a phase shifter in the second path, as shown in Fig.~\ref{fig:linear_transformation}(b), gives the transformation
\begin{equation}
    \alpha|1,0\rangle+\beta|0,1\rangle\longrightarrow\alpha|1,0\rangle+e^{i\phi}\beta|0,1\rangle.
\end{equation}
The corresponding matrix in the logical basis is
\begin{equation}
    P(\phi)=\begin{pmatrix}1&0\\0&e^{i\phi}\end{pmatrix}.
\end{equation}
For example, choosing $\phi=\pi$ gives the Pauli $Z$ gate, which transforms $|+_L\rangle$ into $|-_L\rangle$ and vice versa.

With these two optical elements at our disposal, can we implement an arbitrary single-qubit gate? Recall that any single-qubit unitary operation can be decomposed, up to a global phase, into three rotations,
\begin{equation}
    U_L=R_z(\alpha)R_y(\beta)R_z(\gamma),
\end{equation}
where $R_j(\vartheta)=\exp(-i\vartheta\sigma_j/2)$ denotes a rotation of the Bloch vector about the $j$ axis by an angle $\vartheta$. The phase shifter directly implements a $Z$ rotation up to a global phase, $P(\phi)=e^{i\phi/2}R_z(\phi)$, while a beam splitter combined with a Pauli $Z$ gate gives $B(\theta)Z=R_y(2\theta)$. Therefore, by combining beam splitters and phase shifters as shown in Fig.~\ref{fig:linear_transformation}(c), we can implement arbitrary single-qubit unitary operations on a dual-rail qubit~\cite{Kok2007}.

We have seen that beam splitters and phase shifters can be combined to realize arbitrary unitary transformations between two optical modes. Can the same idea be extended to an arbitrary number of modes? In 1994, Reck et al. showed that any $m\times m$ unitary matrix can be realized using a network of beam splitters and phase shifters arranged in a triangular configuration~\cite{Reck1994}. In 2016, Clements et al. proposed an alternative rectangular configuration with a smaller optical depth~\cite{Clements2016}; a three-layer example is shown in Fig.~\ref{fig:linear_transformation}(d). Thus, by appropriately arranging and controlling these two types of optical elements, we can construct an arbitrary lossless linear optical network.

Given an optical network described by an $m\times m$ unitary matrix $U$, how does it transform a quantum state containing multiple photons? For a single photon, $U_{ij}$ is simply the probability amplitude for the photon to enter through input mode $j$ and leave through output mode $i$. In terms of photon creation operators, this transformation is expressed as
\begin{equation}
    \hat{a}_j^\dagger\longrightarrow\sum_{i=1}^{m}U_{ij}\hat{b}_i^\dagger,
    \label{eq:principles_linear_optical_transformation}
\end{equation}
where $\hat{a}_j^\dagger$ and $\hat{b}_i^\dagger$ denote the creation operators associated with the input and output modes, respectively. For an input state containing multiple photons, the output state is obtained by applying this transformation to every creation operator in the input state. Importantly, regardless of how many photons enter the network, their collective evolution is completely determined by the same $m\times m$ matrix $U$. Since the creation operators transform linearly and the total photon number is conserved, such transformations are referred to as \emph{passive linear optical transformations}.

For a single dual-rail qubit, the ability to implement arbitrary unitary transformations between two optical modes is sufficient to realize arbitrary single-qubit gates. Given that we can also implement arbitrary unitary transformations among a larger number of optical modes, can we use linear optics alone to realize deterministic entangling gates between photonic qubits?

\subsection{The challenge of entangling photonic qubits}
\label{subsec:entangling_challenge}

A simple way to address this question is to consider the task of generating a Bell state from two initially independent photonic qubits. Suppose we encode two qubits using four spatial modes, with modes 1 and 2 assigned to the first qubit and modes 3 and 4 assigned to the second. Our initial state is
\begin{equation}
    |\psi_{\mathrm{in}}\rangle=|00\rangle_L=|1,0,1,0\rangle=\hat{a}_1^\dagger\hat{a}_3^\dagger|0\rangle,
\end{equation}
and our goal is to transform it into the Bell state
\begin{equation}
    |\Phi^+\rangle_L=\frac{|00\rangle_L+|11\rangle_L}{\sqrt{2}}=\frac{\hat{b}_1^\dagger\hat{b}_3^\dagger+\hat{b}_2^\dagger\hat{b}_4^\dagger}{\sqrt{2}}|0\rangle.
\end{equation}
Can we construct a linear optical network that deterministically realizes this transformation without introducing additional photons or performing measurements?

Using the creation operator transformation in Eq.~\eqref{eq:principles_linear_optical_transformation}, the output state of an arbitrary four-mode linear optical network is given by
\begin{equation}
    |\psi_{\mathrm{out}}\rangle=\left(\sum_{i=1}^{4}p_i\hat{b}_i^\dagger\right)\left(\sum_{j=1}^{4}q_j\hat{b}_j^\dagger\right)|0\rangle,
    \label{eq:principles_two_photon_output}
\end{equation}
where $p_i=U_{i1}$ and $q_j=U_{j3}$. Our task is to find a set of coefficients $p_i$ and $q_j$ such that $|\psi_{\mathrm{out}}\rangle=|\Phi^+\rangle_L$. To see whether this is possible, we expand Eq.~\eqref{eq:principles_two_photon_output} and compare the coefficients of the products of creation operators with those of the target Bell state. In particular, the coefficients of $(\hat{b}_1^\dagger)^2$, $\hat{b}_1^\dagger\hat{b}_3^\dagger$, $\hat{b}_1^\dagger\hat{b}_2^\dagger$, $\hat{b}_1^\dagger\hat{b}_4^\dagger$, and $\hat{b}_2^\dagger\hat{b}_4^\dagger$ must satisfy
\begin{subequations}
\label{eq:principles_bell_conditions}
\begin{align}
    p_1q_1&=0,\label{eq:principles_c11}\\
    p_1q_3+p_3q_1&=\frac{1}{\sqrt{2}},\label{eq:principles_c13}\\
    p_1q_2+p_2q_1&=0,\label{eq:principles_c12}\\
    p_1q_4+p_4q_1&=0,\label{eq:principles_c14}\\
    p_2q_4+p_4q_2&=\frac{1}{\sqrt{2}}.\label{eq:principles_c24}
\end{align}
\end{subequations}
Eq.~\eqref{eq:principles_c11} and Eq.~\eqref{eq:principles_c13} require exactly one of $p_1$ and $q_1$ to be nonzero. Without loss of generality, we assume $p_1\neq0$ and $q_1=0$. Eq.~\eqref{eq:principles_c12} and Eq.~\eqref{eq:principles_c14} then require $q_2=q_4=0$, which immediately contradicts Eq.~\eqref{eq:principles_c24}. Thus, no such set of coefficients exists, regardless of our choice of the optical unitary matrix $U$.

This argument is not restricted to the Bell state. Recall that any entangled pure state of two qubits can be transformed by local unitary operations into its Schmidt form, $\lambda_0|00\rangle_L+\lambda_1|11\rangle_L$, with both Schmidt coefficients nonzero. The above contradiction remains valid when $1/\sqrt{2}$ in Eq.~\eqref{eq:principles_c13} and Eq.~\eqref{eq:principles_c24} is replaced by $\lambda_0$ and $\lambda_1$, respectively. Since arbitrary local unitary operations are available through linear optics, we conclude that passive linear optics alone cannot deterministically transform a product state of two dual-rail qubits into an entangled state~\cite{Kok2007}. This does not rule out quantum correlations between optical modes, such as those arising from Hong--Ou--Mandel interference~\cite{HOM1987}, but highlights the distinction between unitary transformations of optical modes and unitary gates on encoded qubits.

What is missing from passive linear optics that prevents us from implementing entangling gates? Consider the controlled-$Z$ (CZ) gate, which changes the sign of $|11\rangle_L$ while leaving the other three logical basis states unchanged. A phase shifter placed in mode 4 can change the sign of $|11\rangle_L$, but it also changes the sign of $|01\rangle_L$. To implement the CZ gate, the phase acquired by a photon in mode 4 must depend on whether another photon occupies mode 2. This requires an operation that cannot be provided by an ordinary phase shifter.

Suppose we introduce an interaction between these two optical modes described by the Hamiltonian
\begin{equation}
    H_{\mathrm{int}}=\hbar\chi\hat{n}_2\hat{n}_4,
\end{equation}
where $\hat{n}_j=\hat{a}_j^\dagger\hat{a}_j$ is the photon number operator of mode $j$ and $\chi$ is the interaction strength. Among the four computational basis states, only $|11\rangle_L$ has a nonzero value of $n_2n_4$. Choosing an interaction time such that $\chi t=\pi$, the corresponding time-evolution operator within the computational subspace becomes
\begin{equation}
    U_{\mathrm{int}}(t)=e^{-i\chi t\hat{n}_2\hat{n}_4}=\begin{pmatrix}1&0&0&0\\0&1&0&0\\0&0&1&0\\0&0&0&-1\end{pmatrix},
\end{equation}
which is precisely the CZ gate. The interaction term $\hat{n}_2\hat{n}_4$ thus provides what is missing from passive linear optics: a conditional phase shift that enables an entangling gate. Together with the single-qubit gates discussed earlier, such an interaction would be sufficient for universal quantum computation.

The problem, however, is that photons barely interact with one another. Although an interaction of the form $\hat{n}_2\hat{n}_4$ can in principle arise from an optical nonlinearity known as the \emph{cross-Kerr effect}, realizing it with sufficient strength and fidelity at the single-photon level remains extremely challenging~\cite{Shapiro2006}. Can we nevertheless implement entangling gates without relying on direct photon--photon interactions? 

One approach is to use a matter system to mediate interactions between photons~\cite{Duan2004}. While this avoids the need for direct photon--photon interactions, it still requires coherent and well-controlled light--matter interactions. Can we instead implement entangling gates using only the linear optical elements introduced earlier, together with auxiliary photons and measurements? In 2001, Knill, Laflamme, and Milburn showed that this is indeed possible~\cite{Knill2001}. Let us now examine how measurement and feed-forward can give rise to effective entangling operations between photonic qubits.

\subsection{Measurement and feed-forward}
\label{subsec:measurement_feedforward}

In the previous discussion, we required a deterministic quantum gate to map every input state in the computational subspace to an output state within the same subspace. What happens if we relax this requirement? Suppose we allow the optical network to generate states outside the computational subspace, but retain only those measurement outcomes in which exactly one photon is detected in each pair of modes. This procedure of selecting particular measurement outcomes is known as \emph{postselection}.

\begin{figure}
    \centering
    \includegraphics[width=0.9\linewidth]{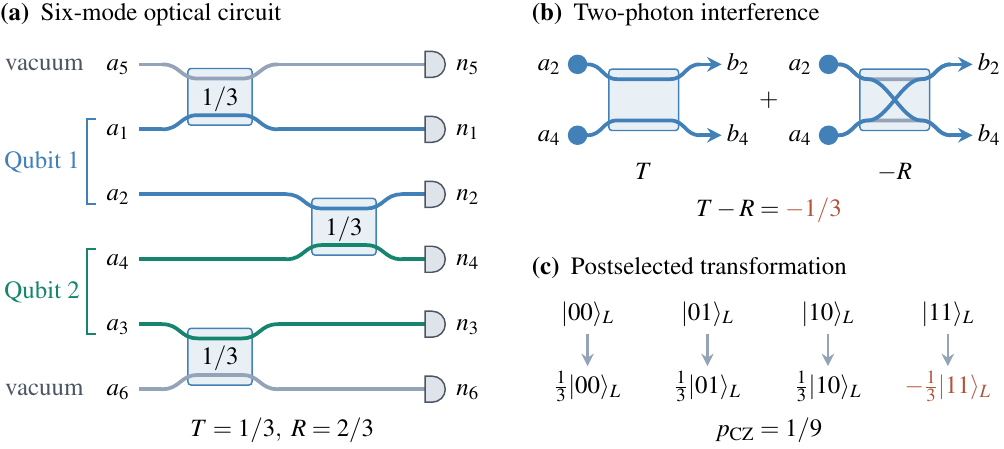}
    \caption{\textbf{Postselected CZ gate.} (a) Optical circuit with three identical beam splitters. Blue and green waveguides carry the first and second dual-rail qubits, and grey waveguides are additional modes initially in the vacuum state. Modes are ordered so that coupled modes are adjacent. An event is retained only if $n_1+n_2=1$ and $n_3+n_4=1$. (b) For the input $|11\rangle_{L}$, two indistinguishable processes satisfy this condition: both photons are transmitted (left) or both are reflected (right). Their amplitudes interfere to give $T-R=-1/3$. Events with both photons in the same output mode are discarded. (c) Resulting unnormalized transformation of the computational basis states, equivalent to a CZ gate with success probability $1/9$.}
    \label{fig:postselected_cz}
\end{figure}

To see how postselection can help us implement an entangling gate, let us return to the task of constructing a CZ gate between two dual-rail qubits. Consider the optical network shown in Fig.~\ref{fig:postselected_cz}(a), consisting of six spatial modes: the four computational modes encoding the two qubits and two additional modes, labeled 5 and 6, initially in the vacuum state. We assume that the two photons are indistinguishable in all degrees of freedom other than their spatial modes. We use three beam splitters with the same transmissivity $T$ and reflectivity $R=1-T$. One couples modes 2 and 4, corresponding to the logical $1$ states of the two qubits, while the other two couple modes 1 and 5, and modes 3 and 6, respectively.

Since the dual-rail encoding requires exactly one photon per qubit, we retain only those output events that satisfy
\begin{equation}
    n_1+n_2=1,\qquad n_3+n_4=1,
\end{equation}
where $n_i$ denotes the number of photons detected in output mode $i$. Because the total photon number is two, these conditions also imply that no photons emerge from modes 5 and 6. All other output events are discarded. Our task is therefore to determine whether the transformation within the computational subspace, conditioned on these measurement outcomes, can realize the CZ gate.

With appropriate phase shifts, the beam splitter coupling modes 2 and 4 implements the transformation
\begin{equation}
    \hat{a}_2^\dagger\longrightarrow\sqrt{T}\hat{b}_2^\dagger+\sqrt{R}\hat{b}_4^\dagger,\qquad \hat{a}_4^\dagger\longrightarrow-\sqrt{R}\hat{b}_2^\dagger+\sqrt{T}\hat{b}_4^\dagger.
\end{equation}
The other two beam splitters implement the transformations
\begin{equation}
    \hat{a}_1^\dagger\longrightarrow\sqrt{T}\hat{b}_1^\dagger+\sqrt{R}\hat{b}_5^\dagger,\qquad \hat{a}_3^\dagger\longrightarrow\sqrt{T}\hat{b}_3^\dagger+\sqrt{R}\hat{b}_6^\dagger.
\end{equation}
In fact, the beam splitter coupling modes 2 and 4 produces the conditional phase shift required for the CZ gate, while the other two beam splitters balance the amplitudes of the four computational basis states.

Let us first consider the input state $|00\rangle_L$, for which the two photons occupy modes 1 and 3. The only output configuration that remains within the computational subspace is the one in which both photons are transmitted, since reflection would cause a photon to leave the computational modes. The retained output is therefore $|00\rangle_L$ with a probability amplitude of $\sqrt{T}\sqrt{T}=T$.

For the input state $|01\rangle_L$, the two photons occupy modes 1 and 4. Again, both photons must be transmitted: reflection of the photon in mode 1 would send it to mode 5, while reflection of the photon in mode 4 would place both photons in the first qubit's pair of modes if the other photon is transmitted. Neither configuration satisfies the postselection conditions. The retained output is thus $|01\rangle_L$ with an amplitude of $T$. By the same argument, the input state $|10\rangle_L$ yields the retained output $|10\rangle_L$ with an amplitude of $T$. For each of these three input states, the probability of remaining within the computational subspace is therefore $T^2$.

The input state $|11\rangle_L$ is different because both photons enter the same beam splitter, coupling modes 2 and 4. As illustrated in Fig.~\ref{fig:postselected_cz}(b), there are now two indistinguishable processes that satisfy the postselection conditions: both photons are transmitted, or both photons are reflected. Their probability amplitudes interfere, as can be seen from the transformation
\begin{align}
    \hat{a}_2^\dagger\hat{a}_4^\dagger|0\rangle
    &\longrightarrow(\sqrt{T}\hat{b}_2^\dagger+\sqrt{R}\hat{b}_4^\dagger)(-\sqrt{R}\hat{b}_2^\dagger+\sqrt{T}\hat{b}_4^\dagger)|0\rangle\\
    &=(T-R)\hat{b}_2^\dagger\hat{b}_4^\dagger|0\rangle+\sqrt{TR}\left[(\hat{b}_4^\dagger)^2-(\hat{b}_2^\dagger)^2\right]|0\rangle.
\end{align}
Only the first term belongs to the computational subspace. The remaining two terms describe both photons occupying the same output mode and are therefore discarded. The retained output is $|11\rangle_L$ with an amplitude of $T-R$, rather than $T$, and the corresponding success probability is $(T-R)^2$.

\begin{figure}
    \centering
    \includegraphics[width=0.9\linewidth]{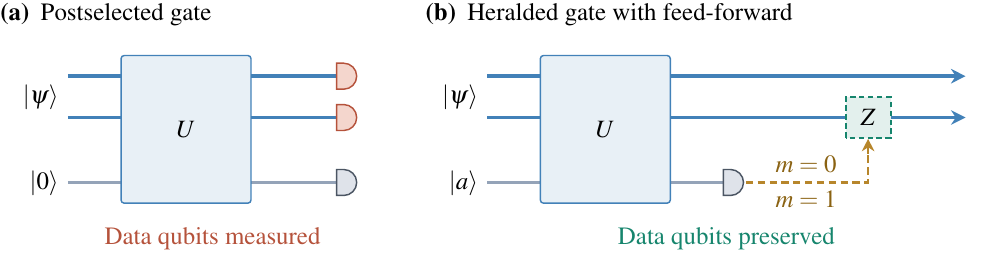}
    \caption{\textbf{Postselected and heralded gates.} Each blue line represents a data qubit. (a) In the postselected gate of Fig.~\ref{fig:postselected_cz}, success is determined by detecting the data qubits themselves, which destroys them. (b) In a heralded gate, only the ancillary system, prepared in $|a\rangle$, is measured, leaving the data qubits available for subsequent operations. The outcome $m$ is sent as a classical signal (dashed arrow) to control a Pauli $Z$ on the second qubit (dashed box), which is applied for $m=1$ and omitted for $m=0$. Both outcomes yield the CZ gate.}
    \label{fig:feedforward}
\end{figure}

Combining the retained components for all four computational basis states, we obtain the unnormalized conditional transformation
\begin{equation}
    |00\rangle_L\longrightarrow T|00\rangle_L,\quad |01\rangle_L\longrightarrow T|01\rangle_L,\quad |10\rangle_L\longrightarrow T|10\rangle_L,\quad |11\rangle_L\longrightarrow(T-R)|11\rangle_L.
\end{equation}
To realize the CZ gate, all four amplitudes must have the same magnitude, with only the amplitude of $|11\rangle_L$ carrying a negative sign. We therefore require
\begin{equation}
    T-R=-T.
\end{equation}
Using $T+R=1$, we obtain $T=1/3$ and $R=2/3$. The effective operation conditioned on successful postselection is thus
\begin{equation}
    K_{\mathrm{CZ}}=\frac{1}{3}\begin{pmatrix}1&0&0&0\\0&1&0&0\\0&0&1&0\\0&0&0&-1\end{pmatrix}.
\end{equation}
For any normalized two-qubit input state $|\psi\rangle$, the probability of successful postselection is
\begin{equation}
    p_{\mathrm{CZ}}=\langle\psi|K_{\mathrm{CZ}}^\dagger K_{\mathrm{CZ}}|\psi\rangle=\frac{1}{9}.
\end{equation}
Upon normalization, the retained computational component is precisely $\mathrm{CZ}|\psi\rangle$. We have thus realized a postselected CZ gate with an input-independent success probability of $1/9$ [Fig.~\ref{fig:postselected_cz}(c)] using only passive linear optics and photon detection~\cite{Hofmann2002,Ralph2002}.

The limitation of this scheme is that determining whether the output lies within the computational subspace requires detecting the computational photons themselves. Measuring modes 5 and 6 alone cannot rule out noncomputational output states such as $|0,2,0,0\rangle$ and $|0,0,0,2\rangle$, since neither state contains a photon in the additional modes. Consequently, although postselection realizes the desired CZ transformation, the output qubits are destroyed by photon detection [Fig.~\ref{fig:feedforward}(a)] and cannot be used for subsequent quantum gates. Can we determine whether an entangling gate has succeeded without measuring its output qubits?

The key is to introduce ancillary photons (\emph{ancillas}) whose measurement outcomes indicate whether the gate has succeeded. Consider a system $S$ prepared in an arbitrary computational state $|\psi\rangle_S$ and an ancillary system $A$ prepared in a known state $|a\rangle_A$. After applying a joint unitary transformation $\mathcal{U}$ to the two systems, we measure only the ancillary system. For a measurement outcome $m$ corresponding to the ancillary state $|m\rangle_A$, the unnormalized state of the system becomes
\begin{equation}
    |\widetilde{\psi}_m\rangle_S=\langle m|_A\mathcal{U}\left(|\psi\rangle_S\otimes|a\rangle_A\right)=K_m|\psi\rangle_S,
    \label{eq:principles_conditional_operation}
\end{equation}
where $K_m=\langle m|_A\mathcal{U}|a\rangle_A$ is the effective operation on the system conditioned on the measurement outcome $m$. The probability of obtaining this outcome is
\begin{equation}
    p_m={}_S\langle\psi|K_m^\dagger K_m|\psi\rangle_S.
\end{equation}
Unlike $\mathcal{U}$, the conditional operation $K_m$ is not necessarily unitary. By combining linear optical transformations with ancillary measurements, we can realize entangling operations that cannot be implemented using linear optics alone~\cite{Knill2001,Kok2007}.

Suppose, for example, that a particular ancillary measurement outcome $m$ corresponds to the conditional operation
\begin{equation}
    K_m=c_m U_{\mathrm{CZ}}
\end{equation}
within the computational subspace. This outcome indicates that the CZ gate has succeeded, with an input-independent probability $p_m=|c_m|^2$. Unlike the postselected CZ gate discussed above, the success of the gate is determined by measuring the ancilla, leaving the output qubits available for subsequent quantum operations. Such a gate is known as a \emph{heralded} quantum gate.

Do we necessarily need to discard every measurement outcome that does not directly yield the desired gate? Suppose two of the possible ancillary measurement outcomes, labeled $m=0$ and $m=1$, correspond to the conditional operations
\begin{equation}
    K_0=c_0U_{\mathrm{CZ}},\qquad K_1=c_1(I\otimes Z)U_{\mathrm{CZ}}.
\end{equation}
The outcome $m=0$ directly gives the desired CZ gate, whereas the outcome $m=1$ introduces an additional Pauli $Z$ operation on the second qubit [Fig.~\ref{fig:feedforward}(b)]. Since the measurement outcome is known, we can correct the latter by applying a phase shift of $\pi$ to the logical $1$ rail of the second qubit, giving
\begin{equation}
    (I\otimes Z)K_1=c_1U_{\mathrm{CZ}}.
\end{equation}
Both measurement outcomes can therefore be used to realize the desired gate, increasing the success probability from $|c_0|^2$ to $|c_0|^2+|c_1|^2$. This technique of using measurement outcomes to control subsequent quantum operations is known as \emph{feed-forward}.

Not every measurement outcome, however, corresponds to a correctable operation. If each heralded entangling gate independently succeeds with probability $p<1$, a circuit requiring $N$ such gates to succeed has an overall success probability of $p^N$. The question is then no longer how to implement an entangling gate, but how to build a scalable quantum computer using probabilistic entangling gates. We now examine how different photonic quantum computing architectures address this challenge.
\section{Photonic Quantum Computing Architectures}
\label{sec:architectures}

Suppose an optical gate fails in the middle of a quantum computation. Even if we know that the gate has failed, we may not be able to recover the quantum state on which it acted. By contrast, if the gate is used to prepare a known entangled state before it is needed, we can simply discard the unsuccessful attempt and try again without disturbing the computation. This distinction between performing quantum gates and preparing entangled resource states is central to several architectures for photonic quantum computing.

\subsection{Gate-based linear optical quantum computing}
\label{subsec:gate_based}

How can a quantum gate performed on an entangled resource state implement the same gate on an unknown input state? The answer lies in a technique known as gate teleportation, which plays a central role in the scheme proposed by Knill, Laflamme, and Milburn (KLM) in 2001~\cite{Knill2001}. To understand this technique, let us first examine how quantum teleportation can be implemented using linear optics.

\begin{figure}[t]
    \centering
    \includegraphics[width=0.9\linewidth]{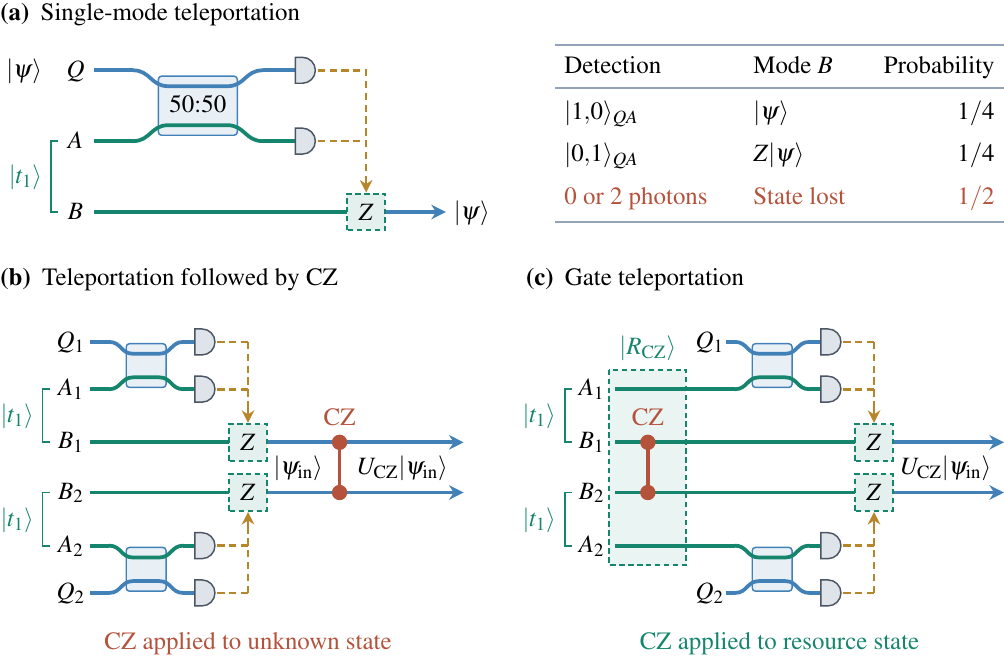}
    \caption{\textbf{Optical teleportation and gate teleportation.} Blue and green lines denote modes carrying the input state and the entangled resource state, respectively. Dashed arrows denote classical signals, and dashed boxes labeled $Z$ denote corrections applied only when required by the measurement outcome. (a) Teleportation of a single-mode state $|\psi\rangle$ from mode $Q$ to mode $B$. Detecting exactly one photon transfers the state, up to a $Z$ correction, with a total probability of $1/2$. (b) Two modes are teleported independently, followed by a CZ gate. A failed CZ gate may destroy the unknown state. (c) The CZ gate is instead applied to modes $B_1$ and $B_2$ before teleportation, producing the resource state $|R_{\mathrm{CZ}}\rangle$. A failed attempt can be discarded and repeated before the input state is involved.}
    \label{fig:gate_teleportation}
\end{figure}

Suppose we wish to transfer the state of an optical mode, $|\psi\rangle_Q=\alpha|0\rangle_Q+\beta|1\rangle_Q$, to another optical mode. We begin by preparing two additional modes, labeled $A$ and $B$, in the entangled state
\begin{equation}
    |t_1\rangle_{AB}=\frac{|1,0\rangle_{AB}+|0,1\rangle_{AB}}{\sqrt{2}},
\end{equation}
which can be generated by sending a single photon through a balanced beam splitter. The initial state of the three modes is then
\begin{equation}
    |\psi\rangle_Q|t_1\rangle_{AB}=\frac{1}{\sqrt{2}}\left(\alpha|0,0\rangle_{QA}|1\rangle_B+\alpha|0,1\rangle_{QA}|0\rangle_B+\beta|1,0\rangle_{QA}|1\rangle_B+\beta|1,1\rangle_{QA}|0\rangle_B\right).
\end{equation}
We now couple modes $Q$ and $A$ through a balanced beam splitter and measure the photon numbers in its two output ports [Fig.~\ref{fig:gate_teleportation}(a)]. Since the beam splitter preserves the total photon number, detecting zero photons projects mode $B$ onto $|1\rangle_B$, whereas detecting two photons projects it onto $|0\rangle_B$. In either case, the original superposition is lost and cannot be recovered. The remaining possibility is to detect exactly one photon, for which the second and third terms of the above state contribute coherently. Using the beam splitter transformations
\begin{equation}
    |0,1\rangle_{QA}\longrightarrow\frac{|1,0\rangle_{QA}+|0,1\rangle_{QA}}{\sqrt{2}},\qquad |1,0\rangle_{QA}\longrightarrow\frac{|1,0\rangle_{QA}-|0,1\rangle_{QA}}{\sqrt{2}},
\end{equation}
we obtain the corresponding output component
\begin{equation}
    \frac{1}{2}|1,0\rangle_{QA}\left(\alpha|0\rangle_B+\beta|1\rangle_B\right)+\frac{1}{2}|0,1\rangle_{QA}\left(\alpha|0\rangle_B-\beta|1\rangle_B\right).
\end{equation}
If the photon is detected in the first output port, mode $B$ acquires the original state $|\psi\rangle$. If it is detected in the second output port, mode $B$ acquires the state $Z|\psi\rangle$, which can be corrected by applying a phase shift of $\pi$. Each of these outcomes occurs with a probability of $1/4$, giving an overall teleportation success probability of $1/2$.

Unlike standard quantum teleportation, which assumes a complete Bell-basis measurement, our optical protocol cannot distinguish the two Bell states $(|0,0\rangle\pm|1,1\rangle)/\sqrt{2}$, because passive linear optics and photon counting cannot resolve relative phases between different total photon numbers. The success probability of $1/2$ therefore holds even with ideal optical components.

Let us now see how teleportation can be used to implement a quantum gate. Consider an arbitrary state of two optical modes,
\begin{equation}
    |\psi_{\mathrm{in}}\rangle_Q=a|0,0\rangle_Q+b|0,1\rangle_Q+c|1,0\rangle_Q+d|1,1\rangle_Q,
\end{equation}
where $Q$ denotes the pair of modes $Q_1$ and $Q_2$. Our goal is to apply a CZ operation, which changes the sign of the last term. In dual-rail encoding, this operation is precisely the \hyperref[subsec:entangling_challenge]{conditional phase shift} required between the two logical 1 modes, with the other two modes left untouched.

One possible procedure is to teleport modes $Q_1$ and $Q_2$ independently to two new modes, $B_1$ and $B_2$, and then apply a heralded CZ gate between them [Fig.~\ref{fig:gate_teleportation}(b)]. This procedure requires two entangled resource states,
\begin{equation}
    |t_1\rangle_{A_1B_1}|t_1\rangle_{A_2B_2}=\frac{1}{2}\left(|0,0\rangle_A|1,1\rangle_B+|0,1\rangle_A|1,0\rangle_B+|1,0\rangle_A|0,1\rangle_B+|1,1\rangle_A|0,0\rangle_B\right),
\end{equation}
where $A$ and $B$ denote the pairs of modes $A_1,A_2$ and $B_1,B_2$, respectively. The teleportation measurements act on $Q_1,A_1$ and $Q_2,A_2$, whereas the CZ gate acts on $B_1,B_2$. Since these operations act on different sets of modes, their order can be exchanged. Moreover, the conditional $Z$ corrections required for teleportation commute with the CZ gate. We can therefore apply the CZ gate to modes $B_1,B_2$ before performing the teleportation measurements [Fig.~\ref{fig:gate_teleportation}(c)], producing the entangled resource state
\begin{equation}
    |R_{\mathrm{CZ}}\rangle=\frac{1}{2}\left(-|0,0\rangle_A|1,1\rangle_B+|0,1\rangle_A|1,0\rangle_B+|1,0\rangle_A|0,1\rangle_B+|1,1\rangle_A|0,0\rangle_B\right).
\end{equation}

To see explicitly what happens when we teleport the input state through this resource state, consider the combined state $|\psi_{\mathrm{in}}\rangle_Q|R_{\mathrm{CZ}}\rangle$. For both teleportation operations to succeed, exactly one photon must be detected in each pair of measured modes, $Q_1,A_1$ and $Q_2,A_2$. Only four terms of the combined state satisfy these conditions:
\begin{equation}
    \frac{1}{2}\left(a|0,0\rangle_Q|1,1\rangle_A|0,0\rangle_B+b|0,1\rangle_Q|1,0\rangle_A|0,1\rangle_B+c|1,0\rangle_Q|0,1\rangle_A|1,0\rangle_B-d|1,1\rangle_Q|0,0\rangle_A|1,1\rangle_B\right).
\end{equation}
Suppose both teleportation measurements detect a photon in the first output port of their respective beam splitters, corresponding to projection onto $(|0,1\rangle+|1,0\rangle)/\sqrt{2}$ for each measured pair. Each projection contributes a factor of $1/\sqrt{2}$, leaving the unnormalized state
\begin{equation}
    \frac{1}{4}\left(a|0,0\rangle_B+b|0,1\rangle_B+c|1,0\rangle_B-d|1,1\rangle_B\right)=\frac{1}{4}U_{\mathrm{CZ}}|\psi_{\mathrm{in}}\rangle_B.
\end{equation}
The desired CZ operation has thus been performed on the unknown input state, even though the physical CZ gate was applied only to the auxiliary modes before teleportation. The other three successful combinations of measurement outcomes introduce additional local $Z$ operations, which can be removed through \hyperref[subsec:measurement_feedforward]{feed-forward}. This technique of implementing a quantum gate by teleporting a state through a suitably prepared entangled resource state is known as \emph{gate teleportation}~\cite{Gottesman1999}.

What have we gained by exchanging the order of the CZ gate and teleportation? For a single attempt, their combined success probability remains unchanged. However, a failed CZ gate after teleportation may destroy the unknown computational state, forcing us to restart the computation. In contrast, a failed CZ gate during resource-state preparation simply requires another preparation attempt. Once the resource state is successfully prepared, the original CZ success probability only determines the resource preparation overhead, rather than the success probability of the subsequent gate teleportation.

The gate teleportation protocol above still succeeds with a probability of only $1/4$. Can we improve this probability by increasing the success probability of teleportation itself? KLM showed that this can be achieved using larger entangled resource states, such as
\begin{equation}
    |t_2\rangle_{AB}=\frac{1}{\sqrt{3}}\left(|0,0\rangle_A|1,1\rangle_B+|1,0\rangle_A|0,1\rangle_B+|1,1\rangle_A|0,0\rangle_B\right),
\end{equation}
where $A$ and $B$ each contain two optical modes. The input mode and the two modes in $A$ are coupled through a three-mode Fourier interferometer and subsequently measured. Since $A$ can contain zero, one, or two photons, detecting either one or two photons allows both components of the input state to contribute coherently. After a measurement-dependent phase correction, the input state is recovered in the first or second mode of $B$, respectively. Only the detection of zero or three photons leads to failure, with probabilities $|\alpha|^2/3$ and $|\beta|^2/3$. The teleportation success probability is therefore $2/3$.

More generally, KLM constructed an entangled resource state $|t_n\rangle$ containing $n$ photons in $2n$ optical modes, for which teleportation succeeds whenever the total number of detected photons is between $1$ and $n$. The only failure events are the detection of zero or $n+1$ photons, with a combined probability of $1/(n+1)$. The resulting teleportation success probability is
\begin{equation}
    p_{\mathrm{tel}}=\frac{n}{n+1},
\end{equation}
and, by preparing the corresponding entangled resource state for a CZ gate, the success probability of gate teleportation becomes
\begin{equation}
    p_{\mathrm{CZ}}=\left(\frac{n}{n+1}\right)^2.
\end{equation}
The success probability can therefore be made arbitrarily close to unity by increasing the size of the resource state~\cite{Knill2001}.

Together with quantum encoding to handle the remaining gate failures, the KLM scheme established that scalable universal quantum computation is possible using linear optics. The price, however, is the considerable overhead associated with preparing and manipulating large entangled resource states. So far, we have used these states to implement individual gates in a conventional quantum circuit. Could we instead prepare an entangled state that allows us to carry out an entire quantum computation through measurements?

\subsection{Cluster states and fusion-based quantum computing}
\label{subsec:cluster_fusion}

In 2001, Raussendorf and Briegel proposed a model of quantum computation in which a large entangled state is prepared first, and the computation is subsequently carried out through single-qubit measurements~\cite{Raussendorf2001}. This approach is known as \emph{measurement-based quantum computing} (MBQC) or one-way quantum computing. Whereas the KLM scheme prepares and consumes entangled resource states to implement individual quantum gates, MBQC uses a common entangled resource state on which different computations can be performed by changing the measurement pattern.

\begin{figure}
    \centering
    \includegraphics[width=0.9\linewidth]{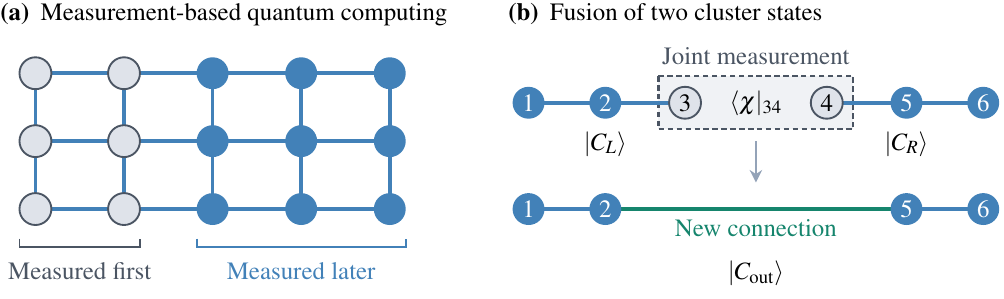}
    \caption{\textbf{Cluster states and fusion.} Circles represent physical qubits, and lines represent CZ operations. Grey circles denote measured qubits. (a) Measurement-based quantum computing on a two-dimensional cluster state, where later measurement bases can depend on earlier outcomes. (b) Fusion of two linear cluster states. Projecting qubits 3 and 4 onto $|\chi\rangle_{34}$ consumes them and creates a new connection between qubits 2 and 5.}
    \label{fig:cluster_fusion}
\end{figure}

The resource state used in their proposal is known as a cluster state. More generally, consider a graph $G=(V,E)$, where each vertex represents a qubit and each edge represents a CZ operation between the corresponding qubits. The associated graph state is defined as
\begin{equation}
    |G\rangle=\prod_{(i,j)\in E}U_{\mathrm{CZ}}^{ij}|+\rangle^{\otimes N},
\end{equation}
where $N$ is the number of vertices and $|+\rangle=(|0\rangle+|1\rangle)/\sqrt{2}$. Cluster states are graph states associated with regular lattice geometries, such as one-dimensional chains and two-dimensional square lattices [Fig.~\ref{fig:cluster_fusion}(a)]. In MBQC, we distinguish between the physical qubits constituting the cluster and the logical qubits representing the quantum information being processed. Similar to the gate teleportation procedure discussed earlier, measurements on the physical qubits allow logical quantum information to be transferred and transformed using pre-existing entanglement. By choosing the measurement bases and adapting them according to previous measurement outcomes, one can perform single-qubit operations along cluster chains, while connections between different chains enable entangling operations. A two-dimensional square-lattice cluster state is sufficient for universal quantum computation~\cite{Raussendorf2001,Briegel2009}.

The entanglement required for computation must, of course, still be physically generated. How can we efficiently prepare a large photonic cluster state when the underlying entangling operations are probabilistic? Rather than constructing the entire cluster state through a sequence of CZ gates, one can independently prepare small entangled states and then connect them through joint measurements. In 2005, Browne and Rudolph introduced optical operations known as \emph{fusion gates} for this purpose~\cite{Browne2005}.

To understand how fusion works, consider two independent three-qubit linear cluster states, with vertices $1,2,3$ and $4,5,6$, respectively. We wish to connect these two clusters by jointly measuring their boundary qubits, 3 and 4 [Fig.~\ref{fig:cluster_fusion}(b)]. Let $|L\rangle=U_{\mathrm{CZ}}^{12}|+,+\rangle_{12}$ and $|R\rangle=U_{\mathrm{CZ}}^{56}|+,+\rangle_{56}$ denote the two-qubit cluster states remaining on either side. The original three-qubit cluster states can be written as
\begin{equation}
    |C_L\rangle=\frac{|0\rangle_3|L\rangle+|1\rangle_3Z_2|L\rangle}{\sqrt{2}},\qquad |C_R\rangle=\frac{|0\rangle_4|R\rangle+|1\rangle_4Z_5|R\rangle}{\sqrt{2}}.
\end{equation}
Their combined state is therefore
\begin{equation}
    |C_L\rangle|C_R\rangle=\frac{1}{2}\left(|0,0\rangle_{34}I+|0,1\rangle_{34}Z_5+|1,0\rangle_{34}Z_2+|1,1\rangle_{34}Z_2Z_5\right)|L\rangle|R\rangle.
\end{equation}
Suppose the joint measurement projects qubits 3 and 4 onto the entangled state
\begin{equation}
    |\chi\rangle_{34}=\frac{|0,0\rangle_{34}+|0,1\rangle_{34}+|1,0\rangle_{34}-|1,1\rangle_{34}}{2}.
\end{equation}
Since $|\chi\rangle_{34}=(I\otimes H)|\Phi^+\rangle_{34}$, where $|\Phi^+\rangle=(|0,0\rangle+|1,1\rangle)/\sqrt{2}$, this projection can be realized as a successful outcome of an optical Bell measurement with appropriate local basis rotations. The remaining four qubits are then left in the unnormalized state
\begin{equation}
    \langle\chi|_{34}|C_L\rangle|C_R\rangle=\frac{1}{4}\left(I+Z_5+Z_2-Z_2Z_5\right)|L\rangle|R\rangle.
\end{equation}
Recognizing that
\begin{equation}
    U_{\mathrm{CZ}}^{25}=\frac{1}{2}\left(I+Z_2+Z_5-Z_2Z_5\right),
\end{equation}
we obtain, upon normalization,
\begin{equation}
    |C_{\mathrm{out}}\rangle=U_{\mathrm{CZ}}^{25}|L\rangle|R\rangle=U_{\mathrm{CZ}}^{12}U_{\mathrm{CZ}}^{25}U_{\mathrm{CZ}}^{56}|+\rangle^{\otimes 4}.
\end{equation}
The two original three-qubit clusters have thus been fused into a single four-qubit cluster with vertices $1,2,5,6$. The measured qubits, 3 and 4, are consumed, while a new entanglement connection is established between qubits 2 and 5, despite the absence of a direct interaction between them.

A standard linear optical Bell analyzer can distinguish two of the four equally probable outcomes, giving a fusion success probability of $1/2$, with the resulting states related by local Pauli corrections. Although a failed fusion may consume the measured qubits without connecting the clusters, appropriately designed resource states with redundant connections can tolerate such failures.

This approach has been taken further in \emph{fusion-based quantum computing} (FBQC), introduced by Bartolucci et al.~\cite{Bartolucci2023}. Rather than first assembling a large cluster state and subsequently measuring its constituent qubits, FBQC performs computation directly through a network of fusion measurements on small, independently prepared entangled resource states. The measurement outcomes provide both computational information and information required for \hyperref[subsec:qec]{quantum error correction}, allowing known fusion failures and photon losses to be handled within the computational architecture.

Both MBQC and FBQC therefore rely on the efficient generation of entangled photonic resource states. Could we generate these states directly through light--matter interactions, rather than relying entirely on optical interference and measurement?

\subsection{Quantum-emitter-assisted photonic quantum computing}
\label{subsec:emitter_assisted}

Although photons \hyperref[subsec:entangling_challenge]{interact only weakly with one another}, they can interact strongly with matter. A quantum emitter with controllable internal states can therefore provide an alternative means of establishing entanglement between photons. There are two distinct ways to exploit such an emitter in photonic quantum computing: it can serve as a source of entangled photons for measurement-based computation, or as an intermediary that mediates quantum gates between independently prepared photonic qubits.

Let us first consider the generation of photonic cluster states. In 2009, Lindner and Rudolph proposed a scheme in which a single quantum emitter, such as a semiconductor quantum dot, sequentially emits a string of entangled photons~\cite{Lindner2009}. The essential feature of this scheme is that the quantum state of the emitter is preserved between consecutive emission events, allowing it to establish correlations between photons emitted at different times.

\begin{figure}
    \centering
    \includegraphics[width=0.85\linewidth]{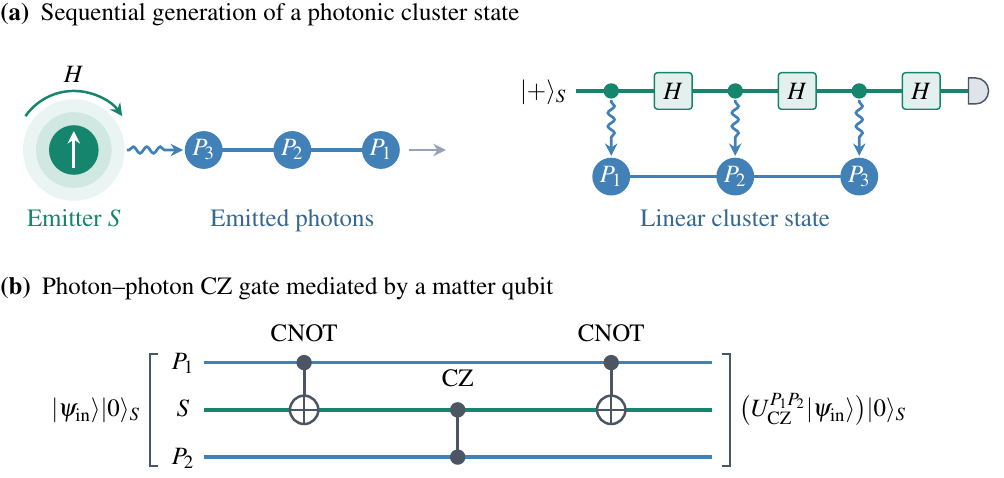}
    \caption{\textbf{Quantum-emitter-assisted photonic quantum computing.} (a) An emitter with spin $S$ sequentially emits photons, with a Hadamard rotation $H$ between emissions (left). In the corresponding circuit (right), the final $H$ and detector measure the spin in the $X$ basis, leaving the photons in a linear cluster state, up to a local Pauli correction. (b) A matter qubit $S$ mediates a CZ gate between two photonic qubits and returns to its initial state.}
    \label{fig:quantum_emitter}
\end{figure}

Consider an emitter with two long-lived spin states, $|0\rangle_S$ and $|1\rangle_S$. Suppose its optical selection rules allow the polarization of an emitted photon to depend on the spin state, such that an excitation and emission cycle implements the transformation
\begin{equation}
    |0\rangle_S\longrightarrow|0\rangle_S|0\rangle_P,\qquad |1\rangle_S\longrightarrow|1\rangle_S|1\rangle_P,
\end{equation}
where $|0\rangle_P$ and $|1\rangle_P$ denote two orthogonal single-photon polarization states. If the emitter is initially prepared in $|+\rangle_S=(|0\rangle_S+|1\rangle_S)/\sqrt{2}$, the first emission produces the spin--photon entangled state
\begin{equation}
    |\Psi_1\rangle=\frac{|0\rangle_S|0\rangle_{P_1}+|1\rangle_S|1\rangle_{P_1}}{\sqrt{2}}.
\end{equation}
If we simply repeat the emission cycle, each subsequent photon becomes correlated with the same spin state, eventually producing a Greenberger--Horne--Zeilinger (GHZ) -type multi-photon entangled state after an appropriate measurement of the emitter. To generate a cluster state instead, we introduce a Hadamard rotation on the spin between consecutive emission events [Fig.~\ref{fig:quantum_emitter}(a)]. For example, applying this rotation to $|\Psi_1\rangle$ and subsequently emitting a second photon gives
\begin{equation}
    |\Psi_2\rangle=\frac{1}{2}\left[|0\rangle_S\left(|0,0\rangle+|1,0\rangle\right)_{P_1P_2}+|1\rangle_S\left(|0,1\rangle-|1,1\rangle\right)_{P_1P_2}\right].
\end{equation}
Measuring the spin in the $X$ basis leaves the two photons in the state
\begin{equation}
    |\psi\rangle_{P_1P_2}=\frac{1}{2}\left(|0,0\rangle+|1,0\rangle+(-1)^m|0,1\rangle-(-1)^m|1,1\rangle\right),
\end{equation}
where $m=0$ and $m=1$ correspond to the two measurement outcomes. After a conditional $Z$ correction on the second photon, we obtain precisely the two-qubit cluster state $U_{\mathrm{CZ}}^{12}|+,+\rangle$.

Repeating the spin rotation and emission cycles, followed by a final spin measurement, generates an $N$-photon linear cluster state
\begin{equation}
    |C_N\rangle=\prod_{j=1}^{N-1}U_{\mathrm{CZ}}^{j,j+1}|+\rangle^{\otimes N},
\end{equation}
up to a local Pauli correction, without requiring direct photon--photon gates. Such states have been generated using semiconductor quantum dots~\cite{Schwartz2016,Cogan2023} and single atoms in optical cavities~\cite{Thomas2022}. Multiple photonic cluster chains can subsequently be connected through fusion operations to construct resource states for universal MBQC.

A quantum emitter can also serve a different purpose: instead of generating the photons themselves, it can mediate an entangling gate between two existing photonic qubits. In 2004, Duan and Kimble proposed a cavity-assisted scheme in which single-photon pulses interact successively with an atom trapped inside an optical cavity~\cite{Duan2004}. The key physical mechanism is that the reflection phase of a photon depends on the internal state of the atom, enabling a controlled phase operation between the atomic and photonic qubits.

To illustrate how such light--matter interactions can produce an effective photon--photon gate [Fig.~\ref{fig:quantum_emitter}(b)], consider two photonic qubits $P_1$ and $P_2$ in an arbitrary joint state $|\psi_{\mathrm{in}}\rangle=\sum_{x,y=0}^{1}c_{xy}|x,y\rangle_{P_1P_2}$, together with a matter qubit $S$ initialized in $|0\rangle_S$. First, suppose we perform a CNOT gate controlled by the first photon and acting on the matter qubit,
\begin{equation}
    \sum_{x,y=0}^{1}c_{xy}|x,y\rangle_{P_1P_2}|0\rangle_S\longrightarrow\sum_{x,y=0}^{1}c_{xy}|x,y\rangle_{P_1P_2}|x\rangle_S.
\end{equation}
We then apply a CZ gate between the matter qubit and the second photon, giving
\begin{equation}
    \sum_{x,y=0}^{1}c_{xy}|x,y\rangle_{P_1P_2}|x\rangle_S\longrightarrow\sum_{x,y=0}^{1}(-1)^{xy}c_{xy}|x,y\rangle_{P_1P_2}|x\rangle_S.
\end{equation}
Finally, repeating the first CNOT operation returns the matter qubit to its initial state,
\begin{equation}
    \sum_{x,y=0}^{1}(-1)^{xy}c_{xy}|x,y\rangle_{P_1P_2}|0\rangle_S=\left(U_{\mathrm{CZ}}^{P_1P_2}|\psi_{\mathrm{in}}\rangle\right)|0\rangle_S.
\end{equation}
The matter qubit thus mediates a CZ gate between the two photons and returns to its initial state, without requiring probabilistic measurements in the idealized protocol. A related photon--photon gate using cavity-assisted light--matter interactions, atomic-state measurement, and feed-forward was experimentally demonstrated by Hacker et al. in 2016.

The scalability of these approaches depends on efficient light--matter coupling, long emitter coherence times, and low photon loss. So far, we have focused on architectures based on discrete-variable photonic qubits, for which generating entanglement between individual photons is a central challenge. How does this problem change if we instead encode quantum information in the continuous degrees of freedom of light?

\subsection{Continuous-variable photonic quantum computing}
\label{subsec:continuous_variable}

So far, we have considered quantum information encoded in discrete photonic states. An alternative approach is to exploit the continuous degrees of freedom of an optical mode. Recall that each optical mode is described by a \hyperref[subsec:modes_encoding]{quantum harmonic oscillator}, whose dimensionless quadrature operators are defined as
\begin{equation}
    \hat{q}=\frac{\hat{a}+\hat{a}^\dagger}{\sqrt{2}},\qquad \hat{p}=\frac{\hat{a}-\hat{a}^\dagger}{i\sqrt{2}},
\end{equation}
satisfying the commutation relation $[\hat{q},\hat{p}]=i$. Rather than restricting quantum information to a two-dimensional computational subspace, continuous-variable (CV) quantum computing makes use of the infinite-dimensional Hilbert space of an optical mode, commonly referred to as a \emph{qumode}~\cite{Lloyd1999,Weedbrook2012}.

\begin{figure}[t]
    \centering
    \includegraphics[width=0.9\linewidth]{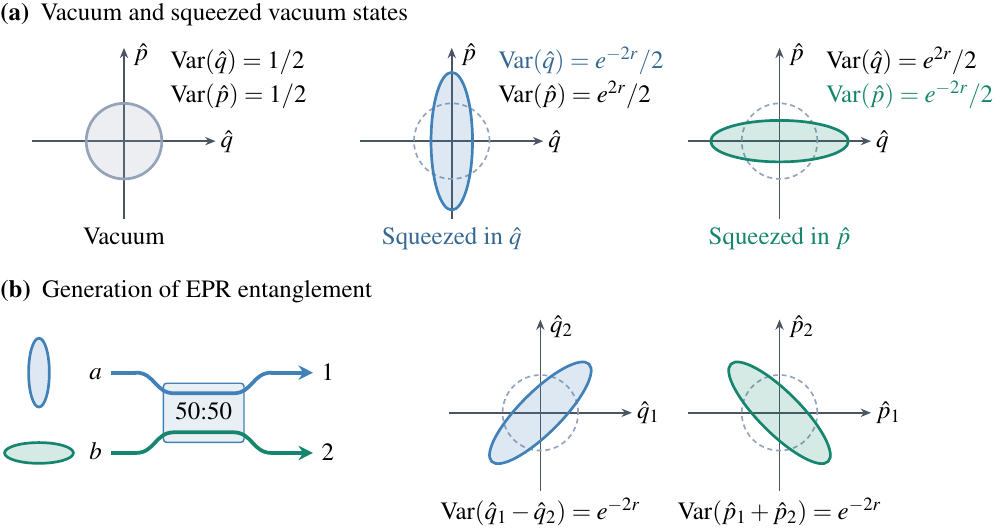}
    \caption{\textbf{Squeezed states and EPR entanglement.} Dashed circles indicate the vacuum level. (a) Phase-space representations of the vacuum state and of vacuum states squeezed in $\hat q$ or $\hat p$. (b) Two squeezed states in modes $a$ and $b$ interfere at a balanced beam splitter (left). The joint quadrature distributions of output modes 1 and 2 show correlated $\hat q$ and anticorrelated $\hat p$ (right).}
    \label{fig:continuous_variable}
\end{figure}

An important resource in CV quantum computing is squeezed light. For a vacuum state, the uncertainties of the two quadratures are equal, with $\operatorname{Var}(\hat{q})=\operatorname{Var}(\hat{p})=1/2$. A squeezed vacuum state reduces the variance of one quadrature below the vacuum level at the expense of increasing that of the other [Fig.~\ref{fig:continuous_variable}(a)]. Consider, for example, two independently prepared squeezed vacuum states in optical modes $a$ and $b$, with
\begin{equation}
    \operatorname{Var}(\hat{q}_a)=\frac{e^{-2r}}{2},\qquad \operatorname{Var}(\hat{p}_b)=\frac{e^{-2r}}{2},
\end{equation}
where $r>0$ is the squeezing parameter. Mode $a$ is squeezed in the $\hat{q}$ quadrature, whereas mode $b$ is squeezed in the $\hat{p}$ quadrature. We now send these two modes through a balanced beam splitter [Fig.~\ref{fig:continuous_variable}(b)]. With an appropriate phase convention, the output quadratures are
\begin{equation}
    \hat{q}_1=\frac{\hat{q}_a+\hat{q}_b}{\sqrt{2}},\qquad \hat{q}_2=\frac{-\hat{q}_a+\hat{q}_b}{\sqrt{2}},
\end{equation}
and
\begin{equation}
    \hat{p}_1=\frac{\hat{p}_a+\hat{p}_b}{\sqrt{2}},\qquad \hat{p}_2=\frac{-\hat{p}_a+\hat{p}_b}{\sqrt{2}}.
\end{equation}
Notice that the squeezed input quadratures now appear as collective quadratures of the two output modes,
\begin{equation}
    \hat{q}_1-\hat{q}_2=\sqrt{2}\hat{q}_a,\qquad \hat{p}_1+\hat{p}_2=\sqrt{2}\hat{p}_b.
\end{equation}
Their variances are therefore
\begin{equation}
    \operatorname{Var}(\hat{q}_1-\hat{q}_2)=\operatorname{Var}(\hat{p}_1+\hat{p}_2)=e^{-2r}.
\end{equation}
Thus, as the squeezing increases, the position-like quadratures of the two output modes become increasingly correlated, while their momentum-like quadratures become increasingly anticorrelated. Although neither mode individually has sharply defined values of both quadratures, their relative and collective quadratures can simultaneously exhibit small fluctuations. These correlations are characteristic of Einstein--Podolsky--Rosen (EPR) entanglement. Indeed, any separable two-mode state must satisfy the inequality~\cite{Duan2000}
\begin{equation}
    \operatorname{Var}(\hat{q}_1-\hat{q}_2)+\operatorname{Var}(\hat{p}_1+\hat{p}_2)\geq 2,
\end{equation}
whereas our output state gives $2e^{-2r}<2$ for any $r>0$, confirming that the two modes are entangled.

This example illustrates an important advantage of CV photonics: two independently prepared squeezed states can be transformed into an entangled state using only a beam splitter, without probabilistic measurements or postselection. The squeezing itself requires an active optical process, but generating entanglement between the resulting modes does not require a strong direct interaction between individual photons.

The same principle can be extended to the preparation of CV cluster states. In analogy with discrete-variable graph states, a CV graph state is defined by replacing the initial qubit states $|+\rangle$ with momentum-squeezed optical modes and the qubit CZ operations with the CV controlled-phase operation
\begin{equation}
    U_{\mathrm{CZ}}^{ij}=\exp\left(i\hat{q}_i\hat{q}_j\right).
\end{equation}
Unlike the CZ gate between discrete photonic qubits, this operation is a Gaussian transformation and can be constructed from single-mode squeezing and passive linear optical transformations. In 2006, Menicucci et al. proposed an implementation of CV measurement-based quantum computing using squeezed-light sources, linear optics, and homodyne detection~\cite{Menicucci2006}. Here, homodyne detection measures a selected quadrature $\hat{q}_\theta=\hat{q}\cos\theta+\hat{p}\sin\theta$, and the resulting continuous measurement outcomes determine the subsequent feed-forward operations. By combining squeezed-light generation with programmable optical networks and time-domain multiplexing, large CV cluster states can be generated without requiring probabilistic fusion gates between individual photonic qubits. In 2019, two independent experiments demonstrated the generation of large-scale two-dimensional CV cluster states containing thousands of entangled optical modes~\cite{Larsen2019,Asavanant2019}.

If large entangled resource states can be generated in this manner, why is CV quantum computing still challenging? The difficulty is that all the operations considered above, including beam splitters, phase shifters, squeezers, and homodyne measurements, are Gaussian operations. Starting from Gaussian states, these operations preserve the Gaussian nature of the quantum state, which can be completely characterized by its first and second moments. Consequently, quantum computations restricted to Gaussian states, Gaussian operations, and Gaussian measurements can be efficiently simulated classically and are not universal. Universal continuous-variable quantum computation requires a suitable non-Gaussian resource, such as a cubic phase gate,
\begin{equation}
    U_{\mathrm{cubic}}=\exp\left(i\gamma\hat{q}^{3}\right),
\end{equation}
non-Gaussian state preparation, or an appropriate non-Gaussian measurement\cite{Lloyd1999,Menicucci2006}. However, achieving universality alone does not guaranty fault tolerance, which additionally requires sufficiently accurate operations, finite-energy resource states, and effective quantum error correction.

Another important challenge is the accumulation of noise arising from finite squeezing. Rather than encoding information directly in continuous quadrature values, one can embed a discrete logical qubit within the Hilbert space of an optical mode using a bosonic quantum error-correcting code. A prominent example is the Gottesman--Kitaev--Preskill (GKP) code, in which the two logical basis states are represented by periodic peaks at different positions in phase space~\cite{Gottesman2001}. This structure provides protection against small quadrature displacements. However, ideal GKP states are non-Gaussian and require infinite energy, making the preparation of high-quality finite-energy approximations an important experimental challenge. We will return to bosonic encodings and quantum error correction in Section \ref{sec:error_correction}.

Compared with discrete-variable photonic architectures, CV architectures thus facilitate the generation of large entangled resource states while shifting the main challenges toward achieving sufficient squeezing, preparing non-Gaussian resources, and controlling noise.

\subsection{Comparison of photonic quantum computing architectures}
\label{subsec:architecture_comparison}

The above approaches are not mutually exclusive. For example, quantum emitters can generate resource states for fusion-based quantum computing, while MBQC can be implemented with either discrete- or continuous-variable optical states. Below, Table~\ref{tab:photonic_architectures} summarizes their principal resources, entanglement mechanisms, and scaling challenges.

\begin{table}[htbp]
    \centering
    \small
    \renewcommand{\arraystretch}{1.4}
    \setlength{\tabcolsep}{5pt}
    \begin{tabular}{@{}>{\raggedright\arraybackslash}p{0.19\linewidth}
                     >{\raggedright\arraybackslash}p{0.21\linewidth}
                     >{\raggedright\arraybackslash}p{0.25\linewidth}
                     >{\raggedright\arraybackslash}p{0.25\linewidth}@{}}
        \hline\hline
        \textbf{Architecture} & \textbf{Primary resources} & \textbf{Entanglement mechanism} & \textbf{Main scaling challenges} \\
        \hline
        Gate-based LOQC & Single photons and ancillary states & Measurement-induced gates and gate teleportation & Ancillary resource overhead \\
        Cluster-state / FBQC & Entangled photon states & Optical fusion measurements & Resource preparation and fusion failures \\
        Emitter-assisted QC & Photons and quantum emitters & Coherent light--matter interactions & Coupling efficiency and emitter coherence \\
        Continuous-variable QC & Squeezed light and non-Gaussian states & Gaussian transformations of squeezed modes & Finite squeezing and non-Gaussian resources \\
        \hline\hline
    \end{tabular}
    \caption{Comparison of representative approaches to photonic quantum computing. LOQC denotes linear optical quantum computing, and QC denotes quantum computing.}
    \label{tab:photonic_architectures}
\end{table}

The scalability of a photonic architecture cannot be judged simply by the number of photons or optical modes involved, since many of them are consumed in resource-state preparation, gate implementation, and error correction. A more meaningful comparison is the physical resource cost of performing logical operations at a given accuracy. Although the architectures discussed above address the problem of generating entanglement in different ways, they all remain susceptible to \hyperref[subsec:noise_photonic]{photon loss}, imperfect state preparation, and measurement errors. How these imperfections propagate through a computation, and how much additional overhead is required to correct them, are therefore essential considerations in assessing the scalability of each architecture. We return to these questions in Section~\ref{sec:error_correction}, where we discuss quantum error correction in photonic systems.
\section{Quantum Sampling and Computational Advantage}
\label{sec:sampling}

Building a universal quantum computer capable of executing arbitrary quantum algorithms is one of the central goals of quantum computing. Despite decades of research, achieving this goal remains a major experimental challenge. A more modest goal is to demonstrate quantum computational advantage. To do so, it is sufficient to show that a quantum device can perform at least one computational task more efficiently than any classical computer. Surprisingly, it turns out that even a very simple photonic device can, in principle, offer such an advantage.

Consider a simple optical experiment. We send a number of indistinguishable photons into the input ports of a fixed network of beam splitters and phase shifters, and count the photons emerging from each output port. Even if we repeat the experiment under identical conditions, we may observe a different pattern of photon counts at the output ports each time. The probability of observing each pattern is determined by the interference of the photons as they propagate through the network. Now suppose we give a classical computer complete information about the input state and the settings of every beam splitter and phase shifter in the network. Can it sample from the same probability distribution as efficiently as the optical experiment itself?

In 2011, Aaronson and Arkhipov provided compelling theoretical evidence that the answer is no~\cite{Aaronson2011}. They formulated this computational problem under the name of \emph{boson sampling} and showed that, under plausible complexity-theoretic assumptions, sampling from the output distribution of such optical networks becomes computationally intractable for classical computers as the number of photons increases. The optical experiment, on the other hand, naturally produces a sample each time it is performed. To understand why this seemingly simple task is so difficult for classical computers, let us take a closer look at how boson sampling works.

\subsection{Boson sampling}
\label{subsec:boson_sampling}

What makes boson sampling particularly interesting from a computational point of view is its close connection to a mathematical quantity known as the \emph{permanent} of a matrix.

Most readers are probably more familiar with the determinant of a square matrix $A$, which appears, for example, in its characteristic equation $\det(A-\lambda I)=0$. Specifically, given a $2\times 2$ matrix
\begin{equation}
    A=\begin{pmatrix}
        a & b\\
        c & d
    \end{pmatrix},
\end{equation}
its determinant is given by $\det(A)=ad-bc$. When we replace the minus sign with a plus sign, we obtain the permanent of the matrix $A$,
\begin{equation}
    \operatorname{Perm}(A)=ad+bc.
\end{equation}
More generally, the determinant of an $n\times n$ matrix $A$ is defined as
\begin{equation}
    \det(A)=\sum_{\sigma\in\mathcal{S}_n}\operatorname{sgn}(\sigma)\prod_{i=1}^{n}A_{i,\sigma(i)},
\end{equation}
where $\mathcal{S}_n$ is the set of all permutations of $\{1,2,\ldots,n\}$. Each term in the sum carries either a plus or a minus sign, depending on the parity of the permutation $\sigma$. When we replace all the minus signs with plus signs, we obtain the definition of the permanent for a general square matrix $A$,
\begin{equation}
    \operatorname{Perm}(A)=\sum_{\sigma\in\mathcal{S}_n}\prod_{i=1}^{n}A_{i,\sigma(i)}.
    \label{eq:bs_permanent}
\end{equation}

One might expect that removing the minus signs would make the calculation somewhat easier. Surprisingly, the opposite is true. While the determinant of an $n\times n$ matrix can be calculated in $O(n^3)$ arithmetic operations using Gaussian elimination~\cite{Trefethen1997}, calculating its permanent using Ryser's algorithm takes $O(n2^n)$ arithmetic operations~\cite{Ryser1963,Nijenhuis1978}.

Interestingly, this computationally challenging quantity arises naturally in the interference of indistinguishable photons. To see how this comes about, let us first consider the simplest case of two photons interfering at a single beam splitter.

\begin{figure}[t]
    \centering
    \includegraphics[width=0.85\textwidth]{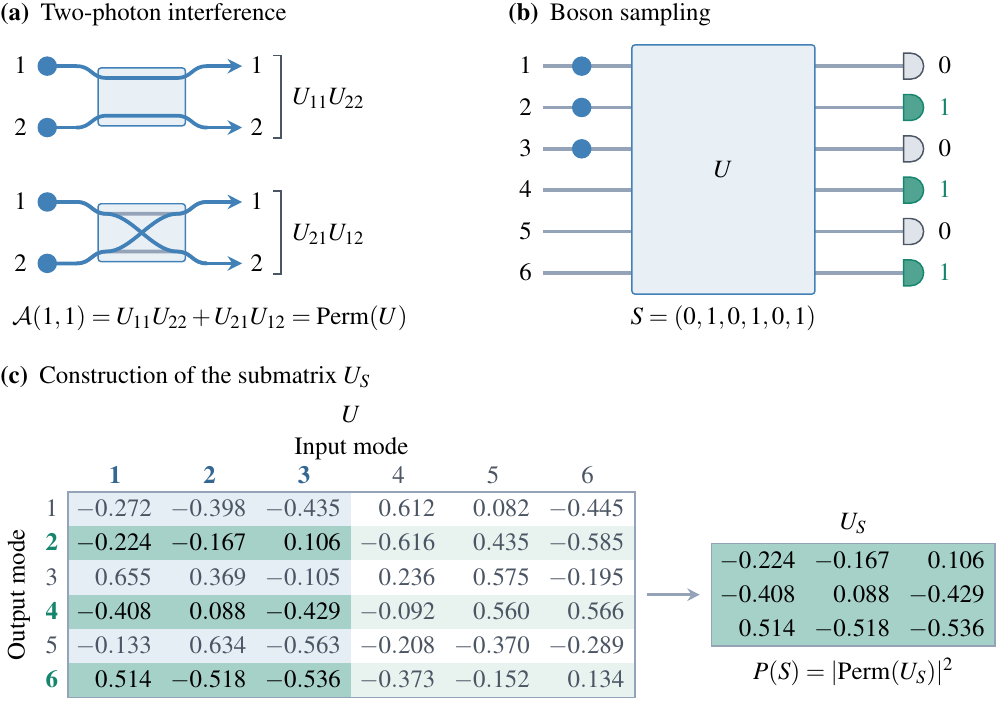}
    \caption{\textbf{From two-photon interference to boson sampling.} (a) Two indistinguishable photons can leave a beam splitter through different output ports in two ways: both are transmitted (top) or both are reflected (bottom). Their amplitudes add to give the permanent of $U$. (b) Three photons enter a six-mode linear optical network $U$. In the run shown, one photon is detected in each of output modes 2, 4, and 6. (c) The submatrix $U_S$ consists of the columns of $U$ for the occupied input modes (blue) and the rows for the occupied output modes (green). Matrix elements are rounded to three decimal places.}
    \label{fig:boson_sampling}
\end{figure}

We consider a lossless beam splitter with two input and two output ports, as shown in Fig.~\ref{fig:boson_sampling}(a). The beam splitter is described by a $2\times 2$ unitary matrix
\begin{equation}
    U=\begin{pmatrix}
        U_{11} & U_{12}\\
        U_{21} & U_{22}
    \end{pmatrix},
\end{equation}
where $U_{ij}$ is the probability amplitude for a photon to enter through input port $j$ and leave through output port $i$.

We send two indistinguishable photons into the beam splitter simultaneously, one from each input port. We want to ask: What is the probability of detecting one photon at each output port? There are only two possibilities. In the first case, the photon entering through port 1 leaves through port 1, and the photon entering through port 2 leaves through port 2, giving a probability amplitude of $U_{11}U_{22}$. In the second case, the two output ports are interchanged, giving a probability amplitude of $U_{21}U_{12}$. Since the two photons are indistinguishable, we must add the two probability amplitudes, yielding
\begin{equation}
    \mathcal{A}(1,1)=U_{11}U_{22}+U_{21}U_{12}=\operatorname{Perm}(U).
    \label{eq:bs_two_permanent}
\end{equation}
We immediately recognize the permanent of the beam splitter matrix! The probability of detecting one photon at each output port is therefore
\begin{equation}
    P(1,1)=|\operatorname{Perm}(U)|^2.
    \label{eq:bs_two_probability}
\end{equation}

As a familiar example, consider a 50:50 beam splitter, for which we may choose
\begin{equation}
    U=\frac{1}{\sqrt{2}}\begin{pmatrix}
        1 & 1\\
        1 & -1
    \end{pmatrix}.
\end{equation}
The permanent of this matrix is zero, and consequently,
\begin{equation}
    P(1,1)=\left|-\frac{1}{2}+\frac{1}{2}\right|^2=0.
    \label{eq:bs_hom}
\end{equation}
This result tells us that the probability of detecting one photon at each output port is zero. The two photons must therefore always leave through the same output port. This is the well-known Hong--Ou--Mandel effect~\cite{HOM1987}. If, for some reason, the two photons become fully distinguishable in some other degree of freedom, the total probability changes to the sum of the probabilities associated with the two possibilities, giving $P(1,1)=1/4+1/4=1/2$. More generally, $P(1,1)$ varies with the indistinguishability of the two photons, reaching a maximum of $1/2$ when they are fully distinguishable and a minimum of zero when they are fully indistinguishable. This is the famous Hong--Ou--Mandel dip.

To generalize this result to $n$ indistinguishable photons, we replace the beam splitter with a linear optical network consisting of $m$ input and $m$ output modes, as shown in Fig.~\ref{fig:boson_sampling}(b). Such a network can be constructed entirely from \hyperref[subsec:linear_optics]{beam splitters and phase shifters}~\cite{Reck1994,Clements2016}. In the absence of photon loss, it is described by an $m\times m$ unitary matrix $U$, where $U_{ij}$ is again the probability amplitude for a photon to enter through input port $j$ and leave through output port $i$.

We send $n$ indistinguishable single photons into the network simultaneously, one through each of $n$ different input ports. Without loss of generality, we assume that the first $n$ input modes are occupied. At each output port, we place a photon-number-resolving detector. What is the probability of detecting $s_1$ photons at output port 1, $s_2$ photons at output port 2, and so on, with $\sum_{i=1}^{m}s_i=n$?

To answer this question, let $\hat{a}_j^\dagger$ and $\hat{b}_i^\dagger$ denote the photon creation operators for the input and output modes, respectively. The action of the optical network is described by the transformation
\begin{equation}
    \hat{a}_j^\dagger\longrightarrow\sum_{i=1}^{m}U_{ij}\hat{b}_i^\dagger.
    \label{eq:bs_modes}
\end{equation}
The input state is given by
\begin{equation}
    |\psi_{\mathrm{in}}\rangle=|\underbrace{1,\ldots,1}_{n},\underbrace{0,\ldots,0}_{m-n}\rangle=\prod_{j=1}^{n}\hat{a}_j^\dagger|0\rangle,
    \label{eq:bs_input}
\end{equation}
which evolves into
\begin{equation}
    |\psi_{\mathrm{out}}\rangle=\prod_{j=1}^{n}\left(\sum_{i=1}^{m}U_{ij}\hat{b}_i^\dagger\right)|0\rangle.
    \label{eq:bs_output}
\end{equation}

We are interested in the probability amplitude associated with a particular output pattern $S=(s_1,s_2,\ldots,s_m)$. The corresponding normalized Fock state is
\begin{equation}
    |S\rangle=|s_1,s_2,\ldots,s_m\rangle=\frac{(\hat{b}_1^\dagger)^{s_1}(\hat{b}_2^\dagger)^{s_2}\cdots(\hat{b}_m^\dagger)^{s_m}}{\sqrt{s_1!s_2!\cdots s_m!}}|0\rangle.
    \label{eq:bs_fock}
\end{equation}
For convenience, we can equivalently write this state as
\begin{equation}
    |S\rangle=\frac{\hat{b}_{i_1}^\dagger\hat{b}_{i_2}^\dagger\cdots\hat{b}_{i_n}^\dagger}{\sqrt{s_1!s_2!\cdots s_m!}}|0\rangle,
\end{equation}
where each output mode index $i$ appears $s_i$ times in the list $(i_1,i_2,\ldots,i_n)$. For example, if we detect two photons at output port 2 and one photon at output port 5 in a six-mode network, we have $S=(0,2,0,0,1,0)$ and $(i_1,i_2,i_3)=(2,2,5)$.

The probability amplitude for observing the output pattern $S$ is then given by
\begin{equation}
    \mathcal{A}(S)=\langle S|\psi_{\mathrm{out}}\rangle=\frac{1}{\sqrt{s_1!s_2!\cdots s_m!}}\langle0|\hat{b}_{i_n}\cdots\hat{b}_{i_2}\hat{b}_{i_1}\prod_{j=1}^{n}\left(\sum_{k=1}^{m}U_{kj}\hat{b}_k^\dagger\right)|0\rangle.
    \label{eq:bs_overlap}
\end{equation}

To evaluate this expression, we introduce the shorthand notation $\hat{c}_j^\dagger=\sum_{k=1}^{m}U_{kj}\hat{b}_k^\dagger$. Using the bosonic commutation relation $[\hat{b}_i,\hat{b}_k^\dagger]=\delta_{ik}$, we obtain
\begin{equation}
    [\hat{b}_i,\hat{c}_j^\dagger]=\sum_{k=1}^{m}U_{kj}[\hat{b}_i,\hat{b}_k^\dagger]=U_{ij}.
    \label{eq:bs_commutation}
\end{equation}
We can now evaluate the numerator in Eq.~\eqref{eq:bs_overlap} by successively commuting the annihilation operators to the right. Starting with $\hat{b}_{i_1}$ and using the fact that $\hat{b}_{i_1}|0\rangle=0$, we have
\begin{equation}
    \begin{split}
        \hat{b}_{i_1}\hat{c}_1^\dagger\hat{c}_2^\dagger\cdots\hat{c}_n^\dagger|0\rangle
        &=+U_{i_1,1}\hat{c}_2^\dagger\hat{c}_3^\dagger\cdots\hat{c}_n^\dagger|0\rangle\\
        &\quad+U_{i_1,2}\hat{c}_1^\dagger\hat{c}_3^\dagger\cdots\hat{c}_n^\dagger|0\rangle\\
        &\quad+\cdots\\
        &\quad+U_{i_1,n}\hat{c}_1^\dagger\hat{c}_2^\dagger\cdots\hat{c}_{n-1}^\dagger|0\rangle.
    \end{split}
    \label{eq:bs_first_contraction}
\end{equation}

Notice that the first annihilation operator $\hat{b}_{i_1}$ can be paired with any of the $n$ creation operators, giving rise to the $n$ terms in Eq.~\eqref{eq:bs_first_contraction}. In each of these terms, the second annihilation operator $\hat{b}_{i_2}$ can be paired with any of the remaining $n-1$ creation operators, and so on. Altogether, there are $n!$ possible pairings. Each pairing contributes a product of $n$ matrix elements of $U$, and all $n!$ terms enter the sum with a plus sign. We thus obtain
\begin{equation}
    \langle0|\hat{b}_{i_n}\cdots\hat{b}_{i_1}\hat{c}_1^\dagger\cdots\hat{c}_n^\dagger|0\rangle=\sum_{\sigma\in\mathcal{S}_n}\prod_{k=1}^{n}U_{i_k,\sigma(k)}.
    \label{eq:bs_pairings}
\end{equation}

Comparing Eq.~\eqref{eq:bs_pairings} with Eq.~\eqref{eq:bs_permanent}, we can recognize the permanent of the following $n\times n$ matrix,
\begin{equation}
    U_S=\begin{pmatrix}
        U_{i_1,1} & U_{i_1,2} & \cdots & U_{i_1,n}\\
        U_{i_2,1} & U_{i_2,2} & \cdots & U_{i_2,n}\\
        \vdots & \vdots & \ddots & \vdots\\
        U_{i_n,1} & U_{i_n,2} & \cdots & U_{i_n,n}
    \end{pmatrix}.
    \label{eq:bs_submatrix}
\end{equation}
Substituting this result into Eq.~\eqref{eq:bs_overlap}, we obtain the probability amplitude
\begin{equation}
    \mathcal{A}(S)=\frac{\operatorname{Perm}(U_S)}{\sqrt{s_1!s_2!\cdots s_m!}}.
    \label{eq:bs_amplitude}
\end{equation}
The probability of observing the output pattern $S$ is therefore~\cite{Scheel2004}
\begin{equation}
    \boxed{P(S)=\frac{|\operatorname{Perm}(U_S)|^2}{s_1!s_2!\cdots s_m!}.}
    \label{eq:boson_sampling_probability}
\end{equation}

In particular, if all $n$ photons leave through different output ports, Eq.~\eqref{eq:boson_sampling_probability} reduces to
\begin{equation}
    P(S)=|\operatorname{Perm}(U_S)|^2.
    \label{eq:bs_collision_free}
\end{equation}

Interestingly, had we performed the same calculation for $n$ identical fermions, each interchange of two fermionic operators in the evaluation of Eq.~\eqref{eq:bs_pairings} would have introduced a minus sign. We would then have obtained the determinant of $U_S$ instead of its permanent.

Let us illustrate the above results with a simple numerical example. Consider the experiment shown in Fig.~\ref{fig:boson_sampling}(b), where three indistinguishable photons enter a six-mode optical network through input ports 1, 2, and 3. We choose a randomly generated $6\times 6$ unitary matrix $U$ to describe the optical network, as shown in Fig.~\ref{fig:boson_sampling}(c).

We simulate the experiment $10^6$ times on a classical computer and find that, in 138 of these runs, one photon is detected at each of output ports 2, 4, and 6. The probability of observing this particular output pattern $S=(0,1,0,1,0,1)$ is thus estimated to be
\begin{equation}
    P_{\mathrm{sim}}(S)=\frac{138}{10^6}=1.38\times10^{-4}.
\end{equation}

On the other hand, let us calculate the theoretical value of this probability using Eq.~\eqref{eq:boson_sampling_probability}. As illustrated in Fig.~\ref{fig:boson_sampling}(c), we select columns 1, 2, and 3 of $U$, corresponding to the occupied input modes, and rows 2, 4, and 6, corresponding to the occupied output modes. The resulting $3\times 3$ submatrix is
\begin{equation}
    U_S=\begin{pmatrix}
        U_{21} & U_{22} & U_{23}\\
        U_{41} & U_{42} & U_{43}\\
        U_{61} & U_{62} & U_{63}
    \end{pmatrix}
    \simeq\begin{pmatrix}
        -0.22358 & -0.16692 & 0.10609\\
        -0.40766 & 0.08823 & -0.42856\\
        0.51367 & -0.51842 & -0.53615
    \end{pmatrix}.
\end{equation}
Using the definition of the permanent in Eq.~\eqref{eq:bs_permanent}, we obtain
\begin{equation}
    \operatorname{Perm}(U_S)\simeq-0.01161.
\end{equation}
Since all three photons leave through different output ports, the theoretical probability is simply
\begin{equation}
    P_{\mathrm{theory}}(S)=|\operatorname{Perm}(U_S)|^2\simeq1.35\times10^{-4},
\end{equation}
in good agreement with our numerical simulation.

Notice that in order to estimate the probability of observing a particular output pattern, we had to repeat the experiment many times and count how often the same pattern appeared. This becomes increasingly difficult as the number of photons and optical modes increases. Distributing $n$ indistinguishable photons among $m$ optical modes gives rise to
\begin{equation}
    \binom{m+n-1}{n}=\frac{(m+n-1)!}{n!(m-1)!}
\end{equation}
possible output patterns. For just 20 photons and 60 optical modes, this number already exceeds $10^{18}$. With this many possible outcomes, we may observe a different photon counting pattern in almost every run of the experiment, making it practically impossible to estimate the probability of any particular pattern by counting how often it occurs.

Fortunately, the goal of \emph{boson sampling}~\cite{Aaronson2011} is not to calculate the permanent of a large matrix. All we want is to generate an output pattern $S$ with a probability determined by the permanent of $U_S$, as given by Eq.~\eqref{eq:boson_sampling_probability}, without having to know the value of the permanent itself.

Let us therefore focus on the sampling problem alone. How difficult is it for a classical computer to sample from this probability distribution? Can the optical experiment offer a computational advantage in performing this task?

\subsection{The classical complexity of boson sampling}
\label{subsec:bs_complexity}

To answer this question, we first take a closer look at the computational complexity of the permanent itself.

In 1979, Valiant showed that calculating the permanent is a $\#\mathrm{P}$-complete problem even when the matrix elements are restricted to 0 and 1~\cite{Valiant1979}. In other words, calculating the permanent is at least as difficult as any counting problem in $\#\mathrm{P}$. It is widely believed that no polynomial-time algorithm exists for this problem.

But does the difficulty of calculating the permanent necessarily imply the difficulty of boson sampling? One obvious way to perform boson sampling on a classical computer is to first calculate the probabilities of all possible output patterns using Eq.~\eqref{eq:boson_sampling_probability} and then randomly generate an output pattern according to these probabilities. However, this is not the only way to sample from a probability distribution.

Consider a simple example. Suppose we have a Boolean function $f(x_1,\ldots,x_n)$ that takes $n$ binary variables as its input and returns either 0 or 1, and that evaluating this function takes polynomial time. If the input variables are uniformly and independently distributed, the probability of obtaining 1 at the output is given by
\begin{equation}
    P(1)=\frac{1}{2^n}\sum_{x_1,\ldots,x_n\in\{0,1\}}f(x_1,\ldots,x_n).
\end{equation}
Calculating $P(1)$ exactly can be a $\#\mathrm{P}$-hard problem. Now suppose our goal is not to calculate $P(1)$, but simply to generate a random output that is 1 with probability $P(1)$ and 0 with probability $1-P(1)$. This is remarkably easy. Since we know the input distribution, we can simply generate $n$ uniformly random bits and evaluate the function once. The resulting output is automatically a sample from the desired probability distribution, even though we do not know the probabilities of either outcome. In this example, calculating the output probabilities is computationally difficult, whereas sampling from the output distribution takes only polynomial time.

Can a classical computer perform boson sampling in a similar way, without calculating the permanent? This was the central question addressed by Aaronson and Arkhipov~\cite{Aaronson2011}.

Let us denote the probability distribution generated by a classical sampling algorithm by $Q(S)$. If we require the classical algorithm to reproduce the probability distribution of the ideal optical experiment exactly, i.e., $Q(S)=P(S)$ for every possible output pattern $S$, the task is known as \emph{exact boson sampling}.

Aaronson and Arkhipov proved that the existence of a polynomial-time classical algorithm for exact boson sampling, regardless of how the algorithm works, would lead to a collapse of the polynomial hierarchy to its third level~\cite{Aaronson2011}. Since such a collapse is widely believed not to occur, their result provides strong theoretical evidence that exact boson sampling is computationally difficult for classical computers, even if they can find a way to sample from the output distribution without explicitly calculating permanents.

In practice, however, no optical experiment can reproduce the ideal probability distribution perfectly. For example, the photons may not be perfectly indistinguishable, and the beam splitters and phase shifters may not implement exactly the desired unitary transformation. It is therefore natural to ask whether a classical computer can efficiently generate samples from a probability distribution $Q(S)$ that is sufficiently close to $P(S)$. To quantify the difference between the two distributions, we introduce the total variation distance
\begin{equation}
    D_{\mathrm{TV}}(P,Q)=\frac{1}{2}\sum_S|P(S)-Q(S)|.
    \label{eq:bs_total_variation_distance}
\end{equation}
The task of sampling from a distribution $Q(S)$ satisfying $D_{\mathrm{TV}}(P,Q)\leq\epsilon$ for a given error tolerance $\epsilon$ is known as \emph{approximate boson sampling}. The computational hardness of exact boson sampling alone does not rule out the possibility of an efficient classical algorithm for approximate boson sampling.

In their analysis of approximate boson sampling, Aaronson and Arkhipov considered Haar-random unitary matrices. When the number of optical modes is sufficiently large compared with the number of photons, the elements of an appropriately rescaled submatrix $U_S$ are approximately distributed as independent complex Gaussian random variables. The computational hardness of approximate boson sampling relies on two mathematical conjectures. The first, known as the Permanent-of-Gaussians Conjecture, states that approximating the permanent of a matrix with independent and identically distributed complex Gaussian entries to within a prescribed relative error is \#P-hard. The second, known as the \emph{Permanent Anti-Concentration Conjecture}, states that the magnitude of the permanent of such a matrix is unlikely to be extremely small compared with its typical scale. The latter is important because a small absolute error may still correspond to a large relative error when the actual value is close to zero. Under these two conjectures, Aaronson and Arkhipov showed that a classical algorithm for approximate boson sampling with a running time polynomial in $n$, $m$, and $1/\epsilon$ would also lead to a collapse of the polynomial hierarchy.~\cite{Aaronson2011}. The original analysis, however, requires the number of optical modes to grow much faster than the number of photons. Recently, Bouland et al.~\cite{Bouland2026} extended this theoretical evidence to the regime in which the number of optical modes grows only linearly with the number of photons.

These theoretical results, however, do not tell us how many photons are needed for an optical experiment to outperform a classical computer. For example, an optical network with three photons can easily be simulated on a classical computer, as we demonstrated earlier. At what point does such a simulation become computationally prohibitive? The answer depends on the efficiency of the available classical sampling algorithms.

The most straightforward classical algorithm calculates the probabilities of all $\binom{m+n-1}{n}$ possible output patterns before generating any samples. Since calculating each permanent using Ryser's algorithm takes $O(n2^n)$ arithmetic operations, the computational cost of constructing the entire probability distribution scales as $O(\binom{m+n-1}{n}n2^n)$. In 2018, Clifford and Clifford showed that it is possible to generate a sample without calculating the entire probability distribution~\cite{Clifford2018}. Their algorithm constructs an output pattern one mode index at a time according to a sequence of conditional probability distributions, reducing the computational cost per sample to
\begin{equation}
    O\left(n2^n+\operatorname{poly}(m,n)\right).
\end{equation}
This is comparable to the computational cost of calculating a single $n\times n$ permanent when $m$ grows polynomially with $n$. Despite further improvements to classical sampling algorithms~\cite{Clifford2024}, their computational cost still grows exponentially with the number of photons in general.

The optical experiment, on the other hand, generates a sample without explicitly calculating the output probabilities. However, if the overall efficiency of generating, transmitting, and detecting a single photon is $\eta$, the \hyperref[subsec:noise_photonic]{probability of successfully detecting all $n$ photons} scales as $\eta^n$, assuming independent losses. Increasing the number of photons therefore poses a challenge not only for classical computation but also for optical experiments. Let us now look at how boson sampling has been realized experimentally.

\subsection{Experimental realizations of boson sampling}
\label{subsec:bs_experiments}

Only two years after the proposal of Aaronson and Arkhipov, several groups independently demonstrated boson sampling with a small number of photons in linear optical networks~\cite{Broome2013,Spring2013,Tillmann2013,Crespi2013}. In these experiments, the output probability distributions obtained from three or four photons were compared with the theoretical predictions given by Eq.~\eqref{eq:boson_sampling_probability}. Although these experiments were far from demonstrating a quantum computational advantage, they established the experimental feasibility of boson sampling. The next question was how to perform the same experiment with a much larger number of photons.

One of the major difficulties in scaling up these early experiments was the generation of single photons. The photon sources used in these experiments were largely based on spontaneous parametric down-conversion (SPDC), a nonlinear optical process in which a pump photon is converted into a pair of photons. By detecting one photon, we know that its partner has also been generated. This is known as heralded single-photon generation. The difficulty is that the generation of photon pairs is probabilistic. Although increasing the pump power increases the probability of generating a photon pair, it also increases the probability of generating multiple pairs, which leads to unwanted photons entering the optical network. The pump power must therefore be kept sufficiently low, making the simultaneous generation of a large number of heralded single photons increasingly unlikely.

\begin{figure}[t]
    \centering
    \includegraphics[width=0.9\linewidth]{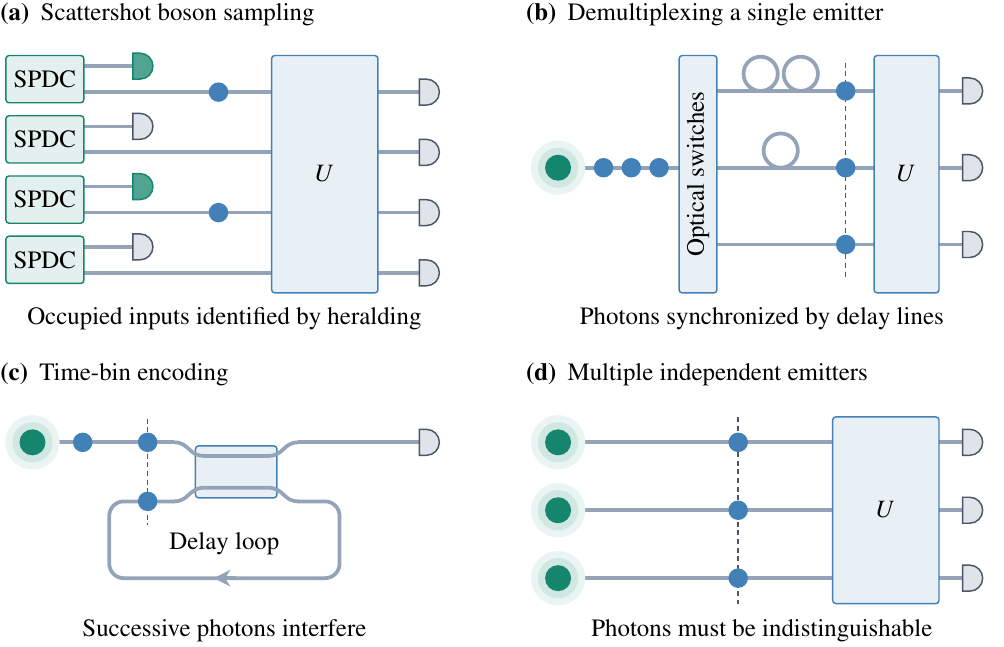}
    \caption{\textbf{Experimental architectures for boson sampling.} Dashed lines mark photons arriving simultaneously. (a) Scattershot boson sampling with multiple SPDC sources. Detecting one photon of a pair (green detectors) heralds its partner. (b) Photons emitted successively by a single emitter are routed into different paths and synchronized by delay lines. (c) A delay loop allows photons in different time bins to interfere, using a single detector. (d) Independent emitters each supply one input mode.}
    \label{fig:boson_sampling_experiments}
\end{figure}

In 2014, Lund et al. proposed a simple way to increase the probability of obtaining $n$ input photons~\cite{Lund2014}. Instead of using $n$ photon sources and waiting for all of them to generate a photon simultaneously, we use $m>n$ sources and accept any run in which exactly $n$ of them generate a single photon each. There are now $\binom{m}{n}$ possible input configurations rather than just one. Although we do not know in advance which input ports will receive photons, the heralding detectors tell us which ones are occupied in each run. This approach, known as \emph{scattershot boson sampling} [Fig.~\ref{fig:boson_sampling_experiments}(a)], greatly improves the efficiency of preparing multiphoton input states while preserving the computational hardness of the sampling problem.

In 2015, Bentivegna et al. experimentally demonstrated scattershot boson sampling using six photon-pair sources coupled to an integrated optical circuit~\cite{Bentivegna2015}. Further improvements in the efficiency and indistinguishability of photons generated by SPDC enabled Zhong et al. to perform scattershot boson sampling with up to five input photons using twelve SPDC sources in 2018~\cite{Zhong2018}. Alongside these developments, efforts were also made to integrate the photon sources and the optical network onto the same chip. For instance, Paesani et al. demonstrated boson sampling with four heralded single photons generated through spontaneous four-wave mixing in a silicon photonic chip in 2019~\cite{Paesani2019}. Such integration offers a promising way to reduce the experimental overhead associated with connecting and stabilizing a large number of optical components.

An alternative approach is to use single-photon sources that generate photons on demand rather than probabilistically. Semiconductor quantum dots are particularly promising for this purpose. By repeatedly exciting a quantum dot with a sequence of laser pulses, we can generate a train of single photons with high efficiency. Moreover, since these photons are emitted by the same quantum dot, they can have a high degree of indistinguishability. However, there is an important difference between the photons produced by such a source and those required by the original boson sampling protocol: the photons are generated one after another, whereas we want them to enter the optical network simultaneously through different input ports.

A solution to this problem is to use a technique known as \emph{demultiplexing}. A sequence of optical switches directs successively emitted photons into different spatial paths, where optical delay lines compensate for the differences in their emission times. The photons can then arrive simultaneously at different input ports of the optical network [Fig.~\ref{fig:boson_sampling_experiments}(b)]. In 2017, Loredo et al. and Wang et al. demonstrated boson sampling using this approach~\cite{Loredo2017,Wang2017}. In particular, Wang et al. achieved a five-photon sampling rate of 4 samples per second, representing a substantial improvement over earlier experiments based on SPDC.

This approach was further developed by Wang et al.~in 2019, when they performed boson sampling experiments with up to 20 input photons in a 60-mode optical network~\cite{Wang2019}. As photon loss becomes increasingly difficult to avoid in experiments of this scale, the authors extended their experiments to the regime of \emph{lossy boson sampling}, in which not all input photons are required to be detected. With 20 input photons, they were able to detect 14 photons at the output. Nevertheless, even when the loss of six photons was allowed, the rate of obtaining such events was only about six per hour. This experiment illustrates both the remarkable progress in single-photon generation and the difficulty of maintaining a high overall efficiency as the number of photons increases.

Another way to make use of a train of single photons is to \hyperref[subsec:modes_encoding]{encode the optical modes directly in time} rather than in space. In this approach, different optical modes correspond to different time bins within the same spatial path. By introducing an optical delay loop, a photon emitted at an earlier time can be brought into interference with a photon emitted at a later time [Fig.~\ref{fig:boson_sampling_experiments}(c)]. Controlling the coupling between the loop and the incoming photons allows us to realize different linear optical transformations between the time bins. In fact, Motes et al. showed in 2014 that an arbitrary linear optical network can, in principle, be implemented using two nested optical loops~\cite{Motes2014}.

In 2017, He et al. demonstrated time-bin-encoded boson sampling with three and four photons generated by a single quantum dot~\cite{He2017}. More recently, Carosini et al. demonstrated programmable quantum interference of up to eight photons in sixteen time bins using only a single photon detector~\cite{Carosini2024}. The main advantage of time-bin encoding is that the number of physical optical components no longer needs to grow as rapidly as the number of optical modes. On the other hand, photons may need to travel through the optical loops multiple times, accumulating additional losses in the process.

Yet another possibility is to use multiple independent quantum emitters, each generating a single photon, thereby avoiding the need for demultiplexing [Fig.~\ref{fig:boson_sampling_experiments}(d)]. The challenge in this case is to make photons emitted by different emitters indistinguishable. Promising progress has been made in this direction, including high-visibility two-photon interference between photons emitted by independent semiconductor quantum dots~\cite{Zhai2022} and between photons emitted by independent molecules integrated on a photonic chip~\cite{Huang2025}. Extending these demonstrations to a large number of mutually indistinguishable photons remains an important experimental challenge.

It is worth noting that increasing the number of photons is not the only direction in which boson sampling experiments have progressed. Recent developments have also focused on making the optical networks more programmable. For example, Maring et al. demonstrated six-photon boson sampling on a fully reconfigurable integrated photonic circuit in 2024~\cite{Maring2024}. The same experimental platform can be programmed to perform other quantum information processing tasks. More recently, Rodari et al. demonstrated adaptive boson sampling, in which the results of intermediate photon measurements are used to control subsequent optical transformations~\cite{Rodari2026}. These developments are particularly interesting in the broader context of photonic quantum computing, where programmability and \hyperref[subsec:measurement_feedforward]{feed-forward control} are essential resources.

Despite these experimental advances, increasing the number of input photons alone is not sufficient to demonstrate a quantum computational advantage. What matters is not only how many photons enter the optical network, but also how many of them survive and participate in multiphoton quantum interference. In fact, photon loss and partial distinguishability can make the resulting sampling problem considerably easier for a classical computer~\cite{Renema2018,Oszmaniec2018}. The experimental challenge is therefore to increase the number of photons without sacrificing the efficiency or the quality of multiphoton interference.

The difficulty of preparing large numbers of single photons motivates us to reconsider the original boson sampling protocol. Recall that in SPDC-based experiments, we deliberately kept the pump power low to suppress the generation of multiple photon pairs. This restriction, however, arises from our choice of single-photon Fock states as the input states. If our ultimate goal is to demonstrate a quantum computational advantage, rather than to sample from a particular probability distribution, could we instead formulate a computationally challenging sampling problem based on the quantum states naturally generated by SPDC? 

In 2017, Hamilton et al.~showed that this is indeed possible using squeezed states as the input states of a linear optical network~\cite{Hamilton2017}. Since the generation of multiple photon pairs is now part of the desired input state rather than an unwanted process, the photon sources can be operated at higher pump powers, allowing large numbers of photons to be generated more efficiently. This new sampling protocol, known as \emph{Gaussian boson sampling}, offers an alternative route toward demonstrating quantum computational advantage with photons.

\subsection{Gaussian boson sampling}
\label{subsec:gaussian_boson_sampling}

In Gaussian boson sampling (GBS), the optical network and the output measurements are essentially the same as those in the original boson sampling protocol. The main difference lies in the input state. Instead of sending individual single photons into the optical network, we send squeezed vacuum states~\cite{Hamilton2017}. To understand how this change leads to a different sampling problem, let us first take a closer look at the photon-number distribution of a squeezed vacuum state.

A single-mode squeezed vacuum state with a real squeezing parameter $r$ is written in the Fock basis as
\begin{equation}
    |\psi_{\mathrm{sq}}\rangle=\frac{1}{\sqrt{\cosh r}}\sum_{k=0}^{\infty}\frac{\sqrt{(2k)!}}{2^k k!}(\tanh r)^k|2k\rangle,
    \label{eq:gbs_squeezed_state}
\end{equation}
where we have chosen the squeezing phase such that the expansion coefficients are real and positive. Notice that, unlike a single-photon Fock state, a squeezed vacuum state is a coherent superposition of states with different numbers of photons. Moreover, only even photon numbers appear in the expansion, implying that photons are generated in pairs. Using the relation $|2k\rangle=(\hat{a}^\dagger)^{2k}|0\rangle/\sqrt{(2k)!}$, we can rewrite Eq.~\eqref{eq:gbs_squeezed_state} in a convenient form,
\begin{equation}
    |\psi_{\mathrm{sq}}\rangle=\frac{1}{\sqrt{\cosh r}}\exp\left[\frac{\tanh r}{2}(\hat{a}^\dagger)^2\right]|0\rangle.
    \label{eq:gbs_squeezed_exponential}
\end{equation}
The operator $(\hat{a}^\dagger)^2$ describes the creation of a pair of photons, and successive powers of this operator generate states containing multiple photon pairs.

\begin{figure}[t]
    \centering
    \includegraphics[width=0.9\linewidth]{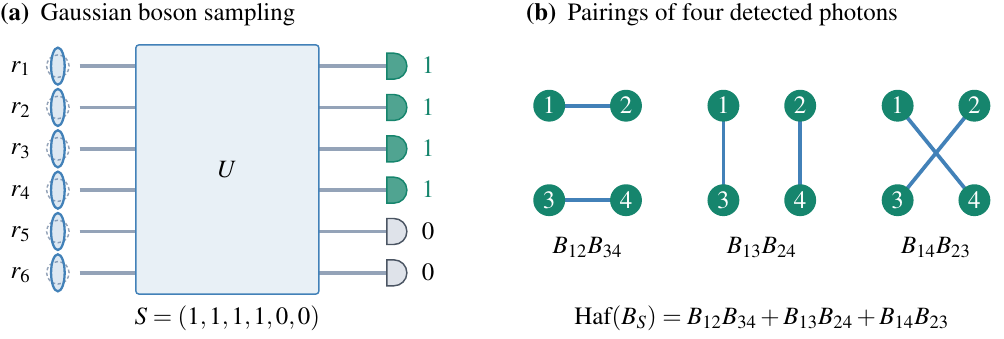}
    \caption{\textbf{Gaussian boson sampling.} (a) Squeezed vacuum states with squeezing parameters $r_j$ enter a linear optical network $U$, followed by photon-number-resolving detectors. Dashed circles indicate the vacuum level. In the run shown, one photon is detected in each of output modes 1--4. (b) The three ways of pairing the detected photons. Each line between modes $i$ and $l$ contributes a pair-creation amplitude $B_{il}$, and the sum over all pairings gives the hafnian of $B_S$.}
    \label{fig:gaussian_boson_sampling}
\end{figure}

Now consider an optical network with $m$ input and $m$ output modes, described by an $m\times m$ unitary matrix $U$ [Fig.~\ref{fig:gaussian_boson_sampling}(a)]. We prepare each input mode $j$ in a squeezed vacuum state with a squeezing parameter $r_j$, where $r_j=0$ corresponds to a vacuum input. The overall input state is then given by
\begin{equation}
    |\psi_{\mathrm{in}}\rangle=\mathcal{N}\exp\left[\frac{1}{2}\sum_{j=1}^{m}\tanh r_j\,(\hat{a}_j^\dagger)^2\right]|0\rangle,
    \label{eq:gbs_input}
\end{equation}
where $\mathcal{N}=\prod_{j=1}^{m}(\cosh r_j)^{-1/2}$ is the normalization factor.

Applying the transformation in Eq.~\eqref{eq:bs_modes} to the input state in Eq.~\eqref{eq:gbs_input}, we obtain
\begin{equation}
    |\psi_{\mathrm{out}}\rangle=\mathcal{N}\exp\left[\frac{1}{2}\sum_{j=1}^{m}\tanh r_j\left(\sum_{i=1}^{m}U_{ij}\hat{b}_i^\dagger\right)^2\right]|0\rangle.
\end{equation}
Expanding the square inside the exponential, we can rewrite the output state as
\begin{equation}
    |\psi_{\mathrm{out}}\rangle=\mathcal{N}\exp\left[\frac{1}{2}\sum_{i,l=1}^{m}B_{il}\hat{b}_i^\dagger\hat{b}_l^\dagger\right]|0\rangle,
    \label{eq:gbs_output}
\end{equation}
where
\begin{equation}
    B_{il}=\sum_{j=1}^{m}U_{ij}U_{lj}\tanh r_j.
\end{equation}
In matrix form, we have
\begin{equation}
    B=U\operatorname{diag}(\tanh r_1,\ldots,\tanh r_m)U^T.
    \label{eq:gbs_B_matrix}
\end{equation}
For input squeezed states with different squeezing phases $\phi_j$, each diagonal element $\tanh r_j$ is replaced by $e^{i\phi_j}\tanh r_j$.

To understand the physical meaning of the symmetric matrix $B$, let us introduce the pair-creation operator
\begin{equation}
    \hat{K}^\dagger=\frac{1}{2}\sum_{i,l=1}^{m}B_{il}\hat{b}_i^\dagger\hat{b}_l^\dagger=\sum_{i<l}B_{il}\hat{b}_i^\dagger\hat{b}_l^\dagger+\frac{1}{2}\sum_{i=1}^{m}B_{ii}(\hat{b}_i^\dagger)^2.
\end{equation}
The first sum describes photon pairs occupying two different output modes, whereas the second sum describes photon pairs occupying the same output mode. In particular, $B_{il}$ with $i\neq l$ is the amplitude associated with creating one photon in output mode $i$ and another in output mode $l$, apart from the overall normalization factor. Notice that the contributions from all possible input modes have already been included in $B_{il}$ through the summation over $j$.

With this notation, the output state takes a particularly simple form,
\begin{equation}
    |\psi_{\mathrm{out}}\rangle=\mathcal{N}\left[1+\hat{K}^\dagger+\frac{1}{2!}(\hat{K}^\dagger)^2+\frac{1}{3!}(\hat{K}^\dagger)^3+\cdots\right]|0\rangle.
\end{equation}
The different terms correspond to the creation of zero, one, two, three, and more photon pairs, respectively.

Suppose we detect four photons at the output, one in each of modes 1, 2, 3, and 4 [Fig.~\ref{fig:gaussian_boson_sampling}(a)]. Since we are interested in exactly four photons, only the term $\mathcal{N}(\hat{K}^\dagger)^2/2!$ contributes to the desired output state. Furthermore, each of the four creation operators $\hat{b}_1^\dagger$, $\hat{b}_2^\dagger$, $\hat{b}_3^\dagger$, and $\hat{b}_4^\dagger$ must appear exactly once. Let us therefore examine the relevant terms in $\hat{K}^\dagger$:
\begin{equation}
    \begin{split}
        \hat{K}^\dagger={}&B_{12}\hat{b}_1^\dagger\hat{b}_2^\dagger+B_{13}\hat{b}_1^\dagger\hat{b}_3^\dagger+B_{14}\hat{b}_1^\dagger\hat{b}_4^\dagger\\
        &+B_{23}\hat{b}_2^\dagger\hat{b}_3^\dagger+B_{24}\hat{b}_2^\dagger\hat{b}_4^\dagger+B_{34}\hat{b}_3^\dagger\hat{b}_4^\dagger+\cdots,
    \end{split}
\end{equation}
where the omitted terms cannot contribute to the desired output pattern. When we square this expression, which products contain each of the four creation operators exactly once? There are only three distinct combinations:
\begin{equation}
    \begin{split}
        (B_{12}\hat{b}_1^\dagger\hat{b}_2^\dagger)(B_{34}\hat{b}_3^\dagger\hat{b}_4^\dagger)&=B_{12}B_{34}\hat{b}_1^\dagger\hat{b}_2^\dagger\hat{b}_3^\dagger\hat{b}_4^\dagger,\\
        (B_{13}\hat{b}_1^\dagger\hat{b}_3^\dagger)(B_{24}\hat{b}_2^\dagger\hat{b}_4^\dagger)&=B_{13}B_{24}\hat{b}_1^\dagger\hat{b}_2^\dagger\hat{b}_3^\dagger\hat{b}_4^\dagger,\\
        (B_{14}\hat{b}_1^\dagger\hat{b}_4^\dagger)(B_{23}\hat{b}_2^\dagger\hat{b}_3^\dagger)&=B_{14}B_{23}\hat{b}_1^\dagger\hat{b}_2^\dagger\hat{b}_3^\dagger\hat{b}_4^\dagger.
    \end{split}
\end{equation}
Each combination appears twice in $(\hat{K}^\dagger)^2$, since the order of the two factors can be interchanged. This factor of two cancels the factor of $1/2!$ in the exponential expansion. Consequently, the probability amplitude associated with the desired output pattern is
\begin{equation}
    \mathcal{A}(1,1,1,1,0,\ldots,0)=\mathcal{N}(B_{12}B_{34}+B_{13}B_{24}+B_{14}B_{23}).
    \label{eq:gbs_four_photon_amplitude}
\end{equation}

The three terms in this expression have a simple physical interpretation: they correspond to the three possible ways of pairing the four detected photons [Fig.~\ref{fig:gaussian_boson_sampling}(b)], namely $(1,2)(3,4)$, $(1,3)(2,4)$, and $(1,4)(2,3)$. Since all three alternatives lead to the same output state, their probability amplitudes are added coherently. The sum over all possible pairings is precisely what defines a mathematical quantity known as the \emph{hafnian}. For a $4\times4$ symmetric matrix $A$, its hafnian is given by
\begin{equation}
    \operatorname{Haf}(A)=A_{12}A_{34}+A_{13}A_{24}+A_{14}A_{23}.
    \label{eq:gbs_four_hafnian}
\end{equation}
We thus see that the probability amplitude in Eq.~\eqref{eq:gbs_four_photon_amplitude} is proportional to the hafnian of the $4\times4$ submatrix of $B$ associated with the four occupied output modes.

More generally, suppose we detect an even number of photons $n$ with an output pattern $S=(s_1,\ldots,s_m)$, where $\sum_{i=1}^{m}s_i=n$. Following the same reasoning as in the four-photon example, we expand Eq.~\eqref{eq:gbs_output} to order $n/2$ and sum over all possible ways of pairing the $n$ detected photons. To express this sum in matrix form, we represent the output pattern by a list of indices $(i_1,\ldots,i_n)$, in which each mode index $i$ appears $s_i$ times, and construct an $n\times n$ symmetric matrix $B_S$ with elements $(B_S)_{pq}=B_{i_p,i_q}$. In other words, we select the rows and columns of $B$ corresponding to the occupied output modes, repeating them whenever multiple photons occupy the same mode.

The sum over all possible pairings is precisely the hafnian of $B_S$,
\begin{equation}
    \operatorname{Haf}(B_S)=\sum_{M\in\mathcal{M}_n}\prod_{(p,q)\in M}(B_S)_{pq},
    \label{eq:gbs_hafnian}
\end{equation}
where $\mathcal{M}_n$ denotes the set of all possible ways of partitioning the $n$ indices into $n/2$ unordered pairs. Taking into account the normalization of the input and output states, we obtain the probability of observing the output pattern $S$,
\begin{equation}
    \boxed{P_{\mathrm{GBS}}(S)=\frac{|\operatorname{Haf}(B_S)|^2}{s_1!s_2!\cdots s_m!\prod_{j=1}^{m}\cosh r_j}.}
    \label{eq:gbs_probability}
\end{equation}
In the ideal lossless experiment considered here, the probability is zero whenever $n$ is odd.

Interestingly, the permanent can be regarded as a special case of the hafnian. For any square matrix $A$, we have
\begin{equation}
    \operatorname{Haf}\begin{pmatrix}0&A\\A^T&0\end{pmatrix}=\operatorname{Perm}(A).
    \label{eq:gbs_hafnian_permanent}
\end{equation}
Since only pairings between the two halves of the block matrix contribute to the hafnian, each such pairing corresponds to a permutation of the column indices of $A$. Calculating the hafnian is therefore at least as difficult as calculating the permanent. As in the case of boson sampling, however, the difficulty of calculating the output probabilities does not necessarily imply the difficulty of sampling. Hamilton et al. provided theoretical evidence for the computational hardness of Gaussian boson sampling under analogous complexity-theoretic assumptions~\cite{Hamilton2017}.

One might wonder why Gaussian boson sampling is computationally difficult in the first place. After all, the input squeezed vacuum states are Gaussian states, and they remain Gaussian as they propagate through the linear optical network. Since a Gaussian state can be fully characterized by its first and second moments, the evolution of the optical state can be efficiently simulated on a classical computer. Why, then, is the sampling problem difficult? The key is that photon counting is a \hyperref[subsec:continuous_variable]{non-Gaussian measurement}. Although we can efficiently describe the quantum state before measurement, generating samples from its photon-number distribution is a different computational task. It is this combination of Gaussian states, linear optical transformations, and non-Gaussian measurements that gives rise to the computationally challenging sampling problem.

Let us now return to the experimental motivation for introducing Gaussian boson sampling. For a single-mode squeezed vacuum state, the average number of photons is given by
\begin{equation}
    \langle \hat{n}\rangle=\sinh^2 r.
    \label{eq:gbs_mean_photon_number}
\end{equation}
Thus, by increasing the squeezing strength, we can generate larger numbers of photons without having to prepare and synchronize individual single photons. Although photon loss and partial distinguishability remain important experimental challenges, GBS significantly relaxes the requirements for input state preparation. To sample the photon-number distribution in Eq.~\eqref{eq:gbs_probability} directly, however, photon-number-resolving detectors are required, since threshold detectors cannot distinguish different nonzero photon occupation numbers.

The experimental potential of Gaussian boson sampling was demonstrated by Zhong et al. in 2019, who achieved a five-photon sampling rate of approximately $23$ kHz using squeezed-state sources~\cite{Zhong2019GBS}. Subsequent experiments considerably increased the number of optical modes and the number of detected photons. However, neither a large number of detected photons nor a high sampling rate alone is sufficient to establish a quantum computational advantage. We must also examine how accurately the optical device performs the intended sampling task and whether a classical computer can accomplish the same task with comparable accuracy and efficiency.

\subsection{Experimental demonstrations of quantum computational advantage}
\label{subsec:quantum_computational_advantage}

The first large-scale experimental demonstration claiming quantum computational advantage with photons was reported by Zhong et al.~in 2020~\cite{Zhong2020}. Their photonic processor, known as Jiuzhang, combined 50 single-mode squeezed vacuum states with a 100-mode optical network and recorded output patterns with up to 76 detector clicks. Based on the best classical simulation algorithms and supercomputers available at the time, the authors estimated that their optical device performed the sampling task approximately $10^{14}$ times faster than a classical computer. This experiment provided important evidence for a potential quantum computational advantage in photonic sampling relative to the classical simulation algorithms available at the time. Subsequent advances in classical algorithms have highlighted the need for continually updated benchmarks and rigorous validation of the sampled distributions.

In 2021, the same group developed Jiuzhang 2.0, which increased the number of optical modes to 144 and the maximum number of detector clicks to 113~\cite{Zhong2021}. An important improvement, beyond the increased system size, was the ability to control the phases of the input squeezed states. Recall from Eq.~\eqref{eq:gbs_B_matrix} that the sampling matrix depends not only on the optical network but also on the properties of the input squeezed states. By controlling these phases, different sampling problems could be implemented without physically reconstructing the optical network.

A different approach was demonstrated by Madsen et al. in 2022 with a photonic processor known as Borealis~\cite{Madsen2022}. Rather than constructing a large optical network entirely in the spatial domain, Borealis employed time-bin encoding, in which squeezed light pulses arriving at different times represent different optical modes. Optical delay loops and dynamically controlled beam splitters enable interference between these temporal modes. Using this architecture, Borealis implemented a programmable 216-mode optical network with photon-number-resolving detection, recording up to 219 photons in a single experimental run. The average number of detected photons was 125. The authors estimated that generating a single sample using the best available exact classical sampling algorithms would take more than 9,000 years on a supercomputer, whereas Borealis required only $36~\mu\mathrm{s}$.

The importance of photon-number resolution was further demonstrated by Deng et al. in 2023 with Jiuzhang 3.0~\cite{Deng2023}. By distributing the photons emerging from each output port among multiple detection channels, the experiment achieved approximate photon-number resolution using threshold detectors. This approach enabled the observation of up to 255 photon-click events. The authors estimated that generating a single sample from the intended distribution using exact classical methods would take approximately 600 years on the Frontier supercomputer, compared with $1.27~\mu\mathrm{s}$ on their photonic processor.

These experiments raise an interesting question. If generating samples from the intended probability distribution is already beyond the reach of classical computers, how do we know that the optical experiment is sampling from the correct distribution? For small-scale experiments, we can explicitly calculate the theoretical output probabilities and compare them with the experimental results. For large-scale experiments, however, the number of possible output patterns becomes so large that such a direct comparison is no longer practical.

An alternative approach is to ask whether the experimental samples can be distinguished from those generated by simpler models that do not involve the intended multiphoton quantum interference. For example, we can compare the experimental results with distributions generated by distinguishable photons, thermal light, or uniform random sampling. Another approach is to examine correlations between different output modes. Although calculating the full probability distribution is computationally difficult, certain statistical properties of the distribution can still be calculated efficiently on a classical computer. Comparing these properties with experimental measurements provides valuable evidence that the optical device is operating as intended~\cite{Zhong2020,Zhong2021,Madsen2022,Deng2023}.

However, passing these statistical tests does not necessarily imply that the experimental distribution is close to the intended distribution. Two different probability distributions may exhibit similar photon-number statistics and correlations while differing substantially in other respects. Could we therefore construct an efficient classical sampling algorithm that reproduces the same statistical properties as the optical experiment without solving the original GBS problem?

In 2022, Bulmer et al. showed that classical algorithms for GBS could be substantially improved~\cite{Bulmer2022}. Their work reduced the estimated classical simulation time for an earlier large-scale GBS experiment from 600 million years to several months. They also demonstrated something perhaps more surprising: a classical computer could efficiently generate samples from a different probability distribution and still pass several existing GBS validation tests. Their work therefore challenged both the estimated quantum speedup and the reliability of the statistical tests used to establish it.

Perhaps an even more significant challenge comes from photon loss. The computational difficulty of GBS is motivated by the interference of many indistinguishable photons. When a substantial fraction of the photons is lost, the quantum correlations responsible for this difficulty can be weakened. Can a classical sampling algorithm take advantage of this fact?

In 2024, Oh et al. developed a tensor-network algorithm specifically designed to simulate GBS in the presence of photon loss~\cite{Oh2024}. The central idea was to separate the description of the lossy Gaussian state into a part that can be simulated efficiently using classical random variables and a remaining quantum part that must be simulated using tensor networks. As photon loss increases, the computational cost of simulating the latter part can decrease substantially. Remarkably, for several statistical measures, the samples generated by this algorithm were closer to the intended probability distribution than the experimental samples themselves, using relatively modest classical computational resources. Subsequent work further demonstrated that some experimental GBS benchmarks could be reproduced using even a single CPU or GPU~\cite{Dodd2026}.

These results suggest that increasing the number of detected photons alone may not be sufficient to establish a convincing quantum computational advantage. We must also preserve the quantum correlations among these photons. An experiment with a large number of photons but substantial photon loss may be easier to simulate classically than a smaller experiment with considerably higher efficiency.

This observation provides an important motivation for the development of Jiuzhang 4.0, reported by Liu et al. in 2026~\cite{Liu2026}. By combining spatial and temporal encoding, the experiment incorporated 1,024 single-mode squeezed states into an 8,176-mode programmable optical network while maintaining a source efficiency of $92\%$ and an overall system efficiency of $51\%$. The processor registered up to 3,050 photon detection events, an order-of-magnitude increase over previous experiments. In one of the main benchmarking datasets, the average and maximum numbers of detector clicks were 2,207 and 2,598, respectively.

An important feature of this experiment is that its computational performance was benchmarked not only against exact classical sampling algorithms but also against the tensor-network algorithm of Oh et al. that exploits photon loss. Based on an extrapolation of its computational cost, the authors estimated that constructing the tensor network required for this simulation would take more than $10^{42}$ years on the El Capitan supercomputer, whereas Jiuzhang 4.0 generated a sample in $25.6~\mu$s. This estimate is specific to the classical algorithm and accuracy criterion considered, rather than a lower bound on the time required by all possible classical algorithms. Indeed, subsequent classical studies continue to investigate whether alternative algorithms can reproduce the statistical properties of even these larger experiments~\cite{Goodman2026}.

Table~\ref{tab:gbs_advantage} summarizes these major GBS experiments and the quantum speedups reported in their original publications.

\begin{table}[htbp]
    \centering
    \small
    \begin{tabular}{lrlrl}
        \hline\hline
        Experiment & Modes & Largest event & Claimed speedup & Classical baseline \\
        \hline
        Jiuzhang (2020)~\cite{Zhong2020} & 100 & 76 clicks & $\sim 10^{14}$ & Direct simulation \\
        Jiuzhang 2.0 (2021)~\cite{Zhong2021} & 144 & 113 clicks & $\sim 10^{24}$ & Brute-force simulation \\
        Borealis (2022)~\cite{Madsen2022} & 216 & 219 photons & $\sim 8\times10^{15}$ & Exact sampling \\
        Jiuzhang 3.0 (2023)~\cite{Deng2023} & 144 & 255 clicks & $\sim 1.5\times10^{16}$ & Exact sampling \\
        Jiuzhang 4.0 (2026)~\cite{Liu2026} & 8,176 & 3,050 clicks & $>10^{54}$ & Tensor-network simulation \\
        \hline\hline
    \end{tabular}
    \caption{Representative Gaussian boson sampling experiments and their reported quantum computational advantages. The speedup factors are based on the classical simulation costs estimated in the original publications and are not directly comparable, as the classical algorithms and accuracy criteria differ between experiments.}
    \label{tab:gbs_advantage}
\end{table}

So far, we have focused on whether an optical experiment can outperform a classical computer in a task specifically designed to test its computational power. But demonstrating quantum computational advantage is only one of our motivations for studying photonic quantum computing. Can we also harness the computational power of photonic systems to solve problems of scientific or practical interest?
\section{Quantum Simulation and Applications}
\label{sec:applications}

Beyond demonstrating quantum computational advantage through \hyperref[sec:sampling]{sampling}, photonic systems can also be used to address problems of practical interest. Some applications directly exploit photonic sampling, while others can be implemented on universal photonic quantum computers using either \hyperref[subsec:cluster_fusion]{measurement-based} or \hyperref[subsec:gate_based]{gate-based} approaches.

\subsection{Why quantum computers are faster for some problems}
\label{subsec:why_speedup}

Quantum computers running such algorithms can, in principle, outperform classical computers, but only for certain problems. A register of $n$ qubits is described by $2^n$ complex amplitudes,
\begin{equation}
|\psi\rangle = \sum_{x\in\{0,1\}^n} c_x |x\rangle, \qquad \sum_x |c_x|^2 = 1 .
\label{eq:app_state}
\end{equation}
This large state space alone does not make a quantum computer fast. A measurement returns only one $n$-bit string $x$, drawn with probability $|c_x|^2$. Quantum algorithms can achieve speedups by exploiting the structure of a problem, often through constructive and destructive interference of probability amplitudes~\cite{Montanaro2016}. Many known speedups come from a few kinds of structure.

The first is periodicity. Shor's algorithm factors an integer $N$ by finding the period $r$ of the function $f(x) = a^x \bmod N$, where $a$ is a random integer coprime to $N$~\cite{Shor1997}. The quantum Fourier transform turns this period into sharp peaks in the measurement probabilities. The quantum cost grows only polynomially in the number of digits of $N$. The best known classical method, the general number field sieve, has a heuristic running time of
\begin{equation}
\exp\!\left[\left(\left(\tfrac{64}{9}\right)^{1/3}+o(1)\right)(\ln N)^{1/3}(\ln\ln N)^{2/3}\right],
\label{eq:app_gnfs}
\end{equation}
which grows faster than any polynomial in $\log N$~\cite{Lenstra1993}. This superpolynomial gap is why a large quantum computer would break RSA encryption. Note that the gap is to the best known classical algorithm. No proof rules out a faster classical method.

The second is amplitude amplification. Grover's algorithm finds a marked item among $N$ unsorted items with about $(\pi/4)\sqrt{N}$ queries, while a classical search needs on the order of $N$ queries~\cite{Grover1997}. This quadratic speedup is the best possible for unstructured search~\cite{Bennett1997}. It also means that quantum computers are not expected to solve NP-complete problems efficiently by brute force. In practice, the large overhead of error correction can erase a quadratic speedup unless the problem is very large~\cite{Babbush2021}.

The third, and the one closest to Feynman's original idea, is the simulation of quantum systems~\cite{feynman1982,Lloyd1996}. Most physical Hamiltonians are sums of local terms, $H=\sum_{j=1}^{L} H_j$, where each $H_j$ acts on only a few particles. The time evolution can then be split into $r$ short steps,
\begin{equation}
e^{-iHt} \approx \left(\prod_{j=1}^{L} e^{-iH_j t/r}\right)^{r},
\label{eq:app_trotter}
\end{equation}
where each factor is a short circuit of gates. For two terms, $H=A+B$, the error of this first-order Trotter formula is bounded by
\begin{equation}
\left\| e^{-i(A+B)t} - \left(e^{-iAt/r}e^{-iBt/r}\right)^{r} \right\| \le \frac{t^2}{2r}\,\big\|[A,B]\big\| ,
\label{eq:app_trotter_error}
\end{equation}
so the number of steps needed for a target error grows only polynomially with the system size and the evolution time~\cite{Childs2021}. A classical computer that stores the full state needs memory that grows as $2^n$. Combined with phase estimation, the same idea gives molecular energies~\cite{AspuruGuzik2005}. This is the route to problems such as the nitrogenase cluster from Section~\ref{sec:introduction}~\cite{reiher2017,lee2021}.

Other algorithms build on these ideas. The HHL algorithm can provide an exponential speedup in the matrix dimension for estimating properties of the solution to a linear system, under suitable conditions on the matrix, data loading and readout~\cite{Harrow2009,Aaronson2015}. The common thread is that quantum speedups are problem specific. Simulation of quantum systems remains the most natural application, and it is the focus of the rest of this section.

\subsection{Which problems suit photonic quantum computers?}
\label{subsec:photonic_problems}

A fault-tolerant photonic quantum computer would be universal. It could run any of the algorithms above, and the platform would mainly change the cost. Before that point, the natural problems are those that fit the strengths of photons. We group them into three kinds.

The first kind is problems that are bosonic by nature. Each optical mode is a \hyperref[subsec:modes_encoding]{quantum harmonic oscillator}, and Gaussian operations on these modes are cheap to build in optics. Molecular vibrations are also harmonic oscillators, to a good approximation. Problems about vibrations can therefore be mapped onto an optical circuit directly, without first encoding them into qubits~\cite{Huh2015,Sparrow2018}.

The second kind is problems that can be written in the language of \hyperref[subsec:gaussian_boson_sampling]{Gaussian boson sampling}. There, the probability of a detection pattern $S$ is proportional to $|\mathrm{Haf}(B_S)|^2$, where $B$ is the matrix of Eq.~\eqref{eq:gbs_B_matrix} and $B_S$ keeps the rows and columns of the occupied modes (Eqs.~\eqref{eq:gbs_hafnian} and \eqref{eq:gbs_probability})~\cite{Hamilton2017}. If $B$ is chosen as a rescaled adjacency matrix of a graph, $B = c\,A_G$, then for patterns with at most one photon per mode $\mathrm{Haf}(B_S)$ counts the perfect matchings of the subgraph picked out by the $n$ detected photons, weighted by $c^{n/2}$. Dense subgraphs have many perfect matchings, so the sampler returns them more often. This idea has been proposed for finding dense subgraphs~\cite{Arrazola2018}, measuring the similarity of graphs~\cite{Schuld2020} and predicting molecular docking configurations~\cite{Banchi2020}. Whether these applications give a real advantage is still open. For the non-negative matrices that come from graphs, quantum-inspired classical samplers perform about as well in many cases~\cite{Oh2024graph}.

The third kind is general digital algorithms, such as the simulation of quantum dynamics and variational chemistry. These need entangling gates, which are probabilistic in linear optics (Section~\ref{sec:architectures}). Small instances have been run on photonic processors~\cite{Peruzzo2014,Maring2024}, and larger ones will need fault-tolerant machines such as those built from fusions~\cite{Bartolucci2023}.

\subsection{Simulating molecular vibrations}
\label{subsec:vibrations}
When a molecule absorbs or emits light, its electronic state and its vibrations change together. The resulting vibronic spectrum is what absorption and photoelectron spectroscopy measure, and computing it is how such spectra are interpreted. A related problem is vibrational dynamics, which describes how energy moves between the vibrations of a molecule after it is excited. A brute-force classical calculation becomes expensive once the molecule has many modes. The number of vibrational states with at most $M$ quanta spread over $N$ modes is $\binom{N+M}{M}$, which grows combinatorially. In addition, the modes of the two electronic states are mixed with each other, so the problem does not split into independent one-mode problems. Photons and molecular vibrations obey the same bosonic statistics, so a photonic chip can represent these vibrations directly. Huh \emph{et al.} proposed this as a practical tool for difficult molecular computations~\cite{Huh2015}, and a broader review of photonic simulators is in~\cite{AspuruGuzik2012}.

\begin{figure}[t]
\centering
\IfFileExists{figures/fig5a_vibronic.pdf}{\includegraphics[width=0.9\linewidth]{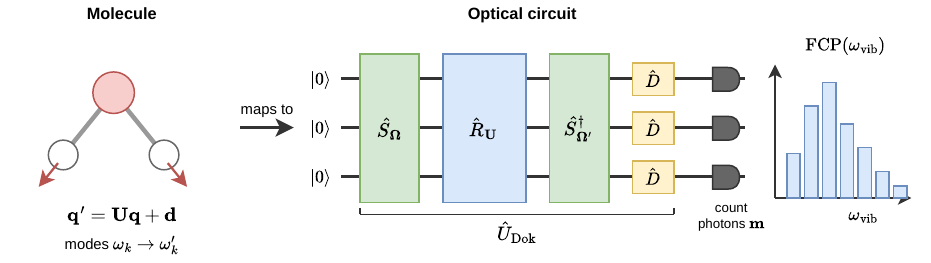}}{\fbox{\parbox[c][3cm][c]{0.85\linewidth}{\centering Export \texttt{figures/fig5a\_vibronic.drawio} to PDF.}}}
\caption{Computing a vibronic spectrum with light. The vibrational modes of a molecule (left) are mapped onto optical modes (right). Starting from the vacuum, the optical circuit applies the factors of the Doktorov operator in Eq.~\eqref{eq:app_doktorov} in the order squeezing, interferometer, squeezing and displacement. Photon counting at the output gives samples $\mathbf m$, and the histogram of the corresponding vibrational frequencies $\sum_k \omega_k' m_k$ approximates the Franck--Condon profile in Eq.~\eqref{eq:app_fcp}.}
\label{fig:vibronic}
\end{figure}

\paragraph{How it works.} In the harmonic approximation, the vibrations of a molecule are described by normal-mode coordinates $\mathbf q$ with frequencies $\omega_k$ in the initial electronic state, and by coordinates $\mathbf q'$ with frequencies $\omega'_k$ in the final electronic state. The two sets of coordinates are related by the Duschinsky transformation
\begin{equation}
\mathbf q' = \mathbf U \mathbf q + \mathbf d ,
\label{eq:app_duschinsky}
\end{equation}
where $\mathbf U$ is a real rotation matrix and $\mathbf d$ is a displacement vector~\cite{Huh2015}. When a molecule absorbs light and changes its electronic state, its vibrational state is projected onto the vibrational states of the new electronic state. At zero temperature and within the Condon approximation, the resulting vibronic spectrum is given by the Franck--Condon profile (FCP)
\begin{equation}
\mathrm{FCP}(\omega_{\mathrm{vib}}) = \sum_{\mathbf m} \big|\langle \mathbf m;\mathrm{out}|\mathbf 0;\mathrm{in}\rangle\big|^2\, \delta\Big(\omega_{\mathrm{vib}} - \sum_{k=1}^{N}\omega'_k m_k\Big),
\label{eq:app_fcp}
\end{equation}
where $\mathbf m=(m_1,\ldots,m_N)$ counts the vibrational quanta in each of the $N$ modes of the final state~\cite{Huh2015}. Huh \emph{et al.} showed that these overlaps are matrix elements of a Gaussian unitary, the Doktorov operator,
\begin{equation}
\hat U_{\mathrm{Dok}} = \hat D_{\boldsymbol\delta/\sqrt2}\,\hat S^{\dagger}_{\boldsymbol\Omega'}\,\hat R_{\mathbf U}\,\hat S_{\boldsymbol\Omega} ,
\label{eq:app_doktorov}
\end{equation}
which is read from right to left as a squeezing, a rotation of the modes given by $\mathbf U$, a second squeezing and a displacement~\cite{Huh2015}. Here $\boldsymbol\Omega=\operatorname{diag}(\sqrt{\omega_1},\ldots,\sqrt{\omega_N})$, $\boldsymbol\Omega'=\operatorname{diag}(\sqrt{\omega'_1},\ldots,\sqrt{\omega'_N})$, and $\boldsymbol\delta=\boldsymbol\Omega'\mathbf d/\sqrt{\hbar}$. Every factor in Eq.~\eqref{eq:app_doktorov} is a standard optical element. An optical circuit can therefore prepare $\hat U_{\mathrm{Dok}}|0\rangle$ and count the photons in each output mode (Fig.~\ref{fig:vibronic}). Each detected pattern $\mathbf m$ is one sample, and a histogram of $\sum_k \omega'_k m_k$ over many samples approximates the profile in Eq.~\eqref{eq:app_fcp}.

The same analogy also gives access to dynamics. In the harmonic approximation, the vibrational Hamiltonian is $\hat H = \sum_k \hbar\omega_k \hat b_k^\dagger \hat b_k$, where the normal-mode operators $\hat b_k = \sum_j V_{kj}\hat a_j$ are linear combinations of local-mode operators $\hat a_j$, such as the stretch of a single bond. The local modes then evolve as
\begin{equation}
\hat{\mathbf a}(t) = V^{\dagger}\,\Phi(t)\,V\,\hat{\mathbf a}(0), \qquad \Phi(t) = \mathrm{diag}\big(e^{-i\omega_1 t},\ldots,e^{-i\omega_N t}\big) ,
\label{eq:app_harmonic_dynamics}
\end{equation}
which is a linear optical transformation that a reconfigurable interferometer can implement for each time $t$.

\paragraph{State of the art and scaling challenges.} Small proof-of-principle versions of the vibronic-spectrum algorithm have been run on a programmable nanophotonic chip~\cite{Arrazola2021}. For dynamics, Sparrow \emph{et al.} used Eq.~\eqref{eq:app_harmonic_dynamics} on an integrated chip, with waveguide modes standing for vibrational modes and single photons standing for vibrational quanta~\cite{Sparrow2018}. They simulated the harmonic dynamics of several four-atom molecules, including H$_2$CS, SO$_3$, HNCO, HFHF, N$_4$ and P$_4$. They also studied energy transfer and dephasing in N-methylacetamide, vibrational relaxation and anharmonic evolution in water, and a dissociation pathway in ammonia~\cite{Sparrow2018}.

Scaling these methods up faces clear limits. The mapping is exact only in the harmonic approximation, and anharmonic effects need extra resources beyond Gaussian optics. A spectrum at finite temperature needs thermal rather than vacuum input states. Photon loss and imperfect detectors distort the sampled histogram. In addition, the molecules studied so far are small enough to be simulated classically, so these experiments demonstrate the method rather than an advantage. There is also a more basic limit. The zero-temperature harmonic spectra that correspond to Gaussian boson sampling, which is the setting of Eqs.~\eqref{eq:app_fcp} and \eqref{eq:app_doktorov}, can be computed efficiently by a quantum-inspired classical algorithm, so they are not candidates for quantum advantage~\cite{Oh2024vibronic}. The same work describes a more general vibronic problem for which this classical method fails and a boson sampler might still help~\cite{Oh2024vibronic}.

\subsection{Digital simulation of quantum dynamics}
\label{subsec:digital_dynamics}
Many questions in physics and chemistry are about how a quantum system changes in time. Examples are how a material responds after a sudden change of its parameters, how charge or energy is transported, and how an excited molecule relaxes by exchanging energy with its surroundings. Exact classical state-vector simulation requires memory that grows as $2^n$ for an $n$-qubit system (Section~\ref{subsec:why_speedup}). Tensor-network methods work well while the entanglement in the state stays low, but entanglement can grow during the evolution, limiting the accessible simulation times~\cite{Schollwoeck2011}. Quantum computers avoid the need to store these amplitudes explicitly, because they encode the evolving state directly in a quantum register.

\paragraph{How it works.} Digital quantum simulation breaks the time evolution into short steps, as in Eq.~\eqref{eq:app_trotter}~\cite{Lloyd1996}. Each step is a short circuit of gates. As an example, consider the transverse-field Ising chain on $n$ qubits,
\begin{equation}
H = J\sum_{i=1}^{n-1} Z_i Z_{i+1} + h\sum_{i=1}^{n} X_i .
\label{eq:app_ising}
\end{equation}
One Trotter step of length $\Delta t$ applies $e^{-iJ\Delta t\, Z_iZ_{i+1}}$ to every bond and $R_x(2h\Delta t)=e^{-ih\Delta t X_i}$ to every qubit. The two-qubit term is built from two CNOT gates and one rotation,
\begin{equation}
e^{-i\theta Z_1 Z_2} = \mathrm{CNOT}_{12}\,\big(I\otimes R_z(2\theta)\big)\,\mathrm{CNOT}_{12}, \qquad R_z(\phi)=e^{-i\phi Z/2} ,
\label{eq:app_zz}
\end{equation}
with $\theta = J\Delta t$. This identity holds because the CNOT maps $Z_2$ to $Z_1Z_2$ by conjugation.

Open quantum systems need extra care because their evolution is not unitary. A general evolution step can be written in the Kraus form
\begin{equation}
\rho \mapsto \sum_k M_k \rho M_k^{\dagger}, \qquad \sum_k M_k^{\dagger}M_k = I .
\label{eq:app_kraus}
\end{equation}
Each $M_k$ is a contraction, $\|M_k\|\le 1$, so it can be embedded in a unitary that acts on one extra qubit with the Sz.-Nagy dilation,
\begin{equation}
U_{M_k} = \begin{pmatrix} M_k & \sqrt{I - M_k M_k^{\dagger}} \\ \sqrt{I - M_k^{\dagger} M_k} & -M_k^{\dagger} \end{pmatrix} .
\label{eq:app_dilation}
\end{equation}
With the extra qubit initialized in $|0\rangle$, applying $U_{M_k}$ and keeping only the outcome where the extra qubit is found in $|0\rangle$ applies $M_k$ to the system, up to normalization.

\paragraph{State of the art and scaling challenges.} Hu \emph{et al.} used this dilation to simulate an amplitude-damping channel, running two-qubit circuits on a small superconducting device and on a simulator~\cite{Hu2020}. A later version of the algorithm handles both the Kraus and the Lindblad forms, and it was demonstrated on the Fenna--Matthews--Olson complex using a classical simulator of quantum circuits~\cite{Hu2022}.

These demonstrations did not use photonic hardware. On photonic hardware, the cost of the Trotter circuit above is set by its entangling gates. The simplest \hyperref[subsec:measurement_feedforward]{linear-optics controlled-Z gate} succeeds with probability $1/9$, but its success is confirmed only by detecting its output photons~\cite{Ralph2002,Hofmann2002}. Such postselected gates cannot simply be chained (Section~\ref{subsec:measurement_feedforward}). Moving all detection to the end of the circuit does not help, because a photon that leaves the computational modes in one gate can return to them in a later gate. A final coincidence check then no longer shows that every gate worked. A circuit with many entangling gates therefore needs \hyperref[subsec:measurement_feedforward]{heralded gates}. If each heralded gate succeeds with probability $p_{\mathrm{h}}$, a circuit with $k$ of them succeeds with probability $p_{\mathrm{h}}^{k}$. One Trotter step on an $n$-qubit chain uses two CNOT gates per bond, so $k=2(n-1)$, and $r$ steps succeed with probability
\begin{equation}
p_{\mathrm{succ}} = p_{\mathrm{h}}^{\,2(n-1)r} .
\label{eq:app_success}
\end{equation}
This exponential cost is why scalable simulation needs schemes that prepare entanglement ahead of time and absorb gate failures, such as the teleportation, measurement-based and fusion-based architectures of Section~\ref{sec:architectures}~\cite{Knill2001,Raussendorf2001,Bartolucci2023}.

\begin{figure}[t]
\centering
\IfFileExists{figures/fig5b_trotter.pdf}{\includegraphics[width=0.770\linewidth]{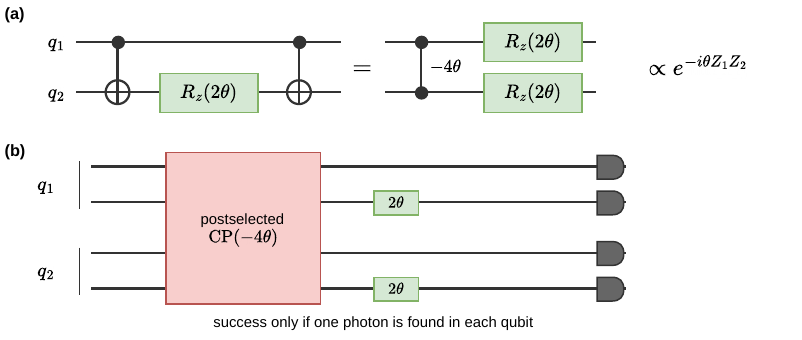}}{\fbox{\parbox[c][3cm][c]{0.85\linewidth}{\centering Export \texttt{figures/fig5b\_trotter.drawio} to PDF.}}}
\caption{One Trotter step of the two-qubit term $e^{-i\theta Z_1Z_2}$. (a) The gate circuit of Eq.~\eqref{eq:app_zz} and an equivalent circuit, up to a global phase, with one controlled-phase gate $\mathrm{CP}(-4\theta)$ and two $Z$ rotations. (b) The second circuit on dual-rail qubits. The controlled-phase gate is postselected and uses vacuum ancilla modes (not drawn), and each $R_z(2\theta)$ becomes a phase shifter on the logical-1 rail, up to a global phase. The step succeeds only when one photon is detected in each qubit (Box~5.1).}
\label{fig:trotter}
\end{figure}

\begin{center}
\fbox{\begin{minipage}{0.92\linewidth}
\textbf{Box 5.1. One Trotter step on two photonic qubits.} Take $n=2$ in Eq.~\eqref{eq:app_ising}. Both qubits are dual-rail encoded, so the circuit uses four optical modes plus vacuum ancilla modes. Instead of two CNOT gates, the two-qubit term can be built from a single controlled-phase gate $\mathrm{CP}(\varphi)=\mathrm{diag}(1,1,1,e^{i\varphi})$ (Fig.~\ref{fig:trotter}),
\[
e^{-i\theta Z_1Z_2}=e^{i\theta}\,\big[R_z(2\theta)\otimes R_z(2\theta)\big]\,\mathrm{CP}(-4\theta).
\]
The rotations $R_z(2\theta)$ and $R_x(2h\Delta t)$ are phase shifters and beam splitters and succeed every time. Postselected linear-optical controlled-phase gates exist for any phase, with an optimal success probability that depends on $\varphi$~\cite{Kieling2010,Lemr2011}. For $\varphi=\pi$, which corresponds to $\theta=\pi/4$, the gate is the controlled-Z gate of Section~\ref{subsec:measurement_feedforward} and succeeds with probability $1/9$. The step succeeds when one photon is detected in each qubit. A second step cannot simply follow, because a postselected gate is confirmed only by detecting its output photons. Longer simulations need heralded gates, as in Eq.~\eqref{eq:app_success}.
\end{minipage}}
\end{center}

The dilation of Eq.~\eqref{eq:app_dilation} fits naturally with photonic hardware, because photonic processors already work with postselection. The catch is the same as for the closed-system circuit. Each dilation step needs entangling gates between the system and the extra qubit, and postselected gates cannot be chained, so long simulations of open systems on photons also need heralded or fault-tolerant gates.

\subsection{Variational algorithms and chemistry}
\label{subsec:variational}

Accurate electronic-structure calculations provide the potential energy surfaces required to predict molecular reaction energies, activation barriers, binding energies, and equilibrium structures. These properties depend on energy differences between relevant molecular configurations and may additionally require vibrational, thermal, relativistic, and environmental corrections.
A commonly used benchmark in computational chemistry is chemical accuracy, corresponding to approximately 1 kcal/mol (1.6 millihartree) in relevant energy differences. However, the accuracy required for predictive calculations depends on the chemical property and physical process under investigation.
Exact classical methods scale exponentially with the number of orbitals, and cheaper approximate methods can fail for molecules with strongly correlated electrons. Provided that a suitable initial state with sufficient ground-state overlap can be prepared, phase estimation can address this problem on fault-tolerant machines machines~\cite{AspuruGuzik2005}, but it needs deep circuits. Variational algorithms aim to work with the short circuits that today's hardware can run.

\begin{figure}[t]
\centering
\IfFileExists{figures/fig5c_variational.pdf}{\includegraphics[width=0.872\linewidth]{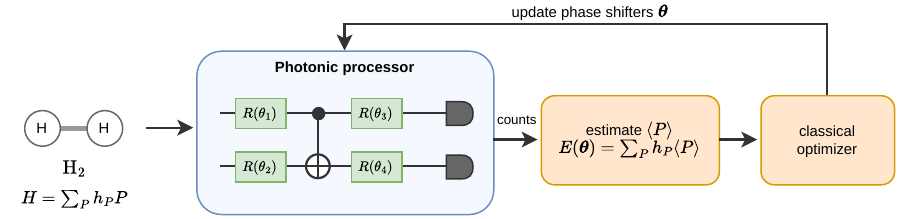}}{\fbox{\parbox[c][3cm][c]{0.85\linewidth}{\centering Export \texttt{figures/fig5c\_variational.drawio} to PDF.}}}
\caption{The variational quantum eigensolver on a photonic processor. The molecular Hamiltonian is written as a sum of Pauli strings. A two-qubit photonic circuit with tunable phase shifters prepares $|\psi(\boldsymbol\theta)\rangle$, and photon counts give the expectation values $\langle P\rangle$. A classical optimizer uses $E(\boldsymbol\theta)$ to choose new phase-shifter settings.}
\label{fig:vqe}
\end{figure}

\paragraph{How it works.} Variational algorithms use a short quantum circuit and a classical optimizer together. The quantum processor prepares a trial state $|\psi(\boldsymbol\theta)\rangle$ and measures its energy. By the variational principle, this energy is never below the ground-state energy $E_0$,
\begin{equation}
E(\boldsymbol\theta) = \langle\psi(\boldsymbol\theta)|H|\psi(\boldsymbol\theta)\rangle \ge E_0 .
\label{eq:app_vqe}
\end{equation}
For a molecule, the electronic Hamiltonian is first mapped onto qubits, for example with the Jordan--Wigner transformation, which gives a sum of Pauli strings, $H=\sum_P h_P P$. The processor estimates each $\langle P\rangle$, and the classical optimizer updates $\boldsymbol\theta$ to lower $E(\boldsymbol\theta)$. On a photonic chip, the parameters $\boldsymbol\theta$ are simply phase-shifter settings (Fig.~\ref{fig:vqe}).

\paragraph{State of the art and scaling challenges.} The variational quantum eigensolver was first shown on a two-qubit photonic chip, which computed the ground-state energy of the helium hydride ion HeH$^+$ to within chemical accuracy~\cite{Peruzzo2014}. A processor driven by a quantum-dot single-photon source later computed the energy levels of the hydrogen molecule, using two path-encoded qubits and a postselected CNOT gate. At a fixed bond length, 93\% of the runs reached chemical accuracy~\cite{Maring2024}.

These demonstrations are still small. So far they use only a few qubits, and every postselected gate lowers the rate at which useful samples arrive. The number of measurements is a further cost. To estimate $E(\boldsymbol\theta)$ to a precision $\epsilon$, the number of measurements grows roughly as $\big(\sum_P |h_P|\big)^2/\epsilon^2$~\cite{Wecker2015}, and this has to be repeated at every step of the optimization.

\subsection{Toward fault-tolerant applications}
\label{subsec:ft_applications}
The examples above share one problem. Without error correction, every gate adds a small error. If each gate fails with probability $p$, a circuit of $G$ gates runs without any error with probability of about $(1-p)^G \approx e^{-pG}$, so useful circuits are limited to at most about $1/p$ gates. \hyperref[subsec:qem]{Error mitigation} can stretch this limit, but its sampling cost grows exponentially with the size of the circuit~\cite{Temme2017,Endo2018}. Photonic processors face an extra cost, because postselected gates and photon loss lower the success rate exponentially, as in Eq.~\eqref{eq:app_success}. The algorithms with the largest known speedups, such as phase estimation for molecular energies~\cite{AspuruGuzik2005} and Shor's algorithm~\cite{Shor1997}, need circuits far deeper than these limits allow. They will therefore run only on fault-tolerant quantum computers.

\paragraph{How it works.} In a fault-tolerant computer, many physical qubits encode each logical qubit, and errors are corrected faster than they build up. For the \hyperref[subsec:qec]{surface code} of distance $d$, the logical error rate per round falls as
\begin{equation}
p_L \approx A\left(\frac{p}{p_{\mathrm{th}}}\right)^{(d+1)/2},
\label{eq:app_pl}
\end{equation}
where $p_{\mathrm{th}}$ is the threshold error rate and $A$ is a constant~\cite{Fowler2012}. Below threshold, increasing $d$ suppresses logical errors exponentially, at the cost of a number of physical qubits per logical qubit that grows as $d^2$.

\paragraph{State of the art and scaling challenges.} The cost of fault tolerance is large. Resource estimates for the nitrogenase cluster from Section~\ref{sec:introduction} call for long computations on many logical qubits~\cite{reiher2017,lee2021}. Estimates for breaking 2048-bit RSA range from about twenty million to under one million noisy physical qubits, depending on the choice of algorithm and error-correcting code~\cite{Gidney2021,Gidney2025}. The same overhead can erase small speedups, so early fault-tolerant machines will be most useful for problems with large speedups~\cite{Babbush2021}. For photons, fault tolerance must also deal with loss, and fusion-based architectures are designed with this in mind~\cite{Bartolucci2023}. Section~\ref{sec:error_correction} describes how errors are corrected in photonic quantum computers.

\section{Noise and Quantum Error Correction and Mitigation}
\label{sec:error_correction}
In the \hyperref[sec:applications]{previous section} we saw how quantum algorithms could beat classical ones on important problems in science. Devices with more than a hundred qubits now exist~\cite{Kim2023,Bluvstein2024}, and storing the state of just 300 qubits classically would take $2^{300}\approx 2\times10^{90}$ amplitudes. Why, then, can we not yet reap the benefits of quantum computing?

The answer is noise. A qubit must be well isolated from its environment to keep its quantum state, but it must also be coupled to control and readout systems so that we can compute with it. Such couplings can introduce noise. Energy relaxation and decay of coherence are characterized by the time scales $T_1$ and $T_2$, respectively. Imperfect control pulses rotate the qubit by slightly wrong angles, neighboring qubits disturb each other, and measurements sometimes return the wrong outcome~\cite{Krantz2019}. Two-qubit gate error rates of about $10^{-3}$ have been reported, with values closer to $10^{-2}$ in many devices~\cite{Bruzewicz2019,Kjaergaard2020}. Single-qubit gates are better, with errors as low as $10^{-6}$ in trapped ions~\cite{Bruzewicz2019}. Classical logic gates, in contrast, fail so rarely that ordinary processors generally need no gate-level error correction. As we saw in Section~\ref{subsec:ft_applications}, a circuit of $G$ gates with independent errors of probability $p$ per gate runs without any error with a probability of about $e^{-pG}$. At these error rates, this probability decreases substantially for circuits of roughly $10^{2}$ to $10^{3}$ gates. Preskill called this the noisy intermediate-scale quantum (NISQ) era, in which noise in quantum gates limits the size of the circuits that can be executed reliably~\cite{Preskill2018}.

There are two ways forward. Quantum error mitigation accepts the noise and reduces its effect on measured averages through extra runs and classical post-processing. Quantum error correction encodes each logical qubit in many physical qubits and removes errors as they occur. In principle, error correction allows arbitrarily long computations once the physical error rate is below a threshold~\cite{Fowler2012}. Photons change this picture in an important way. They hardly decohere, so the dominant error is not dephasing but loss, and a lost photon can usually be detected.
\subsection{Noise in photonic processors}
\label{subsec:noise_photonic}
A photon can be lost in the source, in the circuit or in the detector, and the transmissions of these stages multiply. If $\eta = \eta_S\,\eta_C\,\eta_D$ is the combined efficiency of the source, the circuit and the detector, an experiment with $n$ photons keeps all of them with probability
\begin{equation}
P_n = \eta^{\,n},
\label{eq:qec_loss}
\end{equation}
which falls exponentially with the number of photons. Other errors come from distinguishable photons, multi-photon emission and imperfect detectors. Partly distinguishable photons interfere less well, which lowers the fidelity of \hyperref[subsec:measurement_feedforward]{linear-optical two-qubit gates}~\cite{Borzenkova2024}. A source that sometimes emits two photons, measured by its second-order correlation $g^{(2)}(0)$, adds false coincidences. Detectors add their own inefficiency, dark counts and, in many cases, no ability to resolve the number of photons. A recent quantum-dot source shows where the best hardware stands, with a single-photon purity $1-g^{(2)}(0)\approx 0.98$, an indistinguishability of about $0.986$ and an overall efficiency of $0.712$~\cite{Ding2025}.

All of these errors can be reduced with better sources, circuits and detectors. This is one way forward, but it is also worth asking what we can do with the hardware we have. This is where the detectability of loss pays off. A dual-rail qubit that loses its photon leaves both rails empty, so the error shows up as a missing detection. An error at a known location is called an erasure, and erasures are much easier to handle than unknown errors. For the quantum erasure channel, which erases each qubit with probability $\varepsilon$, the unassisted quantum capacity is
\begin{equation}
Q(\varepsilon) = \max(0,\,1-2\varepsilon),
\label{eq:qec_erasure}
\end{equation}
so reliable quantum communication at a nonzero asymptotic rate is impossible when $\varepsilon\geq 1/2$~\cite{BennettErasure1997}. Tree-encoded cluster-state computation can approach this bound, tolerating qubit loss rates approaching 50\%~\cite{Varnava2006}. Losses in the sources and detectors are harder to deal with, because they also affect the operations that build the cluster. Varnava et al. showed that efficient linear-optical quantum computing is possible in their cluster-state scheme if the source and detector efficiencies satisfy $\eta_S\,\eta_D > 2/3$~\cite{Varnava2008}, a threshold that the source described above exceeds on its own, though not once its detector is included (Section~\ref{subsec:challenges}). Fusion-based architectures set similar targets. For the six-qubit-ring network of~\cite{Bartolucci2023}, the thresholds for erasure and for Pauli errors alone are about 12\% and 1\% per fusion measurement outcome. With Bell-pair-boosted fusions and a small (2,2)-Shor code, the network tolerates a loss of 2.7\% per photon, or a 10.4\% chance that a fusion loses at least one photon~\cite{Bartolucci2023}.

These numbers set the targets for photonic hardware. Until they are met, the effect of noise can be reduced with error mitigation (Section~\ref{subsec:qem}).
When physical error rates lie below the fault-tolerance threshold associated with a particular architecture, noise model, and decoding strategy, increasing the code distance can, in principle, suppress logical error rates to arbitrarily low levels, at the expense of additional physical resources (Section~\ref{subsec:qec}).

\subsection{Quantum error mitigation}
\label{subsec:qem}

Quantum error mitigation aims to reduce noise-induced bias in measured observables without implementing full fault-tolerant quantum error correction. Depending on the protocol, this may require additional circuit executions, noise characterization, classical post-processing, or ancillary quantum resources ~\cite{Temme2017,Endo2018}. Two common methods are zero-noise extrapolation and probabilistic error cancellation. In zero-noise extrapolation, the same circuit is run at several amplified noise levels $\lambda_1<\lambda_2<\cdots$, where $\lambda=1$ is the native noise, and the results are extrapolated to $\lambda=0$. With two points and a linear fit,
\begin{equation}
E_0 \approx \frac{\lambda_2 E(\lambda_1) - \lambda_1 E(\lambda_2)}{\lambda_2-\lambda_1}.
\label{eq:qec_zne}
\end{equation}
In probabilistic error cancellation, each ideal gate is written as a linear combination of noisy operations that the hardware can run, $\mathcal U=\sum_i q_i\,\mathcal N_i$, with $\gamma=\sum_i|q_i|\ge 1$. Sampling the operations $\mathcal{N}_i$ with probabilities $|q_i|/\gamma$ and weighting each result by $\gamma\operatorname{sgn}(q_i)$ gives an unbiased estimate. The price is that the number of samples grows as $\gamma_{\mathrm{tot}}^2$, where $\gamma_{\mathrm{tot}}$ is the product of the values of $\gamma$ for all gates~\cite{Temme2017,Endo2018}. For both methods, the cost grows exponentially with the size of the circuit.

Which of these methods carry over to photonics depends on the type of noise. Zero-noise extrapolation needs a knob that increases the noise in a controlled way. For distinguishability, such a knob exists. By controlling the polarization of the photons, zero-noise extrapolation has been used to correct a two-qubit \hyperref[subsec:variational]{variational eigensolver} on a photonic processor towards the noise-free limit~\cite{Borzenkova2024}. For loss, the picture is different. For a fixed photon-number input and uniform photon loss, keeping only the runs in which every photon is detected already removes the effect of loss exactly, at a sampling cost of $\eta^{-n}$ from Eq.~\eqref{eq:qec_loss}, so postselection can itself be seen as a form of error mitigation~\cite{Mills2026}. Zero-noise extrapolation does not improve on postselection for photon loss once statistical errors are included, whereas classical post-processing that reuses the runs with lost photons can do better above a certain loss rate~\cite{Mills2026}. Probabilistic error cancellation and zero-noise extrapolation have also been proposed for photon loss in \hyperref[subsec:gaussian_boson_sampling]{Gaussian boson samplers}~\cite{Su2021}. So far, few error mitigation experiments on photonic hardware exist. Because the sampling cost grows exponentially, mitigation can only bridge the gap until error correction becomes practical.

\subsection{Quantum error correction}
\label{subsec:qec}
\begin{figure}[t]
\centering
\IfFileExists{figures/fig6_fusion_surface.pdf}{\includegraphics[width=0.87\linewidth]{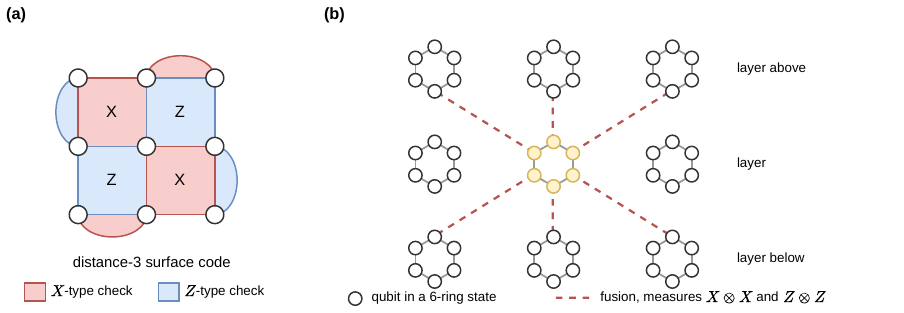}}{\fbox{\parbox[c][3cm][c]{0.85\linewidth}{\centering Export \texttt{figures/fig6\_fusion\_surface.drawio} to PDF.}}}
\caption{(a) A distance-3 surface-code patch. Circles are data qubits. Red faces are $X$-type checks and blue faces are $Z$-type checks, with weight-two checks on the boundary. (b) A schematic slice through the six-qubit-ring fusion network of Ref.~\cite{Bartolucci2023}. Each ring is a six-qubit graph state. The highlighted ring fuses three of its qubits with rings in the layer above and three with rings in the layer below, and only these six fusions are drawn. Each fusion measures $X\otimes X$ and $Z\otimes Z$ on its two qubits. In the full network the rings sit on a cubic lattice, and the layers are perpendicular to the $(1,1,1)$ direction.}
\label{fig:fusion_surface}
\end{figure}

Error correction protects a logical qubit by spreading it over many physical qubits. In a stabilizer code, the code space is fixed by a set of commuting Pauli operators, the stabilizers, and measuring them reveals errors without disturbing the encoded information. The surface code is the standard example~\cite{Fowler2012}. Its data qubits sit on a square grid (Fig.~\ref{fig:fusion_surface}a), and its stabilizers are products of $X$ or $Z$ operators on the qubits around each face,
\begin{equation}
S^X_f = \prod_{j\in f} X_j, \qquad S^Z_f = \prod_{j\in f} Z_j .
\label{eq:qec_stabilizers}
\end{equation}
An error flips the outcomes of the neighboring checks, and a decoder uses this pattern, the syndrome, to infer the most likely error. A patch of distance $d$ corrects any $\lfloor (d-1)/2\rfloor$ errors, and below threshold its logical error rate falls exponentially with $d$, as in Eq.~\eqref{eq:app_pl}. Surface-code memories now operate below threshold on superconducting hardware~\cite{Google2025}. 
Quantum low-density parity-check (qLDPC) codes offer the possibility of higher encoding rates and reduced physical-qubit overhead compared with conventional surface-code architectures. However, many promising qLDPC constructions require nonlocal stabilizer measurements when embedded in conventional two-dimensional hardware. The flexible connectivity of photonic architectures may provide an important advantage in implementing such codes ~\cite{Bravyi2024}. Photons can supply such connections.

In photonic hardware, error correction is usually done in the \hyperref[subsec:cluster_fusion]{measurement-based picture}. A three-dimensional cluster state, measured qubit by qubit, carries out a surface code in which one direction of the lattice plays the role of time~\cite{Raussendorf2007}. \hyperref[subsec:cluster_fusion]{Fusion-based quantum computing} builds such a lattice from small resource states~\cite{Bartolucci2023}. In the six-qubit-ring network (Fig.~\ref{fig:fusion_surface}b), the syndrome is obtained from parity checks constructed from the fusion outcomes $X_1X_2$ and $Z_1Z_2$. Every fusion contributes one outcome to each of two syndrome graphs, the primal and the dual, and for the six-ring network each graph is a cubic lattice with added diagonal edges~\cite{Bartolucci2023}. A failed fusion in the absence of photon loss measures either $Z_1$ and $Z_2$ or $X_1$ and $X_2$ separately, depending on the fusion circuit, so one of the two parity outcomes is still known and the other is erased. A lost photon erases both outcomes. Both kinds of fault are erasures at known locations, which the decoder can handle far better than unknown errors. This is why the thresholds in Section~\ref{subsec:noise_photonic} are so much higher for erasure than for Pauli errors.

\hyperref[subsec:continuous_variable]{Continuous-variable architectures} follow a related path, combining GKP qubits with large cluster states of squeezed light~\cite{Bourassa2021}. On photonic hardware, a repetition code with real-time decoding has already been demonstrated~\cite{AghaeeRad2025}.

\subsection{Non-Clifford gates and magic states}
\label{subsec:magic}
Clifford gates alone are not universal. A common choice for the missing gate is $T=\mathrm{diag}(1,e^{i\pi/4})$. It can be applied by consuming a magic state $|T\rangle = T|+\rangle$, using only Clifford operations and measurement. Magic state distillation turns many noisy magic states into fewer, cleaner ones, provided that the input states are good enough to start with~\cite{Bravyi2005}. In the widely used 15-to-1 protocol, fifteen noisy states with error $\varepsilon$ produce one state with error of order $\varepsilon^3$. Distillation is costly, and newer factories use transversal non-Clifford gates to lower this cost~\cite{Chen2026}. Photonic platforms have one extra option. For GKP qubits, applying GKP error correction to Gaussian states such as the vacuum produces distillable magic states. Gaussian operations and a supply of GKP-encoded Pauli eigenstates are then enough for universal fault-tolerant computing~\cite{Baragiola2019}.

\subsection{Toward fault-tolerant photonic computing}
\label{subsec:codesign}
Fault tolerance is not a property of the hardware or of the code alone. It depends on how well the two are matched. Equation~\eqref{eq:app_pl} makes this concrete. Solving it for the code distance needed to reach a target logical error rate $p_L$ gives
\begin{equation}
d \approx \frac{2\ln(A/p_L)}{\ln(p_{\mathrm{th}}/p)} - 1 ,
\label{eq:qec_distance}
\end{equation}
with a qubit overhead that grows as $d^2$ (Section~\ref{subsec:ft_applications}). This overhead can be lowered in two ways. Better hardware lowers the physical error rate $p$, and a better-matched code, resource state or decoder raises the threshold $p_{\mathrm{th}}$. Both enter through the ratio $p_{\mathrm{th}}/p$, so a gain on either side helps in the same way. Photonics already offers several examples of this co-design. Treating heralded loss as an erasure, as described in Section~\ref{subsec:qec}, is one example. The choice of resource state and fusion network sets these thresholds, and encoding the fusions themselves can raise the tolerated fusion failure rate to 43.2\% for the six-ring network~\cite{Bartolucci2023}. In the other direction, these thresholds turn into concrete specifications for components, such as the condition $\eta_S\eta_D>2/3$ for sources and detectors~\cite{Varnava2008} and the per-photon loss budget of a fusion network~\cite{Bartolucci2023}. Continuous-variable machines follow the same logic, choosing the GKP code because it matches the displacement noise of optical modes~\cite{Gottesman2001,Bourassa2021}.

Several needs remain before a photonic machine can run the algorithms of Section~\ref{sec:applications} fault-tolerantly. Loss must fall below the thresholds in every component, from the source to the detector. Fusions, switches and feed-forward must work fast enough to keep pace with photons that cannot be stored for long. Decoders must process syndrome data as fast as it is produced, or a backlog builds up and slows the computation. Finally, magic-state factories must be designed for the native operations and noise of photonic hardware. None of these problems can be solved by the hardware or by the code alone. Progress will come from designing sources, circuits, detectors, codes and decoders together, with each choice informed by the others. Section~\ref{subsec:challenges} looks at the hardware side of these challenges in more detail.

\section{Conclusions and Outlook}
\label{sec:conclusions}

Photons make compelling qubits because they barely interact with their environment. However, they also barely interact with one another. Most of this chapter has traced the consequences of these weak interactions.

\subsection{What we have learned}
\label{subsec:summary}

Section~\ref{sec:principles} established that beam splitters and phase shifters are sufficient to implement any single-qubit gate on a dual-rail qubit. Entangling two such qubits is far more difficult, because passive linear optics alone cannot perform entangling operations deterministically. Measurement and feed-forward supply the missing nonlinearity, at the cost of gates that succeed only probabilistically. Section~\ref{sec:architectures} surveyed four architectural responses to this constraint (Table~\ref{tab:photonic_architectures}). Gate-based linear-optical schemes shift much of the risk of failure into offline resource-state preparation, while fusion-based schemes tolerate fusion failures within the computation. Quantum emitters enlist matter systems to mediate entanglement directly. Continuous-variable schemes entangle squeezed light deterministically, but require a non-Gaussian resource to achieve universality.

Even without universal gate sets, Section~\ref{sec:sampling} showed that photonic processors can tackle sampling tasks widely believed to be intractable for classical computers, with experiments scaling from a few photons to thousands of detection events. Even so, every claim of quantum advantage must be continuously weighed against advancing classical simulation algorithms~\cite{Bulmer2022,Oh2024,Liu2026,Goodman2026}. Turning to practical problems, Section~\ref{sec:applications} showed how molecular vibrations map naturally onto optical modes and reviewed small-scale variational calculations on photonic chips. While these demonstrations validate the underlying methods, they remain well within the reach of classical simulation. Section~\ref{sec:error_correction} examined what separates such proof-of-principle experiments from fault-tolerant machines. Photon loss is the dominant error, but because it is usually heralded, codes can treat it as an erasure, which is much easier to correct than an unknown error.

\subsection{What stands in the way}
\label{subsec:challenges}

While Section~\ref{subsec:codesign} outlined what fault tolerance demands of codes, decoders, and magic states, formidable hardware obstacles remain. The first is cumulative optical loss. As a photon travels through a source, couplers, waveguides, switches, and a detector, the transmission efficiencies of all components multiply. The quantum-dot source discussed in Section~\ref{subsec:noise_photonic} achieves an efficiency of 0.712 on its own, and the detector used in that experiment had an efficiency of 0.79~\cite{Ding2025}, yielding a combined efficiency of roughly 0.56, still below the $2/3$ threshold for the cluster-state scheme~\cite{Varnava2008}. In complete systems, the gap is even wider. In the modular processor Aurora, light suffered roughly 14~dB of loss between the squeezed-light sources and the final detectors, meaning only about 4\% of the light survived. By contrast, the best known configurations of this architecture need loss budgets of only about 1\% to reach fault tolerance~\cite{AghaeeRad2025}.

The second challenge is generating large numbers of indistinguishable photons. A single quantum dot can emit nearly identical photons, but demultiplexing them into separate spatial paths requires optical switches, which introduce further loss. Using multiple independent emitters avoids this switching overhead, but no two solid-state emitters are naturally identical. Photons from two separate quantum dots have achieved an interference visibility of 93\%, after correcting for multi-photon emission and setup imperfections~\cite{Zhai2022}, and independent molecules have also been made to interfere on a single chip~\cite{Huang2025}. Integrated heralded photon-pair sources perform even better, reaching 99.5\% visibility between independent sources~\cite{PsiQuantum2025}. Because they fire probabilistically, however, many sources must be multiplexed with fast switches to deliver photons on demand.

The third challenge is scaling the size and dimensionality of entangled resource states. A single atom in an optical cavity has generated GHZ states of up to 14 photons and linear cluster states of up to 12 photons~\cite{Thomas2022}. Universal cluster-state computation, however, requires more complex entangled resource states, which remain difficult to produce at scale. Fusing the emission of two atoms has yielded ring and tree states of up to eight qubits, detected at a rate of roughly one per minute~\cite{Thomas2024}. A superconducting emitter has also generated a two-dimensional cluster state of four photons, though at microwave rather than optical frequencies~\cite{Ferreira2024}. Both the size and generation rate of these states must increase dramatically.

The fourth challenge is speed. Probabilistic sources and fusion operations are useful only if successful events can be routed dynamically to where they are needed. While classical control electronics process measurement outcomes, the photons must be buffered in optical delay lines, where waiting incurs additional loss. In the cavity-based photon--photon gate of Section~\ref{subsec:emitter_assisted}, a 1.2~km delay fiber transmitted only about 40\% of the light; combined with other losses, both photons survived the gate with a probability of just 4.8\%~\cite{Hacker2016}. Although on-chip electro-optic phase shifters with insertion losses of about 0.1~dB, designed for switching at GHz rates, have now been demonstrated~\cite{PsiQuantum2025}, a full-scale processor will require large, low-loss switching networks.

Continuous-variable architectures face the same loss bottleneck in a different guise. Fault tolerance in representative architectures requires GKP states with approximately 10 dB of effective squeezing~\cite{Bourassa2021,Larsen2025}. While GKP states have recently been generated on an integrated photonic chip, optical losses in that experiment were roughly 20\%, far above the sub-1\% level estimated for fault-tolerant GKP state preparation with this device~\cite{Larsen2025}.

\subsection{Artificial intelligence and large language models}
\label{subsec:ai_llm}

Looking ahead, artificial intelligence (AI) and machine learning (ML) could help speed up the development of scalable, fault-tolerant photonic quantum computing~\cite{Krenn2023,Alexeev2025}. These tools have several promising uses. They can optimize photonic architectures and interferometer designs~\cite{Krenn2016,Melnikov2018,Krenn2020}, find resource-efficient quantum circuits~\cite{RuizGonzalez2023,Ruiz2025}, and help characterize devices~\cite{Agresti2019} while reducing noise~\cite{Liao2024}. They can also support adaptive quantum error-correction decoders~\cite{Torlai2017,Bausch2024} and identify scientific problems well suited to photonic hardware. In turn, photonic quantum processors may offer new computing power for machine learning~\cite{Killoran2019,Steinbrecher2019,Saggio2021}, optimization~\cite{Arrazola2018}, and simulating complex quantum systems~\cite{Huh2015,Sparrow2018}. However, their practical advantages are not yet proven~\cite{SchuldKilloran2022}.

Large language models (LLMs) have recently joined this toolkit. Trained on vast amounts of text and code, these neural networks can write programs, read technical documents, and run other software. In quantum optics, a transformer model trained on synthetic data can write short Python programs that generate entire families of photonic experiments~\cite{Arlt2026}. Researchers can then extract general design rules from these outputs. LLM-based agents can also plan, run, and analyze experiments~\cite{Cao2025}. For example, they have calibrated a superconducting quantum processor and prepared entangled states at a level matching human experts. Similar agents can turn plain-language prompts into photonic integrated circuit layouts~\cite{Sharma2025}. Even so, their outputs still need verification. The experiments created by the language model mentioned above must be checked by simulating their output states~\cite{Arlt2026}, and not every generated program meets its target. Bringing together AI, integrated photonics, and quantum information science is a promising research direction. Together, these fields could open new paths to solving longstanding problems in physics, chemistry, and materials science.

\subsection{Outlook}
\label{subsec:outlook}

The path forward lies in tight integration and modular networking. Sources, interferometers, switches, and detectors have now been demonstrated on a manufacturable silicon photonics platform~\cite{PsiQuantum2025}. Because photons propagate with low loss in optical fiber, a large-scale quantum computer need not reside on a single chip. Aurora already demonstrated this modular principle by linking 35 photonic chips in four server racks with optical fiber, even though its noise remains too high to suppress errors~\cite{AghaeeRad2025}.

Progress toward fault-tolerant photonic computing will likely unfold through a sequence of clear milestones. The first is the reliable composition of low-loss entangling operations. The second is a photonic logical qubit whose error rate decreases as the code distance increases, matching the milestone already demonstrated with superconducting qubits~\cite{Google2025}. Fault-tolerant logical gates will follow, including the non-Clifford operations of Section~\ref{subsec:magic}. Only then will the deep quantum algorithms of Section~\ref{sec:applications} become practical; until that point, sampling tasks and vibrational simulations will remain valuable benchmarks for hardware progress.

If one obstacle stands above all others, it is end-to-end photon loss. It constrains every architecture in this chapter, caps the size of entangled resource states, and drives the overhead of error correction. Photons already excel at carrying quantum information over long distances. The defining engineering challenge now is to preserve nearly every single one of them, from the moment it is created to the moment it is measured.

\section{Acknowledgments} 
This work was supported by the U.S. Department of Energy (DOE), Office of Basic Energy Sciences, under Grant No.~DE-SC0026309; the U.S. Department of Energy, Office of Basic Energy Sciences, through the DE-SC0025620 EFRC award of the Quantum Photonic Integrated Design Center (QuPIDC).

\bibliographystyle{apsrev4-2}
\bibliography{refs}

\end{document}